\documentclass[11pt,reqno,a4paper]{amsart}

\usepackage[T1]{fontenc}
\usepackage[utf8]{inputenc}
\usepackage{newtxtext}

\usepackage{amsmath,amssymb,amsthm,amscd}
\usepackage{newtxmath}
\usepackage{eucal}

\usepackage{xcolor}
\usepackage{graphicx}
\usepackage{tikz}
\usetikzlibrary{arrows.meta}
\usepackage[all]{xy}
\usepackage{subfig}
\usepackage{float}

\usepackage{tikz-cd}
\usepackage{framed}
\usepackage[normalem]{ulem}

\usepackage{graphicx}
\usepackage{tikz}
\usetikzlibrary{arrows.meta}
\usepackage{float}
\definecolor{linkblue}{RGB}{0,70,130}

\usepackage[
a4paper,
top=2.5cm,
bottom=2.5cm,
left=2.7cm,
right=2.7cm
]{geometry}

\definecolor{linkblue}{RGB}{35,105,200}
\definecolor{linkred}{RGB}{205,55,55}

\usepackage[
colorlinks=true,
linkcolor=linkblue,  
citecolor=linkblue,  
urlcolor=linkblue,
linktoc=all,
hyperfootnotes=true,
backref=page
]{hyperref}

\let\originalref\ref
\let\originaleqref\eqref

\renewcommand{\ref}[1]{%
	\begingroup
	\hypersetup{linkcolor=linkred}%
	\originalref{#1}%
	\endgroup
}

\renewcommand{\eqref}[1]{%
	\begingroup
	\hypersetup{linkcolor=linkred}%
	\originaleqref{#1}%
	\endgroup
}
\hypersetup{urlcolor=black}
\usepackage[
colorlinks=true,
linkcolor=linkblue,
citecolor=linkblue,
urlcolor=linkblue,
linktoc=all,
hyperfootnotes=true,
backref=page
]{hyperref}

\renewcommand*{\backref}[1]{}
\renewcommand*{\backrefalt}[4]{}

\makeatletter
\renewcommand{\@makefnmark}{%
	\leavevmode
	\raise.9ex\hbox{%
		\fontsize\sf@size\z@
		\normalfont
		\color{linkblue}%
		\@thefnmark
	}%
}
\makeatother

\newcommand{\lcf}{\lbrack\!\lbrack}
\newcommand{\rcf}{\rbrack\!\rbrack}

\newcommand{\T}{\mathsf{T}}
\renewcommand{\d}{\mathrm{d}}

\newcommand{\D}{\mathcal{D}}

\numberwithin{equation}{section}

\theoremstyle{plain}
\newtheorem{thm}{Theorem}[section]
\newtheorem{lem}[thm]{Lemma}
\newtheorem{prop}[thm]{Proposition}
\newtheorem{cor}[thm]{Corollary}

\theoremstyle{definition}
\newtheorem{defn}{Definition}[section]
\newtheorem{exmp}{Example}[section]

\theoremstyle{remark}
\newtheorem{rem}{Remark}[section]

\keywords{Nonequilibrium thermodynamics, Dirac structures,
	constrained variational principles, Frobenius integrability, entropy production, dissipativity}

\subjclass[2020]{Primary 53D18, 70H45, 80A10;
	Secondary 70G45, 53D10.}

\begin{document}
	\title[Integrability of Dirac structures in Nonequilibrium Thermodynamics: simple systems]{Integrability of Dirac structures \\in Nonequilibrium Thermodynamics: simple systems}

	\author[F. Gay-Balmaz]{Fran\c{c}ois Gay-Balmaz}
	\address{
		School of Physical and Mathematical Sciences, Nanyang Technological University, Singapore \\
	} 
	\email{francois.gb@ntu.edu.sg }

	\author[Z. Ravanpak]{Zohreh Ravanpak}
	\address{
		School of Physical and Mathematical Sciences, Nanyang Technological University, Singapore \\
	} 
	\email{zohreh.ravanpak@ntu.edu.sg}
	\author[H. Yoshimura]{Hiroaki Yoshimura}
	\address{
		School of Fundamental Science and Engineering, Waseda University, Okubo, Shinjuku, Tokyo\\
	} 
	\email{yoshimura@waseda.jp }

	\begin{abstract}
		We investigate the relationship between geometric integrability and thermodynamic irreversibility in simple adiabatically closed nonequilibrium thermodynamic
		systems. We examine how thermodynamic forces associated with irreversible processes determine the geometry of the variational and kinematic constraints. For smooth thermodynamic force laws defined on full velocity fibers and under the assumption of positive temperature, we characterize Courant integrability of the induced Dirac structure.
		For thermodynamic friction forces, that is, thermodynamic
		forces whose power is nonpositive at every state, we show that the
		induced Dirac structure is Courant integrable on the full
		velocity domain if and only if the force vanishes
		identically, in which case entropy production also vanishes.
		The distinct one-sided limits of the Coulomb friction law at
		zero sliding velocity motivate our study of the coexistence of integrability
		and positive entropy production on restricted
		velocity domains. We illustrate this coexistence through
		sliding-contact and two-piston models.
		We further investigate local nonintegrability at zero mechanical
		velocity through the Levi form of the constraint distribution
		and its relation to the velocity Hessian of entropy production. Our results reveal that entropy production alone does
		not determine the underlying constraint geometry:
		constitutive laws with identical entropy-production
		functions may induce geometrically distinct constraint
		distributions and lead to different dynamics.
		
	\end{abstract}
	
	\maketitle
	
	\tableofcontents
	\setcounter{section}{-1}
	
	\section{Introduction}
	A central challenge in the mathematical description of
	nonequilibrium thermodynamics is to formulate evolution
	equations and constitutive laws compatible with energy
	balance and nonnegative internal entropy
	production~\cite{deGrootMazur}.
	For systems coupling mechanical motion and thermal
	evolution, the question is how to incorporate these
	requirements within a common variational and geometric
	framework~\cite{GBY19review}.
	
	Dirac structures, introduced by Courant and Weinstein
	and developed further by Courant, provide a common
	geometric framework for Poisson and presymplectic
	structures~\cite{CoWe88,Co90}.
	Dalsmo and van der Schaft studied their representations
	and integrability conditions in the modeling of
	interconnected energy-conserving physical
	systems~\cite{DalsmoSchaft99}.
	Yoshimura and Marsden subsequently developed
	implicit Lagrangian systems using Dirac structures
	induced by constraint distributions, providing
	a unified treatment of constrained and degenerate
	Lagrangian systems~\cite{YoshimuraMarsden06a,YoshimuraMarsden06b}.
	
	Gay--Balmaz and Yoshimura extended the variational
	formulation of mechanics to nonequilibrium
	thermodynamics by introducing phenomenological
	constraints and their associated variational
	constraints~\cite{GBY17}.
	They subsequently formulated the resulting
	thermodynamic equations in terms of Dirac
	structures~\cite{GBY18}.
	Later developments include port-Dirac formulations
	and Dirac descriptions of open systems exchanging
	heat and matter with their
	surroundings~\cite{GBY20,GBY20open}.
	\medskip
	
	Courant integrability gives rise to a possibly singular foliation
	by presymplectic leaves to which the associated
	Dirac dynamics is tangent~\cite{Co90}.
	For mechanical systems with regular linear velocity
	constraints, the admissible velocities form a
	distribution on the configuration
	manifold~\cite{Bloch03}.
	In this setting, van der Schaft and Maschke
	constructed a Hamiltonian formulation on the
	constrained phase space and showed that its
	bracket satisfies the Jacobi identity if and
	only if the constraint distribution is involutive,
	equivalently, if the constraints are locally
	holonomic~\cite{SM94}.
	For nonlinear constraints, the integrability
	of the canonical Chetaev distribution is
	discussed in~\cite{Krupkova2010}.
	
	In contrast to the classical setting of linear velocity
	constraints, the variational constraint in the
	thermodynamic Dirac formulation is determined by forces associated with irreversible processes and generally depends on the
	mechanical velocity.
	It therefore need not descend to a distribution on the
	thermodynamic configuration manifold
	$\mathcal Q=Q\times\mathbb R$. Moreover, the thermodynamic Dirac formulation does not
	require the induced structure to be integrable
	under the Dorfman bracket
	(equivalently, under the Courant bracket).

	The requirement of nonnegative internal entropy
	production places additional restrictions on
	the thermodynamic force law associated with irreversible processes.
	These features raise two related questions:
	\begin{itemize}
		\item How does the thermodynamic force law associated with the irreversible processes determine
		the geometry of the variational and kinematic
		constraints?
		
		\item To what extent do dissipativity and entropy
		production determine the geometry of these
		constraints and the Courant integrability of
		the induced Dirac structure?
	\end{itemize}
	
	We address these questions for simple
	adiabatically closed nonequilibrium
	thermodynamic systems.
	We focus on the thermodynamic Dirac structure
	$\mathcal D_{\mathrm{NET}}$ induced on the
	Pontryagin bundle $\mathcal P$ by the variational
	constraint in the formulation of~\cite{GBY18}.
	We distinguish the variational constraint $C_V$
	on virtual displacements from the kinematic
	constraint $C_K$ on mechanical and entropy rates.
	At each fixed thermodynamic configuration and
	mechanical velocity, $C_V$ specifies a linear
	space of admissible virtual displacements,
	whereas $C_K$ generally imposes a nonlinear
	relation between the mechanical and entropy rates.
	The distinction between kinematic and variational
	constraints also appears in generalized
	nonholonomic mechanics~\cite{CIMD04}.
	This pair fits the framework of nonlinear
	nonholonomic constraints of thermodynamic type
	developed in~\cite{GBY18}.
	In general, $C_V$ does not coincide with the
	variational constraint obtained from $C_K$
	by the ordinary Chetaev
	prescription~\cite{GBY17,GBY18}.
	
	A central feature of this formulation is that the
	distribution induced by $C_V$ is determined by the
	full normalized constitutive covector $F/T$, whereas $C_K$
	depends only on its pairing with the mechanical
	velocity.
	Consequently, the kinematic constraint alone
	does not generally determine the geometry of
	the variational constraint.
	This fundamental distinction provides the starting point
	for our geometric investigation.

	A more restrictive geometric setting for the description
	of dissipative dynamics and thermodynamics is that of
	contact geometry~\cite{Bravetti17,Bravetti2017}.
	The variational formulation of nonequilibrium
	thermodynamics considered here and its associated Dirac formulation
	require neither regularity of the Lagrangian nor
	contactness of the normalized constraint one-form on
	$\T Q\times\mathbb R$.
	We also identify the constitutive relation under
	which this one-form coincides with the Lagrangian
	one-form used in the evolution vector field
	formulations of~\cite{ASLLD20,ASDLL21}.
	\medskip
	
	Throughout, the constitutive data are smooth on
	their respective domains and the temperature $T$
	is positive.
	We first consider general thermodynamic force laws
	without imposing dissipativity.
	Thermodynamic friction forces are understood as
	weakly dissipative forces, ensuring nonnegative
	internal entropy production.
	Thermodynamic irreversibility is understood here
	as positive internal entropy production.

	\noindent\emph{Our main contributions are as follows.}
	
	\begin{enumerate}
		\item
		\emph{A constitutive criterion for integrability.}
		We establish a necessary and sufficient condition for
		Courant integrability of the induced thermodynamic
		Dirac structure in terms of the normalized thermodynamic
		force. The criterion reveals two distinct geometric
		obstructions: the velocity dependence of the normalized
		force, which prevents the variational constraint from
		descending to the thermodynamic configuration manifold,
		and the failure of involutivity of the descended
		distribution.
		When both obstructions vanish, the thermodynamic
		configuration manifold is locally foliated by integral
		leaves to which admissible thermodynamic processes
		are confined.
		This characterization is independent of dissipativity
		and identifies temperature normalization as an essential
		ingredient in the geometry of thermodynamic constraints
		(Theorem~\ref{thm:NET_integrability}).
		
		\item
		\emph{Dissipativity on full mechanical velocity fibers.}
		Weak dissipativity on full mechanical velocity fibers
		imposes a strong geometric restriction: neither descent
		of the variational constraint nor Courant integrability
		of the induced Dirac structure is possible unless the
		thermodynamic force vanishes identically
		(Corollary~\ref{cor:NET_dissipative_integrability}).
		Thus, in this setting, geometric integrability excludes
		positive entropy production.
		The converse, however, does not hold: purely gyroscopic
		forces show that the absence of entropy production
		does not guarantee geometric integrability, even when
		the kinematic constraint defines an involutive distribution
		(Example~\ref{ex:NET_zero_entropy_nonintegrability}).
		
		\item
		\emph{Integrability and irreversibility on restricted
			velocity domains.}
		Physically relevant constitutive laws need not be
		continuous across different regimes of motion,
		as illustrated by Coulomb friction at zero sliding
		velocity. In such cases, a smooth geometric
		description requires working on restricted velocity
		domains corresponding to individual regimes of motion.
		In contrast to the full velocity-fiber setting,
		geometric integrability can then coexist with strictly
		positive entropy production.
		Our sliding-contact models illustrate both integrable
		and nonintegrable geometries after descent.
		A two-piston model further demonstrates the role of
		temperature normalization: geometric integrability
		may hold even when the friction force admits no
		local mechanical potential
		(Subsection~\ref{subsec:NET_restricted_velocity_domains}).
		
		\item
		\emph{Local nonintegrability beyond entropy production.}
		We investigate the local geometry of the variational
		constraint near zero mechanical velocity through its
		Levi form. While the Levi form detects the full velocity
		linearization of the normalized thermodynamic force,
		the velocity Hessian of entropy production captures
		only its symmetric part
		(see Lemma~\ref{lem:NET_Levi_velocity_linearization}
		and~\eqref{eq:NET_entropy_Hessian}).
		This distinction reveals a limitation of entropy
		production as a measure of geometric nonintegrability.
		Although positive definiteness of the entropy Hessian
		ensures contactness of the normalized constraint
		one-form at zero velocity, it is not necessary
		(Proposition~\ref{prop:NET_entropy_Hessian}).
		Our examples demonstrate that thermodynamic forces
		with identical entropy-production functions can
		induce constraint distributions with different
		Levi ranks
		(Examples~\ref{ex:NET_degenerate_viscous_Levi}
		and~\ref{ex:NET_gyroscopic_contact}).
	\end{enumerate}
	
	Taken together, these results reveal how constitutive
	force laws shape the geometry of nonequilibrium
	thermodynamic systems and how the relationship between
	geometric integrability and thermodynamic irreversibility
	depends crucially on the admissible velocity domain.
	In particular, entropy production alone does not
	determine the underlying constraint geometry or dynamics:
	constitutive laws with identical entropy production
	may induce different constraint distributions and
	lead to different equations of motion.

	Although the present formulation is developed in the
	context of coupled mechanical
	and thermal evolution, our
	geometric results do not require the thermodynamic force to be mechanical in nature.
	They also apply to other irreversible thermodynamic
	processes admitting the same variational and kinematic
	constraint structure, provided the corresponding
	hypotheses are satisfied.
	In this broader setting, mechanical coordinates and
	velocities are replaced by generalized thermodynamic
	coordinates and their associated rates.
	Example \ref{ex:NET_chemical_reaction} illustrates this extension for a single chemical reaction.
	\medskip
	
	\noindent\emph{Organization of the paper.}
	Section~\ref{sec:vari_NET} recalls the variational
	formulation of nonequilibrium thermodynamics and
	the associated thermodynamic balances.
	Section~\ref{sec:thermo_constraints} develops the
	geometry of the variational and kinematic constraints,
	including their distributional properties and descent.
	Section~\ref{sec:NET_Dirac} presents the induced
	Dirac structure on the Pontryagin bundle.
	Section~\ref{sec:NET_integrability} establishes
	the constitutive criterion for Courant integrability
	and examines the role of force potentials,
	dissipativity, and the admissible velocity domain.
	Section~\ref{subsec:NET_velocity_linearization}
	investigates local nonintegrability through the
	Levi form and its relation to the velocity Hessian
	of entropy production.

	\section{Variational formulation and thermodynamic balances}
	\label{sec:vari_NET}
	
	The constrained variational framework developed
	in~\cite{GBY17} incorporates irreversible processes
	into Lagrangian mechanics through a phenomenological
	constraint and its associated variational counterpart.
	The corresponding Dirac formulation was established
	in~\cite{GBY18}.
	We begin with the class of \emph{simple thermodynamic
		systems}, whose thermal state is described by a single
	scalar variable, chosen here to be the entropy $S$,
	in addition to a finite number of mechanical
	degrees of freedom.
	For the classical thermodynamic background,
	see~\cite{Callen85}.
	
	We first recall the constrained variational formulation
	and the resulting evolution equations and thermodynamic
	balances. These provide the dynamical setting for the
	constraint geometry, Dirac formulation, and integrability
	analysis developed in the subsequent sections.
	
	Let $Q$ be the finite-dimensional configuration manifold
	of the mechanical variables. The thermodynamic
	configuration manifold of a simple system is
	\[
	\mathcal Q:=Q\times\mathbb{R},
	\]
	with elements $(q,S)$, where $q\in Q$ is the mechanical
	configuration and $S\in\mathbb{R}$ is the entropy.
	The thermodynamic Lagrangian is a smooth function
	\begin{equation}\label{Lagrangian}
		L\colon \T Q\times\mathbb{R}\longrightarrow\mathbb{R},
		\qquad
		L=L(q,v,S).
	\end{equation}
	Along a curve $(q(t),S(t))\in\mathcal Q$, the velocity
	argument is evaluated at $v=\dot q(t)$, where $\dot q(t)$
	denotes the time derivative of $q(t)$, and we accordingly
	write $L(q,\dot q,S)$. The entropy is a state variable,
	while its time rate $\dot S$ is determined by the
	phenomenological constraint introduced below.

	The temperature associated with the thermodynamic
	Lagrangian is defined by
	\begin{equation}
		T(q,v,S):=
		-\frac{\partial L}{\partial S}(q,v,S),
		\label{eq:temperature_definition}
	\end{equation}
	and throughout the paper we assume that
	\begin{equation}
		T(q,v,S)>0
		\label{temperature_assumption}
	\end{equation}
	on the constitutive domain under consideration.
	
	The external mechanical force and the thermodynamic
	force entering the thermodynamic constraints are
	represented, respectively, by smooth fiber-preserving
	maps
	\[
	F^{\mathrm{ext}},F
	\colon \T Q\times\mathbb{R}\longrightarrow\T^*Q.
	\]
	Thus, for every $(q,v,S)\in\T Q\times\mathbb{R}$,
	\[
	F^{\mathrm{ext}}(q,v,S),\; F(q,v,S)\in\T_q^*Q.
	\]
	At this stage, no dissipativity condition is imposed
	on the thermodynamic force $F$.
	The system may also exchange heat with the exterior.
	This exchange is represented by a prescribed external
	heat power
	\[
	P_H^{\mathrm{ext}}\colon [t_1,t_2]\longrightarrow\mathbb{R},
	\]
	with the convention that $P_H^{\mathrm{ext}}(t)>0$
	when heat is supplied to the system.
	
	Along a trajectory, the external mechanical power is
	\[
	P_W^{\mathrm{ext}}(t)
	:=
	\left\langle
	F^{\mathrm{ext}}\bigl(q(t),\dot q(t),S(t)\bigr),
	\dot q(t)
	\right\rangle.
	\]
	
	\noindent
	We restrict attention to closed systems, which
	do not exchange matter with their surroundings and
	for which the matter-transfer power
	$P_M^{\mathrm{ext}}(t)$ vanishes identically.
	Within this class, the system is \emph{adiabatically
		closed} if $P_H^{\mathrm{ext}}(t)=0$ for all $t$,
	and it is \emph{isolated} if, in addition,
	$P_W^{\mathrm{ext}}(t)=0$ for all $t$.
	
	With these ingredients fixed, we adopt the constrained
	variational formulation of~\cite{GBY17}.
	The thermodynamic evolution is described by a curve
	$(q(t),S(t))\in\mathcal Q$ subject to two related
	constraints, one acting on virtual displacements
	and the other on the actual rates.\footnote{The
		pairing of these two constraints is motivated by
		the Lagrange--d'Alembert description of nonholonomic
		mechanics: the admissible velocities satisfy a
		kinematic constraint, whereas the virtual
		displacements satisfy its variational counterpart.}
	
	The admissible virtual displacements $(\delta q,\delta S)$
	satisfy the \emph{variational constraint}
	\begin{equation}
		\frac{\partial L}{\partial S}(q,\dot q,S)\,\delta S
		=
		\left\langle
		F(q,\dot q,S),\delta q
		\right\rangle,
		\label{eq:variational_constraint}
	\end{equation}
	whereas the actual rates $(\dot q,\dot S)$ satisfy the
	\emph{phenomenological constraint}
	\begin{equation}
		\frac{\partial L}{\partial S}(q,\dot q,S)\,\dot S
		=
		\left\langle
		F(q,\dot q,S),\dot q
		\right\rangle
		-
		P_H^{\mathrm{ext}}(t).
		\label{eq:phenomenological_constraint}
	\end{equation}
	These constraints act on different objects.
	The variational constraint selects the virtual
	displacements admitted in the variational principle,
	while the phenomenological constraint restricts the
	tangent to the actual thermodynamic trajectory.
	The latter relates the mechanical power of the
	thermodynamic force to the entropy rate and incorporates
	the heat power supplied from the exterior.

	The curve is required to satisfy
	\[
	\delta\int_{t_1}^{t_2}L(q,\dot q,S)\,\d t
	+
	\int_{t_1}^{t_2}
	\left\langle
	F^{\mathrm{ext}}(q,\dot q,S),\delta q
	\right\rangle
	\,\d t
	=0
	\]
	for every variation $(\delta q,\delta S)$ satisfying
	\eqref{eq:variational_constraint} and the endpoint
	conditions
	\[
	\delta q(t_1)=\delta q(t_2)=0.
	\]
	Together with the phenomenological constraint
	\eqref{eq:phenomenological_constraint}, this condition
	yields the thermodynamic evolution equations.
	
	Under the standing temperature assumption
	\eqref{temperature_assumption}, the variational
	constraint determines $\delta S$ in terms of
	$\delta q$, so that the mechanical variations
	remain arbitrary subject to the endpoint conditions.
	Combining the variational condition with
	\eqref{eq:variational_constraint} and integrating
	by parts gives, in local coordinates, the mechanical
	evolution equation
	\begin{equation}
		\frac{\d}{\d t}
		\frac{\partial L}{\partial\dot q}(q,\dot q,S)
		-
		\frac{\partial L}{\partial q}(q,\dot q,S)
		=
		F(q,\dot q,S)
		+
		F^{\mathrm{ext}}(q,\dot q,S),
		\label{eq:NET_evolution_mechanical}
	\end{equation}
	while the thermal component of the evolution is
	\begin{equation}
		\frac{\partial L}{\partial S}(q,\dot q,S)\,\dot S
		=
		\left\langle
		F(q,\dot q,S),\dot q
		\right\rangle
		-
		P_H^{\mathrm{ext}}(t).
		\label{eq:NET_evolution_entropy}
	\end{equation}
	The thermodynamic force therefore couples the mechanical
	and thermal parts of the evolution.
	Using the temperature definition
	\eqref{eq:temperature_definition}, the thermal
	equation takes the form
	\begin{equation}
		T(q,\dot q,S)\,\dot S
		=
		-
		\left\langle
		F(q,\dot q,S),\dot q
		\right\rangle
		+
		P_H^{\mathrm{ext}}(t).
		\label{eq:entropy_balance}
	\end{equation}
	We define the entropy-production function associated
	with the thermodynamic force $F$ by
	\begin{equation}
		\sigma(q,v,S)
		:=
		-\frac{\langle F(q,v,S),v\rangle}
		{T(q,v,S)}.
		\label{eq:entropy_production_function}
	\end{equation}
	The entropy balance~\eqref{eq:entropy_balance}
	can then be written as
	\[
	\dot S
	=
	\sigma(q,\dot q,S)
	+
	\frac{P_H^{\mathrm{ext}}(t)}
	{T(q,\dot q,S)}.
	\]
	The second term gives the contribution of external heat exchange
	to the system's entropy rate. For an adiabatically closed system,
	$P_H^{\mathrm{ext}}=0$, so the entropy balance reduces to
	\begin{equation}
		\dot S=\sigma(q,\dot q,S).
		\label{eq:entropy_production}
	\end{equation}
	
	Thermodynamic admissibility requires nonnegative
	internal entropy production.
	Under the standing temperature assumption, this
	requirement is equivalent to the condition
	\begin{equation}
		\left\langle F(q,v,S),v\right\rangle\leq 0
		\label{eq:friction_dissipativity}
	\end{equation}
	at every point of the constitutive domain.
	Following the terminology of
	Section~\ref{sec:NET_integrability}, we call a force
	satisfying~\eqref{eq:friction_dissipativity} on its
	domain \emph{weakly dissipative}. In the mechanical models, we denote the force by $F^{\mathrm{fr}}$ when it represents friction. When this force satisfies 
	the weak dissipativity condition and enters the thermodynamic 
	variational constraint, it is referred to as a thermodynamic 
	friction force, as specified in Section \ref{sec:NET_integrability}. Along every adiabatically closed evolution, the entropy balance is given by $\dot{S}=\sigma$, where $\sigma\geq 0$ for a thermodynamic friction force.
	
	To distinguish the geometric consequences of the
	force law from the additional restrictions
	imposed by the second law, we consider general smooth force laws $F$, without imposing weak dissipativity unless explicitly stated.

	To express the first law, consider the energy associated
	with the thermodynamic Lagrangian,
	\begin{equation}
		E_L(q,v,S)
		:=
		\left\langle
		\frac{\partial L}{\partial v}(q,v,S),v
		\right\rangle
		-
		L(q,v,S).
		\label{eq:thermodynamic_energy}
	\end{equation}
	Since $L$ has no explicit time dependence, the energy
	evaluated along a solution satisfies
	\begin{equation}
		\frac{\d}{\d t}E_L(q,\dot q,S)
		=
		P_W^{\mathrm{ext}}(t)+P_H^{\mathrm{ext}}(t).
		\label{eq:energy_balance}
	\end{equation}
	Thus, the total energy changes only through mechanical
	work and heat exchanged with the exterior.
	The power of the thermodynamic force cancels from
	the energy balance independently of whether the
	force is dissipative.
	For mechanical friction forces, this cancellation
	expresses the conversion of dissipated mechanical
	energy into internal energy.
	Consequently, the energy balance holds independently
	of the dissipativity condition required by the
	second law.
	In particular, $E_L$ is conserved for an isolated system.
	
	\section{Thermodynamic constraint structure}
	\label{sec:thermo_constraints}
	
	We now express the variational and phenomenological constraints
	introduced above in the geometric framework of~\cite{GBY18}.
	We describe the spaces of admissible virtual displacements and
	the set of admissible velocities. We then construct the tangent
	distribution induced by the variational constraint and determine
	when the virtual displacements are specified by a distribution
	on the thermodynamic configuration manifold.

	Throughout this section and the subsequent Dirac formulation,
	we assume that the system is adiabatically closed:
	\[
	P_H^{\mathrm{ext}}(t)=0
	\qquad
	\text{for all }t\in[t_1,t_2].
	\]
	Thus, the system exchanges no heat with its environment,
	although external mechanical forces may still act on it.
	Under this assumption, replacing the virtual displacements
	$(\delta q,\delta S)$ in the variational constraint by the
	corresponding rates $(\dot q,\dot S)$ yields the
	phenomenological constraint.
	
	We work on full mechanical velocity fibers. The thermodynamic force
	$F$ is smooth on $\T Q\times\mathbb R$, and the temperature
	satisfies~\eqref{temperature_assumption}. We impose weak
	dissipativity only where explicitly stated.

	\subsection{Variational and kinematic constraints}
	\label{subsec:thermo_variational_kinematic_constraints}
	
	Let
	$
	\tau_{\mathcal Q}\colon
	\T\mathcal Q\longrightarrow\mathcal Q
	$
	denote the tangent-bundle projection. Since
	$\mathcal Q=Q\times\mathbb R$, the product structure yields the
	canonical splitting
	\[
	\T_x\mathcal Q
	\simeq
	\T_qQ\oplus\T_S\mathbb R,
	\qquad
	x=(q,S)\in\mathcal Q.
	\]
	Accordingly, a thermodynamic velocity at $x$ is written as
	\[
	u_x=(v,W)\in\T_x\mathcal Q,
	\qquad
	v\in\T_qQ,
	\qquad
	W\in\T_S\mathbb R\simeq\mathbb R.
	\]
	In the induced coordinates on $\T\mathcal Q$, the tangent vector
	$u_x$ is represented by $(q,S,v,W)$. Along a trajectory
	$x(t)=(q(t),S(t))$, its tangent vector has
	$v=\dot q$ and $W=\dot S$.
	
	The product structure also induces the canonical projection
	\[
	\rho\colon
	\T\mathcal Q\longrightarrow\T Q\times\mathbb R,
	\qquad
	\rho(q,S,v,W)=(q,v,S),
	\]
	which omits the entropy-velocity component.
	The thermodynamic Lagrangian
	$
	L\colon\T Q\times\mathbb R\longrightarrow\mathbb R
	$
	introduced in \eqref{Lagrangian} may therefore be pulled back to
	$\T\mathcal Q$ along $\rho$:
	\[
	\rho^*L=L\circ\rho.
	\]
	By a slight abuse of notation, we continue to denote this pullback
	by $L$. Thus,
	$
	L(q,S,v,W)=L(q,v,S),
	$
	and $L$ is independent of the entropy velocity $W$.
	We also write $T$ for $T\circ\rho$ and $F$ for $F\circ\rho$.
	Thus $F(u_x)=F(q,v,S)\in\T_q^*Q$, and both $T$ and $F$ are
	independent of $W$.

	A virtual displacement based at the same thermodynamic
	configuration is written as
	\[
	\delta x=(\delta q,\delta S)\in\T_x\mathcal Q.
	\]
	The natural space for the pair $(u_x,\delta x)$ is the
	fiber product
	\[
	\T\mathcal Q\times_{\mathcal Q}\T\mathcal Q
	=
	\left\{
	(u_x,\delta x)
	\;\middle|\;
	x\in\mathcal Q,\;
	u_x,\delta x\in\T_x\mathcal Q
	\right\}.
	\]
	This fiber product is canonically identified with the total
	space of the pullback tangent bundle:
	\begin{equation}
		\tau_{\mathcal Q}^*(\T\mathcal Q)
		\simeq
		\T\mathcal Q\times_{\mathcal Q}\T\mathcal Q.
		\label{fiber_product}
	\end{equation}
	The corresponding pullback square is
	\[
	\begin{tikzcd}[column sep=large, row sep=large]
		\tau_{\mathcal Q}^*(\T\mathcal Q)
		\arrow[r, "\operatorname{pr}_2"]
		\arrow[d, "\operatorname{pr}_1"']
		&
		\T\mathcal Q
		\arrow[d, "\tau_{\mathcal Q}"]
		\\
		\T\mathcal Q
		\arrow[r, "\tau_{\mathcal Q}"']
		&
		\mathcal Q
	\end{tikzcd}
	\]
	where
	$
	\operatorname{pr}_1(u_x,\delta x)=u_x,
	$ and $
	\operatorname{pr}_2(u_x,\delta x)=\delta x.
	$
	The bundle projection is $\operatorname{pr}_1$, and its fiber
	over $u_x\in\T_x\mathcal Q$ is canonically identified with
	$\T_x\mathcal Q$. Thus, $u_x$ specifies the base point of the
	pullback bundle, while $\delta x$ is an element of the
	corresponding fiber.

	Following~\cite{GBY18}, we write the variational
	constraint~\eqref{eq:variational_constraint} as the subset
	\[
	C_V
	:=
	\left\{
	(u_x,\delta x)
	\in
	\T\mathcal Q\times_{\mathcal Q}\T\mathcal Q
	\;\middle|\;
	\frac{\partial L}{\partial S}(q,v,S)\,\delta S
	=
	\left\langle
	F(q,v,S),\delta q
	\right\rangle
	\right\}.
	\]
	We regard $C_V$ as a subset of the pullback bundle
	\eqref{fiber_product}. For each velocity
	$u_x=(v,W)\in\T_x\mathcal Q$, its admissible virtual displacements
	form the subspace
	\begin{equation}
		C_V(u_x)
		:=
		\left\{
		(\delta q,\delta S)\in\T_x\mathcal Q
		\;\middle|\;
		\frac{\partial L}{\partial S}(q,v,S)\,\delta S
		=
		\left\langle
		F(q,v,S),\delta q
		\right\rangle
		\right\}.
		\label{eq:NET_CV_fiber}
	\end{equation}
	In particular,
	\[
	(u_x,\delta x)\in C_V
	\quad\Longleftrightarrow\quad
	\delta x\in C_V(u_x).
	\]
	
	To describe the associated kinematic constraint geometrically,
	consider the canonical diagonal section
	\[
	\operatorname{diag}\colon
	\T\mathcal Q
	\longrightarrow
	\tau_{\mathcal Q}^*(\T\mathcal Q),
	\qquad
	\operatorname{diag}(u_x)=(u_x,u_x).
	\]
	Evaluating $C_V$ on this section tests whether the velocity $u_x$
	belongs to its own space of admissible displacements. This gives
	\begin{equation}
		C_K
		:=
		\operatorname{diag}^{-1}(C_V)
		=
		\left\{
		u_x\in\T\mathcal Q
		\;\middle|\;
		u_x\in C_V(u_x)
		\right\}.
		\label{eq:NET_CK_abstract}
	\end{equation}
	This is the kinematic constraint of thermodynamic type
	defined in~\cite{GBY18}.
	
	In the induced coordinates on $\T\mathcal Q$, this gives
	\begin{equation}
		C_K
		=
		\left\{
		(q,S,v,W)\in\T\mathcal Q
		\;\middle|\;
		\frac{\partial L}{\partial S}(q,v,S)\,W
		=
		\left\langle
		F(q,v,S),v
		\right\rangle
		\right\}.
		\label{eq:NET_CK_local}
	\end{equation}
	Along a trajectory $x(t)=(q(t),S(t))$, the condition
	$\dot x(t)\in C_K$ becomes
	\[
	\frac{\partial L}{\partial S}(q,\dot q,S)\,\dot S
	=
	\left\langle
	F(q,\dot q,S),\dot q
	\right\rangle,
	\]
	which is precisely the adiabatic specialization of the
	phenomenological constraint
	\eqref{eq:phenomenological_constraint}.
	
	The external mechanical force $F^{\mathrm{ext}}$ enters the
	forced Dirac equations as an applied force. The constitutive
	data $L$ and $F$ specify both constraint sets.

	\subsection{Geometric properties of the constraint sets}
	\label{subsec:geometry_constraint_sets}
	We first give an intrinsic description of the variational
	constraint $C_V$ introduced above, using the dual of the
	pullback tangent bundle in \eqref{fiber_product}.
	Let
	$
	\pi_{\mathcal Q}\colon
	\T^*\mathcal Q\longrightarrow\mathcal Q
	$
	denote the cotangent-bundle projection.
	Its pullback along $\tau_{\mathcal Q}$ is described by
	the diagram
	\[
	\begin{tikzcd}[column sep=large, row sep=large]
		\tau_{\mathcal Q}^*(\T^*\mathcal Q)
		\arrow[r, "\operatorname{pr}_2"]
		\arrow[d, "\operatorname{pr}_1"']
		&
		\T^*\mathcal Q
		\arrow[d, "\pi_{\mathcal Q}"]
		\\
		\T\mathcal Q
		\arrow[r, "\tau_{\mathcal Q}"']
		&
		\mathcal Q
	\end{tikzcd}
	\]
	where
	$
	\operatorname{pr}_1(u_x,\alpha_x)=u_x,
	$ and $
	\operatorname{pr}_2(u_x,\alpha_x)=\alpha_x.
	$
	The pullback cotangent bundle is canonically the dual of
	the pullback tangent bundle:
	\begin{equation}
		\tau_{\mathcal Q}^*(\T^*\mathcal Q)
		\simeq
		\bigl(\tau_{\mathcal Q}^*(\T\mathcal Q)\bigr)^*.
		\label{eq:pullback_duality}
	\end{equation}
	
	\noindent The corresponding pairing on the fibers over
	$u_x\in\T_x\mathcal Q$ is
	\[
	\bigl\langle
	(u_x,\alpha_x),(u_x,\delta x)
	\bigr\rangle
	=
	\alpha_x(\delta x),
	\qquad
	\alpha_x\in\T_x^*\mathcal Q,
	\quad
	\delta x\in\T_x\mathcal Q.
	\]
	Define the \emph{thermodynamic constraint covector map}
	\[
	\boldsymbol{\Theta}_{\mathrm{NET}}\colon
	\T\mathcal Q\longrightarrow\T^*\mathcal Q,
	\qquad
	\pi_{\mathcal Q}\circ\boldsymbol{\Theta}_{\mathrm{NET}}
	=
	\tau_{\mathcal Q},
	\]
	where the subscript $\mathrm{NET}$ stands for
	nonequilibrium thermodynamics.
	For $x=(q,S)\in\mathcal Q$,
	$u_x=(v,W)\in\T_x\mathcal Q$, and
	$\delta x=(\delta q,\delta S)\in\T_x\mathcal Q$, set
	\begin{equation}
		\boldsymbol{\Theta}_{\mathrm{NET}}(u_x)(\delta x)
		:=
		\frac{\partial L}{\partial S}(q,v,S)\,\delta S
		-
		\left\langle
		F(q,v,S),\delta q
		\right\rangle.
		\label{eq:NET_constraintcovector}
	\end{equation}
	This smooth map covers the identity on $\mathcal Q$.
	For a fixed $u_x$, the covector acts linearly on $\delta x$,
	while its dependence on $u_x$ can be nonlinear.
	Equivalently, the assignment
	\[
	u_x\longmapsto
	\bigl(u_x,\boldsymbol{\Theta}_{\mathrm{NET}}(u_x)\bigr)
	\]
	defines a smooth section of the pullback bundle
	$\tau_{\mathcal Q}^*(\T^*\mathcal Q)\to\T\mathcal Q$.
	We denote this section by the same symbol
	$\boldsymbol{\Theta}_{\mathrm{NET}}$.
	
	Under the canonical identification~\eqref{eq:pullback_duality},
	$\boldsymbol{\Theta}_{\mathrm{NET}}$ is a section of
	the dual of $\tau_{\mathcal Q}^*(\T\mathcal Q)$.
	At each $u_x$, it acts linearly on the fiber over $u_x$,
	canonically identified with $\T_x\mathcal Q$.
	Comparing~\eqref{eq:NET_constraintcovector}
	with~\eqref{eq:NET_CV_fiber} shows that $C_V$
	is the fiberwise kernel of this section:
	\[
	C_V(u_x)
	=
	\ker\boldsymbol{\Theta}_{\mathrm{NET}}(u_x)
	\subseteq\T_x\mathcal Q.
	\]
	\begin{rem}
		The covector $\boldsymbol{\Theta}_{\mathrm{NET}}(u_x)$
		is independent of the entropy velocity $W$, but may
		depend on the mechanical velocity $v$.
		It therefore need not be determined by the base point
		$x=(q,S)$ alone and, in general, does not define a
		differential $1$-form on $\mathcal Q$.
		The associated semibasic formulation and the conditions
		for descent to $\mathcal Q$ are discussed in Subsection~\ref{subsec:thermo_state_space_reduction}.
	\end{rem}
	
	\begin{lem}
		\label{lem:NET_CV_vector_subbundle}
		Under the standing temperature assumption~\eqref{temperature_assumption},
		the variational constraint $C_V$ is a smooth vector subbundle of
		\[
		\tau_{\mathcal Q}^*(\T\mathcal Q)
		\longrightarrow
		\T\mathcal Q
		\]
		of rank $\dim\mathcal Q-1=\dim Q$.
		Its total space is a smooth codimension-one embedded submanifold
		of $\tau_{\mathcal Q}^*(\T\mathcal Q)$.
		Its fiberwise annihilator is the smooth line subbundle
		\[
		C_V^\circ
		=
		\operatorname{span}
		\left\{
		\boldsymbol{\Theta}_{\mathrm{NET}}
		\right\}
		\subset
		\tau_{\mathcal Q}^*(\T^*\mathcal Q),
		\]
		where the span is taken fiberwise.
	\end{lem}
	
	\begin{proof}
		The section $\boldsymbol{\Theta}_{\mathrm{NET}}$ defines a smooth
		vector-bundle morphism
		\[
		\mathsf A_{\mathrm{NET}}\colon
		\tau_{\mathcal Q}^*(\T\mathcal Q)
		\longrightarrow
		\T\mathcal Q\times\mathbb R,
		\qquad
		\mathsf A_{\mathrm{NET}}(u_x,\delta x)
		=
		\left(
		u_x,
		\boldsymbol{\Theta}_{\mathrm{NET}}(u_x)(\delta x)
		\right),
		\]
		over $\operatorname{id}_{\T\mathcal Q}$, with target the trivial
		line bundle over $\T\mathcal Q$.
		Using the canonical identification
		$\T_S\mathbb R\simeq\mathbb R$, we obtain
		\[
		\boldsymbol{\Theta}_{\mathrm{NET}}(u_x)(0_q,1)
		=
		\frac{\partial L}{\partial S}(q,v,S)
		=
		-T(q,v,S)
		\neq0.
		\]
		Thus every fiber map of $\mathsf A_{\mathrm{NET}}$ is a nonzero
		linear functional, so $\mathsf A_{\mathrm{NET}}$ has constant
		fiberwise rank one.
		Since $C_V=\ker\mathsf A_{\mathrm{NET}}$, it follows that $C_V$
		is a smooth vector subbundle of
		$\tau_{\mathcal Q}^*(\T\mathcal Q)$ of rank
		$\dim\mathcal Q-1=\dim Q$.
		Its total space is therefore a smooth embedded submanifold of
		codimension one in $\tau_{\mathcal Q}^*(\T\mathcal Q)$.
		Finally, the annihilator of the kernel of a nonzero linear
		functional is its span, so
		\[
		C_V(u_x)^\circ
		=
		\operatorname{span}
		\left\{
		\boldsymbol{\Theta}_{\mathrm{NET}}(u_x)
		\right\}.
		\]
		The smoothness and nonvanishing of
		$\boldsymbol{\Theta}_{\mathrm{NET}}$ show that these
		one-dimensional subspaces form the stated smooth line subbundle.
	\end{proof}
	
	\begin{rem}
		\label{rem:NET_CV_exact_sequence}
		The bundle morphism $\mathsf A_{\mathrm{NET}}$ gives the short
		exact sequence of vector bundles over $\T\mathcal Q$,
		\[
		0
		\longrightarrow
		C_V
		\xrightarrow{\;\iota_{C_V}\;}
		\tau_{\mathcal Q}^*(\T\mathcal Q)
		\xrightarrow{\;\mathsf A_{\mathrm{NET}}\;}
		\T\mathcal Q\times\mathbb R
		\longrightarrow
		0,
		\]
		where $\iota_{C_V}$ is the inclusion.
		In particular, for each $u_x\in\T\mathcal Q$,
		the thermodynamic covector induces the isomorphism
		\[
		\T_x\mathcal Q/C_V(u_x)
		\xrightarrow{\;\simeq\;}
		\mathbb R,
		\qquad
		[\delta x]\longmapsto
		\boldsymbol{\Theta}_{\mathrm{NET}}(u_x)(\delta x).
		\] 
		The admissible virtual displacements are exactly those
		representing the zero class in this quotient.
		Under the canonical identification of the dual of the trivial
		line bundle with itself, the dual sequence yields
		\[
		C_V^\circ
		=
		\ker\iota_{C_V}^*
		=
		\operatorname{im}\mathsf A_{\mathrm{NET}}^*
		=
		\operatorname{span}
		\left\{
		\boldsymbol{\Theta}_{\mathrm{NET}}
		\right\}.
		\]
	\end{rem}
	
	\begin{rem}
		\label{rem:NET_CV_minimal_assumption}
		The temperature assumption is used in
		Lemma~\ref{lem:NET_CV_vector_subbundle} only to ensure that
		$\boldsymbol{\Theta}_{\mathrm{NET}}$ is nowhere vanishing.
		The same bundle-theoretic conclusions therefore hold under
		the weaker assumption
		\[
		\boldsymbol{\Theta}_{\mathrm{NET}}(u_x)\neq0
		\qquad
		\text{for every }u_x\in\T\mathcal Q.
		\]
		The graph description of $C_K$ below uses the stronger
		assumption $\partial L/\partial S\neq0$ to solve for the entropy rate.
	\end{rem}
	
	We next consider the kinematic constraint $C_K$.
	Its definition and the fiberwise kernel description of $C_V$
	give
	\begin{equation}
		u_x\in C_K
		\quad\Longleftrightarrow\quad
		u_x\in C_V(u_x)
		\quad\Longleftrightarrow\quad
		\boldsymbol{\Theta}_{\mathrm{NET}}(u_x)(u_x)=0.
		\label{eq:NET_CK_covector}
	\end{equation}
	For each fixed $u_x$, the expression
	$\boldsymbol{\Theta}_{\mathrm{NET}}(u_x)(\delta x)$
	is linear in the virtual displacement $\delta x$.
	Its coefficients may, however, depend on the mechanical
	velocity $v$. Thus, the diagonal evaluation
	$\boldsymbol{\Theta}_{\mathrm{NET}}(u_x)(u_x)$
	need not be linear in $(v,W)$ at a fixed configuration.

	Since $\partial L/\partial S=-T\neq0$ and the constitutive
	data are independent of $W$, equation~\eqref{eq:NET_CK_local}
	has a unique solution for the entropy rate,
	\[
	W=\sigma(q,v,S)
	=-\frac{\langle F(q,v,S),v\rangle}{T(q,v,S)},
	\]
	where $\sigma$ is the function introduced
	in~\eqref{eq:entropy_production_function}.
	Under the canonical identification
	\[
	\T\mathcal Q
	\simeq
	(\T Q\times\mathbb R)\times\mathbb R,
	\qquad
	(q,S,v,W)
	\longmapsto
	\bigl((q,v,S),W\bigr),
	\]
	we therefore have
	\[
	C_K=\operatorname{graph}(\sigma),
	\]
	so $C_K$ is a smooth codimension-one embedded submanifold
	of $\T\mathcal Q$.
	Along a curve $x(t)=(q(t),S(t))$ satisfying
	$\dot x(t)\in C_K$, one has
	\[
	\dot S(t)=\sigma(q(t),\dot q(t),S(t)).
	\]
	For a mechanical friction force $F=F^{\mathrm{fr}}$, weak
	dissipativity gives this rate its interpretation as nonnegative
	internal entropy production.
	\begin{lem}
		\label{lem:NET_CK_distribution}
		Under the standing temperature
		assumption~\eqref{temperature_assumption}, define
		\[
		\sigma_x\colon\T_qQ\longrightarrow\mathbb R,
		\qquad
		\sigma_x(v):=\sigma(q,v,S),
		\]
		for each $x=(q,S)\in\mathcal Q$.
		Then $C_K$ is a smooth corank-one distribution on
		$\mathcal Q$ if and only if $\sigma_x$ is linear
		for every $x\in\mathcal Q$.
		
		If $F$ is weakly dissipative on the full mechanical velocity
		fibers, in the sense of~\eqref{eq:friction_dissipativity},
		then $C_K$ is a distribution if and only if $\sigma\equiv0$.
		In that case, $C_K=\ker\d S$.
	\end{lem}
	\begin{proof}
		For each $x=(q,S)\in\mathcal Q$, the fiber of the
		restricted projection $\tau_{\mathcal Q}|_{C_K}$
		over $x$ is
		\[
		(C_K)_x
		:=
		C_K\cap\T_x\mathcal Q
		=
		\left\{
		\bigl(v,\sigma_x(v)\bigr)
		\;\middle|\;
		v\in\T_qQ
		\right\},
		\]
		where we use the canonical identification
		$\T_x\mathcal Q\simeq\T_qQ\oplus\mathbb R$.
		If $C_K$ is a distribution, then each
		$(C_K)_x=\operatorname{graph}(\sigma_x)$ is a vector
		subspace of $\T_x\mathcal Q$, and hence each
		$\sigma_x$ is linear.
		
		Conversely, if every $\sigma_x$ is linear, the smoothness
		of $\sigma$ implies that their graphs form a smooth vector
		subbundle $C_K\subset\T\mathcal Q$ of rank $\dim Q$.
		Thus, $C_K$ is a smooth corank-one distribution.

		Under weak dissipativity, $\sigma_x(v)\geq0$ for every
		$v\in\T_qQ$. The full-fiber hypothesis allows us to apply
		the same inequality to $-v$.
		If $C_K$ is a distribution, each $\sigma_x$ is linear,
		and therefore
		\[
		0\leq\sigma_x(-v)=-\sigma_x(v)\leq0.
		\]
		It follows that $\sigma_x=0$ for every $x$, and hence
		$\sigma\equiv0$.
		Conversely, if $\sigma\equiv0$, the defining equation
		$W=\sigma(q,v,S)$ reduces to $W=0$.
		Since $\d S_x(v,W)=W$ for every $x=(q,S)\in\mathcal Q$,
		we obtain
		\[
		C_K=\ker \d S.
		\]
		The one-form $ \d S$ is nowhere vanishing, so its kernel
		is a smooth corank-one distribution.
	\end{proof}
	
	\begin{rem}\label{rem:ZeroPower}
		Under weak dissipativity on full velocity fibers, whenever
		$C_K$ is a distribution its integral leaves are the connected
		components of the entropy levels $Q\times\{S_0\}$. Indeed,
		Lemma~\ref{lem:NET_CK_distribution} gives $C_K=\ker\d S$.
		The condition $\sigma\equiv0$ means that
		\[
		\langle F(q,v,S),v\rangle=0
		\qquad\text{for every }(q,v,S)\in\T Q\times\mathbb R.
		\]
		This tests the covector $F(q,v,S)$ only on the actual
		mechanical velocity $v$. It can still act nontrivially on a
		virtual displacement $\delta q$. See also
		Corollary~\ref{cor:NET_CK_force_decomposition}.
	\end{rem}
	
	We now return to the variational constraint $C_V$ and
	examine whether its admissible virtual displacements
	can be described by a distribution on the thermodynamic
	configuration manifold $\mathcal Q$.
	
	Although $C_V$ is a smooth vector subbundle of
	$\tau_{\mathcal Q}^*(\T\mathcal Q)$, this does not imply
	that it is the pullback of a distribution on $\mathcal Q$.
	Such a distribution would be a smooth vector subbundle
	$D\subset\T\mathcal Q$ satisfying
	\[
	C_V=\tau_{\mathcal Q}^*D,
	\]
	or, equivalently,
	\[
	C_V(u_x)=D_x
	\qquad
	\text{for every }x\in\mathcal Q
	\text{ and every }u_x\in\T_x\mathcal Q.
	\]
	
	\begin{rem}\label{rem:NET_gyroscopic_force}
		The kinematic constraint records only the pairing of $F/T$ with
		$v$. For a fixed temperature law, adding a force that annihilates
		$v$ preserves $C_K$ and can still alter $C_V(u_x)$.
	\end{rem}
	\begin{exmp}[Gyroscopic forces]
		\label{ex:NET_gyroscopic_descent}
		Let $\alpha_S\in\Omega^2(Q)$ be a smooth
		$S$-dependent family of two-forms and define
		\[
		F^{\mathrm{gyro}}(q,v,S):=\iota_v\alpha_S(q),
		\qquad
		\langle F^{\mathrm{gyro}}(q,v,S),\delta q\rangle
		=
		\alpha_S(q)(v,\delta q).
		\]
		By skew-symmetry,
		\[
		\langle F^{\mathrm{gyro}}(q,v,S),v\rangle
		=
		\alpha_S(q)(v,v)=0.
		\]
		Thus the force is weakly dissipative, with equality at every
		velocity. For every smooth positive temperature we have
		\[
		\sigma\equiv0,
		\qquad
		C_K=\ker\d S.
		\]
		Every admissible trajectory therefore has constant entropy.
		The variational constraint is
		\[
		T(q,v,S)\,\delta S
		+
		\alpha_S(q)(v,\delta q)=0.
		\]
		At $v=0_q$, this reduces to $\delta S=0$,
		so every virtual displacement $(\delta q,0)$
		is admissible.
		If $\alpha_S(q)\neq0$, there exist
		$v,\delta q\in\T_qQ$ such that
		\[
		\alpha_S(q)(v,\delta q)\neq0.
		\]
		The same virtual displacement $(\delta q,0)$
		is then not admissible at this velocity.
		Hence the space of admissible virtual displacements
		depends on the mechanical velocity at each state
		$(q,S)$ where $\alpha_S(q)\neq0$.
		
		Consequently, when the family $\alpha_S$ is not
		identically zero, the force laws
		$F^{\mathrm{gyro}}=\iota_v\alpha_S$ and
		$F\equiv0$ yield the same entropy
		production and the same kinematic constraint,
		but different variational constraints.
	\end{exmp}

	The fiber $C_V(u_x)$ lies in $\T_x\mathcal Q$. To obtain a
	distribution on $\T\mathcal Q$, whose fiber at $u_x$ lies in
	$\T_{u_x}(\T\mathcal Q)$, we lift these virtual spaces by the
	tangent map of $\tau_{\mathcal Q}$.
	
	\subsection{Semibasic formulation and descent of the variational constraint}
	\label{subsec:thermo_state_space_reduction}
	We associate with the constraint covector section
	$\boldsymbol{\Theta}_{\mathrm{NET}}$ a semibasic
	one-form on $\T\mathcal Q$, whose kernel defines
	the distribution induced by $C_V$.
	This construction allows the admissible virtual
	spaces to depend on velocity.
	We then characterize when these spaces depend
	only on the thermodynamic configuration $(q,S)$,
	so that $C_V$ descends to a distribution on
	$\mathcal Q$.
	This additional property is equivalent to
	basicness of the normalized constraint one-form.
	
	Recall that a one-form $\alpha\in\Omega^1(\T\mathcal Q)$
	is called \emph{semibasic} with respect to
	$\tau_{\mathcal Q}\colon\T\mathcal Q\to\mathcal Q$
	if it annihilates the vertical bundle
	\[
	\mathcal V(\T\mathcal Q)
	:=
	\ker(\T\tau_{\mathcal Q}).
	\]
	In the induced coordinates $(q^i,S,v^i,W)$, this is
	equivalent to the local expression
	\[
	\alpha
	=
	A_i(q,S,v,W)\, \d q^i
	+
	B(q,S,v,W)\, \d S.
	\]
	The form $\alpha$ is called \emph{basic} if there exists
	$\alpha_0\in\Omega^1(\mathcal Q)$ such that
	\[
	\alpha=\tau_{\mathcal Q}^*\alpha_0.
	\]
	Equivalently, a semibasic form is basic precisely when
	its coefficients are independent of the fiber variables
	$(v^i,W)$.
	
	Denote by $\Omega_{\mathrm{sb}}^1(\T\mathcal Q)$ the space
	of semibasic one-forms on $\T\mathcal Q$.
	There is a canonical identification
	\[
	\Gamma\bigl(\tau_{\mathcal Q}^*(\T^*\mathcal Q)\bigr)
	\simeq
	\Omega_{\mathrm{sb}}^1(\T\mathcal Q),
	\]
	which assigns to a section $\boldsymbol{\eta}$,
	with $\boldsymbol{\eta}(u_x)\in\T_x^*\mathcal Q$,
	the semibasic one-form
	\[
	\widehat{\boldsymbol{\eta}}_{u_x}
	=
	\bigl(\T_{u_x}\tau_{\mathcal Q}\bigr)^*
	\boldsymbol{\eta}(u_x)
	\in \T_{u_x}^*(\T\mathcal Q).
	\]
	Applying this identification to the constraint section
	$\boldsymbol{\Theta}_{\mathrm{NET}}$ gives the semibasic
	constraint one-form
	\[
	\widehat{\boldsymbol{\Theta}}_{\mathrm{NET}}
	\in\Omega^1_{\mathrm{sb}}(\T\mathcal Q), \qquad
	\widehat{\boldsymbol{\Theta}}_{\mathrm{NET},u_x}
	=
	\bigl(\T_{u_x}\tau_{\mathcal Q}\bigr)^*
	\boldsymbol{\Theta}_{\mathrm{NET}}(u_x).
	\]
	Thus, it evaluates a tangent vector to $\T\mathcal Q$
	by applying the constraint covector to its projection
	onto $\T_x\mathcal Q$.
	In the induced coordinates $(q^i,S,v^i,W)$,
	\[
	\widehat{\boldsymbol{\Theta}}_{\mathrm{NET}}
	=
	\frac{\partial L}{\partial S}(q,v,S)\,\d S
	-
	F_i(q,v,S)\,\d q^i.
	\]
	The coefficients are independent of $W$. Dependence on $v$
	can obstruct basicness.
	
	Under the standing temperature assumption,
	\[
	\widehat{\boldsymbol{\Theta}}_{\mathrm{NET}}
	\left(\frac{\partial}{\partial S}\right)
	=
	-T\neq0.
	\]
	Consequently, it is nowhere vanishing and defines
	a smooth corank-one distribution on $\T\mathcal Q$:
	\[
	\widehat{\Delta}_{\mathrm{NET}}
	:=
	\ker\widehat{\boldsymbol{\Theta}}_{\mathrm{NET}}
	\subset\T(\T\mathcal Q).
	\]
	By construction,
	\begin{equation}
		\widehat{\Delta}_{\mathrm{NET}}(u_x)
		=
		\bigl(\T_{u_x}\tau_{\mathcal Q}\bigr)^{-1}
		\bigl(C_V(u_x)\bigr).
		\label{eq:NET_semibasic_distribution_relation}
	\end{equation}
	Thus, $\widehat{\Delta}_{\mathrm{NET}}$ contains
	the vertical bundle, and its projection under
	$\T_{u_x}\tau_{\mathcal Q}$ recovers the admissible
	virtual displacements $C_V(u_x)$ at each $u_x$.
	
	\medskip
	
\begin{figure}[!t]
		\centering
		\resizebox{\linewidth}{!}{%
			\begin{tikzpicture}[
				x=0.94cm,y=0.74cm,>=Stealth,
				ambient/.style={
					draw=teal!45!black,
					fill=teal!3,
					line width=0.5pt
				},
				base/.style={
					draw=teal!55!black,
					fill=teal!9,
					line width=0.5pt
				},
				axis/.style={
					->,draw=black!55,line width=0.45pt
				},
				projection/.style={
					->,draw=teal!75!black,line width=0.75pt
				},
				allowed/.style={
					draw=teal!75!black,line width=1.1pt
				},
				every node/.style={font=\scriptsize},
				heading/.style={
					font=\footnotesize\bfseries,
					align=center
				}
				]
				
				\foreach \a in {0,4.8,9.6} {
					\draw[ambient]
					(\a-2.05,-0.35) rectangle (\a+2.05,2.72);
					
					\draw[base]
					(\a-1.65,-1.62) -- (\a+1.35,-1.62)
					-- (\a+1.70,-1.10) -- (\a-1.30,-1.10)
					-- cycle;
					
					\draw[projection]
					(\a,-0.35) -- (\a,-1.32);
					
					\fill[teal!75!black]
					(\a,-1.36) circle (1.5pt);
				}
				
				\node[heading] at (0,3.65)
				{(a) Kinematic constraint};
				\node at (0,3.08)
				{ambient space $\T\mathcal Q$};
				\node at (0,2.43)
				{fibre $\T_x\mathcal Q$ over $x$};
				
				\draw[axis] (-1.45,0.60) -- (1.45,0.60)
				node[right] {$v$};
				\draw[axis] (0,0.28) -- (0,1.97)
				node[left] {$W$};
				
				\draw[
				draw=orange!75!black,
				line width=1.1pt,
				domain=-1.18:1.18,
				samples=65,
				smooth
				]
				plot (\x,{0.60+0.74*\x*\x});
				
				\node[text=orange!75!black] at (0.90,2.03)
				{$C_K\cap\T_x\mathcal Q$};
				\node at (0,0.08)
				{$W=cv^2$};
				
				\node[right] at (0.15,-0.62)
				{$\tau_{\mathcal Q}$};
				\node[right] at (0.08,-1.34)
				{$x$};
				\node at (0,-1.94)
				{base $\mathcal Q$};
				
				\begin{scope}[shift={(4.8,0)}]
					
					\node[heading] at (0,3.65)
					{(b) Variational constraint};
					\node at (0,3.08)
					{ambient space
						$\T\mathcal Q\times_{\mathcal Q}\T\mathcal Q$};
					\node at (0,2.43)
					{fibre $\T_x\mathcal Q$ over $u_x$};
					
					\draw[axis] (-1.45,0.90) -- (1.45,0.90)
					node[right] {$\delta q$};
					\draw[axis] (-0.15,0.27) -- (-0.15,2.02)
					node[left] {$\delta S$};
					
					\draw[allowed]
					(-1.22,0.258) -- (1.10,1.65);
					
					\node[text=teal!75!black] at (1.02,1.99)
					{$C_V(u_x)$};
					\node at (0,0.08)
					{$\delta S=cv\,\delta q$};
					
					\node[right] at (0.15,-0.62)
					{$ \operatorname{pr}_1$};
					\node[right] at (0.08,-1.34)
					{$u_x$};
					\node at (0,-1.94)
					{base $\T\mathcal Q$};
					
				\end{scope}
				
				\begin{scope}[shift={(9.6,0)}]
					
					\node[heading] at (0,3.65)
					{(c) Lifted distribution};
					\node at (0,3.08)
					{ambient space $\T(\T\mathcal Q)$};
					\node at (0,2.43)
					{fibre $\T_{u_x}(\T\mathcal Q)$ over $u_x$};
					
					\draw[axis] (-1.69,1.21) -- (-0.28,1.21)
					node[below] {$\delta q$};
					\draw[axis] (-1.04,0.71) -- (-1.04,1.94)
					node[left] {$\delta S$};
					
					\draw[allowed]
					(-1.62,0.862) -- (-0.43,1.576);
					
					\node at (0.03,1.28) {$\times$};
					
					\draw[base]
					(0.35,0.88) -- (1.42,1.10)
					-- (1.69,1.78) -- (0.62,1.56)
					-- cycle;
					
					\draw[projection]
					(0.93,1.28) -- (1.50,1.40);
					\draw[projection]
					(0.93,1.28) -- (1.12,1.77);
					
					\node at (1.56,1.07) {$\delta v$};
					\node at (1.34,2.00) {$\delta W$};
					
					\node[text=teal!75!black] at (0,0.40)
					{$\widehat{\Delta}_{\mathrm{NET}}(u_x)$};
					\node at (0,-0.12)
					{$\delta v,\delta W$ are free};
					
					\node[right] at (0.15,-0.62)
					{$\tau_{\T\mathcal Q}$};
					\node[right] at (0.08,-1.34)
					{$u_x$};
					\node at (0,-1.94)
					{base $\T\mathcal Q$};
					
				\end{scope}
			\end{tikzpicture}%
		}
		
		\caption{Constraint geometry for viscous friction.
			Each panel depicts a selected fibre of the indicated
			bundle. The kinematic constraint is a parabola,
			the variational space is a line, and the lifted
			distribution is a three-dimensional hyperplane.
			The middle and right panels depict a fixed $u_x$
			with $v>0$.
			The downward arrows are the bundle projections,
			with $\operatorname{pr}_1(u_x,\delta x)=u_x$.
			The product representation
			$\widehat{\Delta}_{\mathrm{NET}}(u_x)
			\cong C_V(u_x)\times\mathbb R^2$
			in the right panel uses the induced coordinates
			$(q,S,v,W)$.}
		\label{fig:NET_constraint_spaces}
	\end{figure}
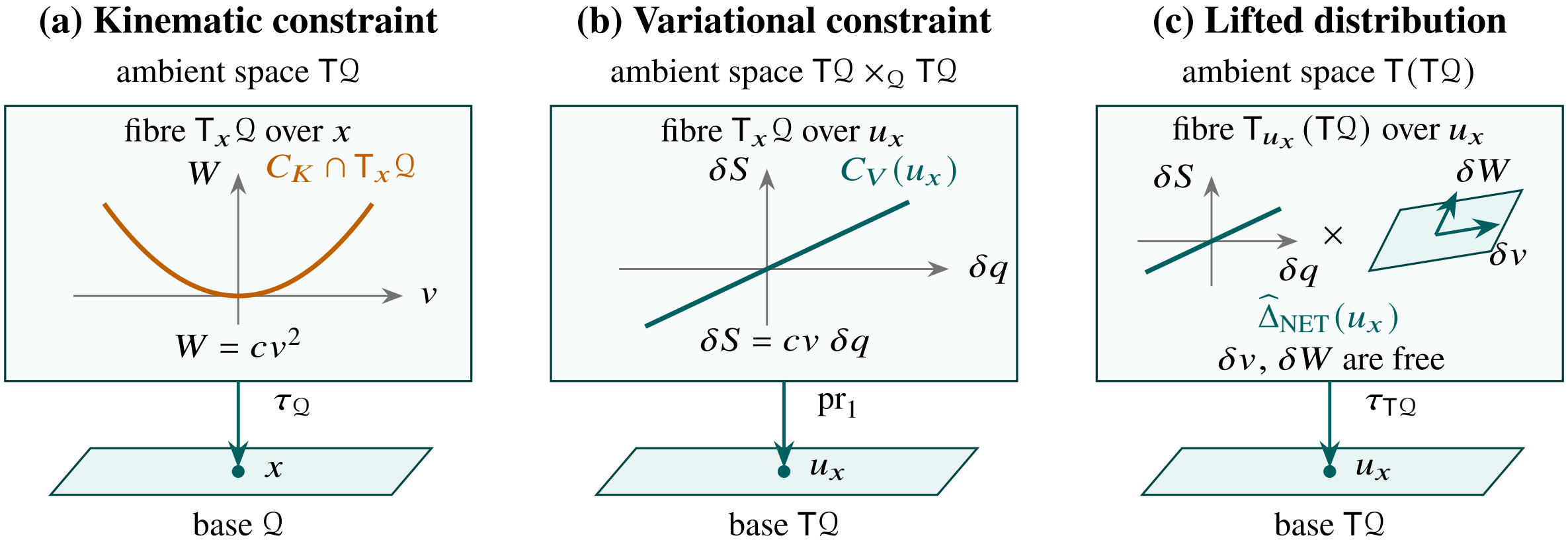

	The distinction between the kinematic constraint,
	the variational spaces, and the induced distribution
	on $\T\mathcal Q$ is illustrated in
	Figure~\ref{fig:NET_constraint_spaces}.
	Consider $Q=\mathbb R$, so that
	$\mathcal Q=\mathbb R^2$, and the viscous force
	\[
	\frac{F^{\mathrm{fr}}}{T}
	=-c(q,S)v\,\d q,
	\qquad c(q,S)>0.
	\]
	At a fixed state $x=(q,S)$, write $c=c(q,S)$.
	The kinematic constraint is $W=cv^2$, whereas
	the variational constraint at $u_x=(v,W)$ is
	$\delta S=cv\,\delta q$.
	The induced distribution imposes the latter relation
	on tangent vectors to $\T\mathcal Q$, leaving
	the vertical components $\delta v,\delta W$ unrestricted.

	Thus, $C_K$ need not be a distribution on
	$\mathcal Q$, while $\widehat{\Delta}_{\mathrm{NET}}$
	is a smooth distribution on $\T\mathcal Q$.
	The tangent map defining the lift is
	$\T_{u_x}\tau_{\mathcal Q}$, which sends
	$(\delta q,\delta S,\delta v,\delta W)$ to
	$(\delta q,\delta S)$.
	It is distinct from the bundle projection
	$\tau_{\T\mathcal Q}$ shown in the right panel,
	which records the base point $u_x$.

	\medskip
	
	We normalize the semibasic constraint form
	using the standing assumption $T>0$:
	\begin{equation}
		\widehat{\boldsymbol{\vartheta}}_{\mathrm{NET}}
		:=
		-\frac{1}{T}\,
		\widehat{\boldsymbol{\Theta}}_{\mathrm{NET}}
		=
		\d S+
		\frac{ F_i(q,v,S)}{T(q,v,S)}
		\,\d q^i.
		\label{eq:NET_normalized_constraint_form}
	\end{equation}
	This normalization fixes the coefficient of $\d S$
	without changing the admissible directions:
	\[
	\widehat{\boldsymbol{\vartheta}}_{\mathrm{NET}}
	\left(\frac{\partial}{\partial S}\right)=1,
	\qquad
	\ker\widehat{\boldsymbol{\vartheta}}_{\mathrm{NET}}
	=
	\widehat{\Delta}_{\mathrm{NET}}.
	\]
	Multiplication by a nowhere-vanishing scalar function preserves
	the kernel, even when the function depends on velocity. Setting the coefficient of
	$\d S$ to one removes this freedom.
	
	For any $Z_{u_x}\in\T_{u_x}(\T\mathcal Q)$ satisfying
	$\T_{u_x}\tau_{\mathcal Q}(Z_{u_x})=u_x$,
	the characterization~\eqref{eq:NET_CK_covector}
	can equivalently be written as
	\[
	u_x\in C_K
	\quad\Longleftrightarrow\quad
	Z_{u_x}\in\widehat{\Delta}_{\mathrm{NET}}(u_x)
	\quad\Longleftrightarrow\quad
	\widehat{\boldsymbol{\vartheta}}_{\mathrm{NET},u_x}
	(Z_{u_x})=0.
	\]
	
	This characterization is independent of the choice
	of $Z_{u_x}$: any two such lifts differ by a
	vertical vector, which the semibasic form
	$\widehat{\boldsymbol{\vartheta}}_{\mathrm{NET}}$
	annihilates.
	
	\smallskip
	The semibasic description above fits within the
	generalized Chetaev framework
	of~\cite{ASDLL21}, in which a prescribed
	semibasic one-form determines both the admissible
	variations and the kinematic constraint.
	Here, the normalized semibasic one-form
	$\widehat{\boldsymbol{\vartheta}}_{\mathrm{NET}}$
	encodes the admissible variations and velocities
	through
	\[
	\delta S+\frac{\langle  F,\delta q\rangle}{T}=0,
	\qquad
	W+\frac{\langle  F,v\rangle}{T}=0,
	\]
	respectively.
	These are precisely the constraints $C_V$ and $C_K$
	used here.
	Their relation agrees with that between variational
	and phenomenological constraints in the
	thermodynamic formulation of~\cite{GBY18}.

	The following lemma characterizes descent for a general smooth
	thermodynamic force $F$.
	
	\begin{lem}
		\label{lem:NET_state_space_reduction}
		Under the standing temperature assumption,
		$C_V$ descends to a smooth corank-one distribution
		$\Delta_{\mathcal Q}$ on $\mathcal Q$ if and only if
		$ F/T$ is independent of the mechanical
		velocity $v$.
		
		When this condition holds, write
		$ F/T=\beta(q,S)$,
		regarding $\beta$ as a one-form on $\mathcal Q$
		with $\beta(\partial/\partial S)=0$, and set
		\[
		\boldsymbol{\vartheta}_{\mathrm{NET}}
		:=\d S+\beta.
		\]
		Then
		\[
		\widehat{\boldsymbol{\vartheta}}_{\mathrm{NET}}
		=
		\tau_{\mathcal Q}^*
		\boldsymbol{\vartheta}_{\mathrm{NET}},
		\qquad
		\Delta_{\mathcal Q}
		=
		\ker\boldsymbol{\vartheta}_{\mathrm{NET}}
		=
		C_K,
		\]
		with $C_V(u_x)=\Delta_{\mathcal Q}(x)$
		for every $u_x\in\T_x\mathcal Q$.
	\end{lem}
	\begin{proof}
		At fixed $x=(q,S)$, the space $C_V(u_x)$ is the graph of
		the covector $-F(q,v,S)/T(q,v,S)$. Thus $C_V$ descends
		exactly when $F/T$ is independent of $v$. In that case,
		its common value $\beta(q,S)$ is smooth by restriction to
		the zero section, and the normalized form is
		$\tau_{\mathcal Q}^*(\d S+\beta)$. By the diagonal
		description~\eqref{eq:NET_CK_abstract},
		$C_K=\ker(\d S+\beta)=\Delta_{\mathcal Q}$.
	\end{proof}

	Thus, descent is equivalent to basicness of
	the normalized semibasic constraint form
	$\widehat{\boldsymbol{\vartheta}}_{\mathrm{NET}}$
	with respect to $\tau_{\mathcal Q}$.
	This characterization will be used in the analysis
	of involutivity of
	$\widehat{\Delta}_{\mathrm{NET}}$
	in Theorem~\ref{thm:NET_integrability}.
	
	\begin{rem}
		On full velocity fibers, descent of $C_V$ makes $C_K$ a
		distribution. Example~\ref{ex:NET_gyroscopic_descent} shows
		why the reverse implication can fail. Linearity of $\sigma_x$
		controls only the pairing of $F/T$ with $v$, while descent
		requires the entire covector to be independent of $v$.
	\end{rem}

	\section{The Dirac structure induced by the variational constraint}
	\label{sec:NET_Dirac}

	Following~\cite{GBY18}, we construct the Dirac structure induced by
	$C_V$ on the Pontryagin bundle of a simple adiabatically closed
	system. We use the semibasic description of
	Section~\ref{sec:thermo_constraints} to relate Courant integrability
	on the Pontryagin bundle to Frobenius integrability of
	$\widehat{\Delta}_{\mathrm{NET}}$ on $\T\mathcal Q$.
	Throughout this construction $T>0$, and $F$ is a general smooth
	thermodynamic force. We impose weak dissipativity only when drawing
	conclusions about the sign of internal entropy production.

	\subsection{Dirac structures and the Dorfman bracket}
	\label{subsec:Dirac_preliminaries}
	
	Let $M$ be a smooth manifold. Its Pontryagin bundle
	\[
	\mathcal P(M):=\T M\oplus_ M\T^*M
	\]
	carries the canonical symmetric pairing
	\[
	\langle\!\langle (X,\alpha),(Y,\beta)\rangle\!\rangle
	:=
	\alpha(Y)+\beta(X).
	\]
	The Dorfman bracket on $\Gamma(\mathcal P(M))$ is
	defined by
	\[
	\lcf (X,\alpha),(Y,\beta)\rcf
	:=
	\bigl([X,Y],\,\mathcal L_X\beta-\iota_Y\d\alpha\bigr);
	\]
	see~\cite{Dorfman93,Co90}.
	
	Throughout this paper, integrability is imposed
	separately from the definition of a Dirac structure.
	
	\begin{defn}
		A \emph{Dirac structure} on $M$ is a smooth maximally
		isotropic subbundle
		\[
		\D\subset\mathcal P(M),
		\qquad
		\D=\D^\perp.
		\]
		It is called \emph{ Courant integrable} if its sections are
		closed under the Dorfman bracket,\footnote{
			On sections of an isotropic subbundle, the Dorfman
			bracket coincides with its skew-symmetrization,
			the Courant bracket.
			Thus closure under either bracket gives the same
			integrability condition.}
		that is,
		\[
		\lcf\Gamma(\D),\Gamma(\D)\rcf
		\subset\Gamma(\D).
		\]
	\end{defn}
	
	We use the Dirac structure induced by a distribution and a two-form,
	as in~\cite{Co90,GBY18}.
	
	Let $\Delta\subset\T M$ be a smooth vector subbundle,
	let $\Delta^\circ\subset\T^*M$ denote its annihilator,
	and let $\omega\in\Omega^2(M)$.
	Then
	\begin{equation}
		\D_{\Delta,\omega}
		:=
		\left\{
		(X,\alpha)\in\T M\oplus_ M\T^*M
		\;\middle|\;
		X\in\Delta,\quad
		\alpha-\iota_X\omega\in\Delta^\circ
		\right\}
		\label{eq:distribution_two_form_Dirac}
	\end{equation}
	is a Dirac structure.
	If, in addition, $\d\omega=0$, then
	\[
	\D_{\Delta,\omega}\text{ is integrable}
	\quad\Longleftrightarrow\quad
	\Delta\text{ is involutive}.
	\]
	When $\d\omega=0$ and $\Delta$ is involutive, each integral leaf
	carries the closed two-form obtained by restricting $\omega$.
	
	For the thermodynamic system, the base manifold of the Dirac
	structure is itself a Pontryagin bundle. We describe its
	distribution and two-form below.

	\subsection{The thermodynamic construction on the Pontryagin bundle}
	\label{subsec:NET_Pontryagin}
	
	Following \cite{GBY18}, we construct the
	distribution induced by $C_V$ on the Pontryagin bundle
	\[
	\mathcal P:=\T\mathcal Q\oplus_\mathcal Q\T^*\mathcal Q.
	\]
	For $z=(u_x,p_x)\in\mathcal P$, denote the natural
	projections by
	\[
	\pi_{(\mathcal P,\T\mathcal Q)}(z)=u_x,
	\qquad
	\pi_{(\mathcal P,\T^*\mathcal Q)}(z)=p_x,
	\]
	and set
	\[
	\pi_{(\mathcal P,\mathcal Q)}
	:=
	\tau_{\mathcal Q}\circ
	\pi_{(\mathcal P,\T\mathcal Q)}.
	\]
	Thus, $\pi_{(\mathcal P,\mathcal Q)}(z)=x$.
	With $x=(q,S)$, the induced coordinates on $\mathcal P$
	are written as
	\[
	z=(q,S,v,W,p,\Lambda),
	\]
	where $u_x=(v,W)$ and $p_x=(p,\Lambda)$.
	
	The variational constraint defines
	\begin{equation}
		\Delta_{\mathcal P}(z)
		:=
		\bigl(\T_z\pi_{(\mathcal P,\mathcal Q)}\bigr)^{-1}
		\bigl(C_V(u_x)\bigr).
		\label{eq:DeltaP_CV}
	\end{equation}
	Thus, a tangent vector at $z$ belongs to
	$\Delta_{\mathcal P}(z)$ precisely when its projection
	to $\T_x\mathcal Q$ is an admissible virtual
	displacement at $u_x$.
	
	By~\eqref{eq:NET_semibasic_distribution_relation}
	and the chain rule, this definition can equivalently
	be expressed using the lifted distribution
	$\widehat{\Delta}_{\mathrm{NET}}$ as
	\[
	\Delta_{\mathcal P}(z)
	=
	\bigl(\T_z\pi_{(\mathcal P,\T\mathcal Q)}\bigr)^{-1}
	\bigl(\widehat{\Delta}_{\mathrm{NET}}(u_x)\bigr).
	\]
	In particular,
	\[
	\Delta_{\mathcal P}
	=
	\ker\!\left(
	\pi_{(\mathcal P,\T\mathcal Q)}^*
	\widehat{\boldsymbol{\Theta}}_{\mathrm{NET}}
	\right).
	\]
	Since $\widehat{\boldsymbol{\Theta}}_{\mathrm{NET}}$
	is nowhere vanishing and
	$\pi_{(\mathcal P,\T\mathcal Q)}$ is a submersion,
	the pulled-back form is nowhere vanishing.
	Hence $\Delta_{\mathcal P}$ is a smooth corank-one
	distribution on $\mathcal P$.
	
	For an open thermodynamic velocity domain
	$\mathcal U\subset\T\mathcal Q$, the same construction is made on
	$\pi_{(\mathcal P,\T\mathcal Q)}^{-1}(\mathcal U)$, with
	$\widehat{\Delta}_{\mathrm{NET}}$ restricted to $\mathcal U$.

	\smallskip
	Let $\Omega_{\T^*\mathcal Q}$ be the canonical symplectic
	form on $\T^*\mathcal Q$. Its pullback defines the
	presymplectic form
	\[
	\omega_{\mathcal P}
	:=
	\pi_{(\mathcal P,\T^*\mathcal Q)}^*
	\Omega_{\T^*\mathcal Q}.
	\]
	In the induced coordinates,
	$
	\omega_{\mathcal P}
	=
	\d q^i\wedge\d p_i+\d S\wedge\d\Lambda.
	$
	Applying~\eqref{eq:distribution_two_form_Dirac} gives
	the thermodynamic Dirac structure
	\[
	\D_{\mathrm{NET}}
	:=
	\D_{\Delta_{\mathcal P},\omega_{\mathcal P}}
	\subset
	\T\mathcal P\oplus_\mathcal P\T^*\mathcal P.
	\]
	To recall its dynamical role, define the generalized energy
	\[
	\mathcal E(z)
	:=
	\langle p_x,u_x\rangle-L(u_x).
	\]
	In coordinates, this reads
	\[
	\mathcal E(q,S,v,W,p,\Lambda)
	=
	\langle p,v\rangle+\Lambda W-L(q,v,S).
	\]
	The external mechanical force determines the one-form
	\[
	F_{\mathcal P}^{\mathrm{ext}}
	=
	F_i^{\mathrm{ext}}(q,v,S)\,\d q^i,
	\]
	which is semibasic with respect to
	$\pi_{(\mathcal P,\mathcal Q)}$.
	The forced Dirac equation is
	\begin{equation}
		\left(
		\dot z(t),
		\d\mathcal E(z(t))
		-
		F_{\mathcal P}^{\mathrm{ext}}(z(t))
		\right)
		\in
		\D_{\mathrm{NET}}(z(t)).
		\label{eq:Dirac_dynamics}
	\end{equation}
	
	We recall the correspondence established in~\cite{GBY18}
	between the thermodynamic evolution equations and their
	Dirac formulation on the Pontryagin bundle $\mathcal P$.
	
	\begin{prop}[Gay--Balmaz--Yoshimura]
		\label{prop:NET_Dirac_dynamics}
		Assume $P_H^{\mathrm{ext}}=0$.
		A smooth curve
		\[
		z(t)=(q(t),S(t),v(t),W(t),p(t),\Lambda(t))
		\in\mathcal P
		\]
		satisfies the Dirac system~\eqref{eq:Dirac_dynamics}
		if and only if its projection $(q(t),S(t))$ satisfies
		the thermodynamic evolution equations
		\eqref{eq:NET_evolution_mechanical}
		and~\eqref{eq:NET_evolution_entropy}, and
		\[
		v=\dot q,
		\qquad
		W=\dot S,
		\qquad
		p=\frac{\partial L}{\partial v}(q,\dot q,S),
		\qquad
		\Lambda=0.
		\]
		Consequently, every smooth solution of the adiabatically
		closed thermodynamic evolution equations admits a unique
		lift to a solution of the Dirac system.
		The lift is specified by the displayed identities even when the
		Lagrangian is degenerate.
	\end{prop}
	
	The constraint descriptions of Section~\ref{sec:thermo_constraints}
	give a geometric interpretation of this correspondence.
	Along a Dirac solution $z(t)$, let
	\[
	x=\pi_{(\mathcal P,\mathcal Q)}(z),
	\qquad
	u_x=\pi_{(\mathcal P,\T\mathcal Q)}(z).
	\]
	The identities $v=\dot q$ and $W=\dot S$ imply $u_x=\dot x$.
	By~\eqref{eq:DeltaP_CV}, the velocity condition therefore reads
	\[
	\dot z\in\Delta_{\mathcal P}(z)
	\quad\Longleftrightarrow\quad
	\dot x\in C_V(\dot x)
	\quad\Longleftrightarrow\quad
	\dot x\in C_K,
	\]
	where the last equivalence follows from
	$C_K=\operatorname{diag}^{-1}(C_V)$.
	Thus the distributional condition in the Dirac inclusion gives the
	adiabatic entropy balance. 
	Since $C_K=\operatorname{graph}(\sigma)$, the condition
	$\dot x=(\dot q,\dot S)\in C_K$ reads
	\[
	\dot S=\sigma(q,\dot q,S)
	=-\frac{\langle F(q,\dot q,S),\dot q\rangle}{T(q,\dot q,S)}.
	\]
	By the definition of $\D_{\mathrm{NET}}$, the covector part
	of the Dirac inclusion can be written as
	\[
	\d\mathcal E(z)-F_{\mathcal P}^{\mathrm{ext}}(z)
	-\iota_{\dot z}\omega_{\mathcal P}(z)
	\in\Delta_{\mathcal P}^\circ(z).
	\]
	Along the solution, we have
	\[
	\Delta_{\mathcal P}^\circ(z)
	=
	\bigl(\T_z\pi_{(\mathcal P,\mathcal Q)}\bigr)^*
	C_V^\circ(\dot x),
	\qquad
	C_V^\circ(\dot x)
	=
	\operatorname{span}
	\{\boldsymbol{\Theta}_{\mathrm{NET}}(\dot x)\}\,.
	\]
	Thus $\d\mathcal E-F_{\mathcal P}^{\mathrm{ext}}
	-\iota_{\dot z}\omega_{\mathcal P}$ is a multiple of the
	normalized generator $\d S+(F_i/T)\,\d q^i$. Comparing the $\d v^i$, $\d W$,
	$\d p_i$ and $\d\Lambda$ coefficients gives
	$p=\partial L/\partial v$, $\Lambda=0$, $v=\dot q$ and $W=\dot S$,
	respectively. The $\d S$-coefficient is then
	$\dot\Lambda-\partial L/\partial S=T$. Hence the multiplier is $T$,
	and comparison of the $\d q^i$-coefficients gives
	\[
	\dot p_i-\frac{\partial L}{\partial q^i}-F_i^{\mathrm{ext}}=F_i.
	\]
	With $p=\partial L/\partial v$ and $v=\dot q$, this is
	equation~\eqref{eq:NET_evolution_mechanical}.
	
	Since $v=\dot q$, $p=\partial L/\partial v$ and $\Lambda=0$,
	the generalized energy along a Dirac solution coincides with
	$E_L(q,\dot q,S)$ from~\eqref{eq:thermodynamic_energy}.
	Isotropy of $\D_{\mathrm{NET}}$ gives
	$
	\bigl(\d\mathcal E(z)-F_{\mathcal P}^{\mathrm{ext}}(z)\bigr)
	(\dot z)=0,
	$
	so along such a solution
	\[
	\frac{\d}{\d t}E_L(q,\dot q,S)
	= F_{\mathcal P}^{\mathrm{ext}}(z)(\dot z)
	= \langle F^{\mathrm{ext}}(q,\dot q,S),\dot q\rangle.
	\]
	This is the adiabatic energy balance~\eqref{eq:energy_balance}.
	Both this identity and the entropy balance~\eqref{eq:entropy_production}
	hold for a general $F$, independently of Courant integrability.
	If $F=F^{\mathrm{fr}}$ is weakly dissipative, $T>0$ further gives
	$\dot S=\sigma(q,\dot q,S)\geq0$.

	\begin{rem}
		\label{rem:NET_Dirac_integrability}
		Courant integrability on the Pontryagin bundle can be checked
		on the thermodynamic tangent bundle. More precisely,
		\[
		\begin{aligned}
			\D_{\mathrm{NET}}\text{ is integrable}
			&\quad\Longleftrightarrow\quad
			\Delta_{\mathcal P}\text{ is involutive}
			\\
			&\quad\Longleftrightarrow\quad
			\widehat{\Delta}_{\mathrm{NET}}\text{ is involutive}.
		\end{aligned}
		\]
		The first equivalence follows from the integrability
		criterion for a Dirac structure induced by a
		distribution and a closed two-form, since
		$\d\omega_{\mathcal P}=0$.
		For the second equivalence, set
		$\pi=\pi_{(\mathcal P,\T\mathcal Q)}$ and
		$\eta=\widehat{\boldsymbol{\Theta}}_{\mathrm{NET}}$.
		The Frobenius obstruction for $\ker(\pi^*\eta)$ is
		\[
		(\pi^*\eta)\wedge\d(\pi^*\eta)=\pi^*(\eta\wedge\d\eta).
		\]
		Pullback by the surjective submersion $\pi$ is injective on
		forms. Thus this obstruction vanishes exactly when
		$\eta\wedge\d\eta=0$, the Frobenius condition for
		$\widehat{\Delta}_{\mathrm{NET}}$.
		
	\end{rem}
	
	\begin{rem}
		\label{rem:NET_presymplectic_leaves}
		If $\D_{\mathrm{NET}}$ is integrable, the integral
		leaves of its characteristic distribution
		$\Delta_{\mathcal P}$ are its presymplectic leaves.
		For a leaf with natural immersion
		$\iota_{\mathscr L}:\mathscr L\to\mathcal P$,
		the induced two-form is
		\[
		\omega_{\mathscr L}
		=
		\iota_{\mathscr L}^{*}\omega_{\mathcal P},
		\qquad
		\d\omega_{\mathscr L}=0.
		\]
		Since every solution of
		\eqref{eq:Dirac_dynamics} satisfies
		$\dot z\in\Delta_{\mathcal P}$,
		it remains in the leaf through its initial point.
		On this leaf, the Dirac equation takes the form
		\[
		\iota_{\dot z}\omega_{\mathscr L}
		=
		\d\bigl(\mathcal E|_{\mathscr L}\bigr)
		-
		\iota_{\mathscr L}^{*}
		F_{\mathcal P}^{\mathrm{ext}}.
		\]
		The Dirac dynamics therefore admits a
		presymplectic formulation on each leaf.
	\end{rem}

	\section{Integrability and entropy production}
	\label{sec:NET_integrability}
	
	We continue with the Dirac formulation developed in the preceding
	sections for simple adiabatically closed systems. In the mechanical
	models considered there, friction is the only source of entropy
	production. The kinematic constraint $C_K$ encodes the entropy
	balance, and the variational constraint $C_V$ determines the
	virtual entropy variation $\delta S$ for each virtual mechanical
	displacement $\delta q$.
	
	The broader variational framework of Gay--Balmaz and
	Yoshimura~\cite{GBY17,GBY18} uses thermodynamic displacements
	to describe irreversible processes, including electrical
	resistance, chemical reactions, and matter transfer. The
	integrability criterion developed in this section applies whenever a single thermodynamic force covector determines the thermodynamic
	variational constraint in the form specified below. In
	Example~\ref{ex:NET_chemical_reaction}, the generalized
	coordinate is the extent of a chemical reaction.
	
	Whether or not $C_V$ descends to $\mathcal Q$, it defines a
	distribution $\widehat{\Delta}_{\mathrm{NET}}$ on the part of
	$\T\mathcal Q$ where the constitutive law is defined. We
	characterize the Frobenius integrability of this distribution
	and, equivalently, the integrability of the induced Dirac
	structure $\D_{\mathrm{NET}}$. We then examine how the
	constitutive law and its velocity domain determine when
	integrability forces entropy production to vanish throughout
	the domain and when it can coexist with positive entropy
	production.
	
	We first clarify the terminology used for dissipativity
	and thermodynamic friction. Following Marsden and
	Ratiu~\cite{MarsdenRatiu99}, we distinguish between
	dissipative and weakly dissipative forces. In both cases,
	the power inequality is imposed on the constitutive domain of the thermodynamic force.
	
	\begin{defn}[Dissipative and weakly dissipative forces]
		\label{def:NET_dissipative_forces}
		Let $M$ be a finite-dimensional configuration manifold,
		let $\mathcal U\subseteq\T M\times\mathbb R$ be open, and
		let $F:\mathcal U\to\T^*M$ be a smooth force satisfying
		$F(x,u,S)\in\T_x^*M$. The force $F$ is called
		\emph{dissipative} on $\mathcal U$ if
		\[
		\langle F(x,u,S),u\rangle<0
		\qquad
		\text{for every }(x,u,S)\in\mathcal U\text{ with }u\neq0.
		\]
		It is called \emph{weakly dissipative} on $\mathcal U$ if
		\[
		\langle F(x,u,S),u\rangle\leq0
		\qquad
		\text{for every }(x,u,S)\in\mathcal U.
		\]
	\end{defn}
	The strict inequality is imposed only at nonzero velocity.
	For a smooth force law defined near zero velocity, the power
	inequality at nearby velocities also constrains the force at
	rest, as shown in
	Lemma~\ref{lem:NET_dissipativity_zero_velocity}.
	
	For the one-dimensional viscous force in
	Figure~\ref{fig:NET_constraint_spaces}, the mechanical power
	is $-T(q,v,S)c(q,S)v^2$. Since $T$ and $c$ are positive,
	this force is dissipative on the full velocity fibers.
	
	For a simple adiabatically closed system in which a single
	thermodynamic force enters the thermodynamic constraint,
	weak dissipativity has a direct interpretation in terms
	of internal entropy production.
	
	\begin{defn}[Thermodynamic friction force for a simple system]
		Let $M$ be a finite-dimensional manifold of generalized
		configurations, let $\mathcal U\subseteq\T M\times\mathbb R$
		be open, and let $T:\mathcal U\to(0,\infty)$ be the
		temperature. Suppose that the thermodynamic variational
		constraint of a simple adiabatically closed system is
		\[
		T(x,u,S)\,\delta S
		+\langle F^{\mathrm{fr}}(x,u,S),\delta x\rangle=0,
		\qquad \delta x\in\T_xM,
		\]
		where $F^{\mathrm{fr}}:\mathcal U\to\T^*M$ is smooth and
		$F^{\mathrm{fr}}(x,u,S)\in\T_x^*M$.
		We call $F^{\mathrm{fr}}$ a \emph{thermodynamic friction force}
		on $\mathcal U$ if the associated entropy-production rate
		satisfies
		\[
		\sigma(x,u,S)
		:=-\frac{\langle F^{\mathrm{fr}}(x,u,S),u\rangle}
		{T(x,u,S)}
		\geq0
		\qquad
		\text{for every }(x,u,S)\in\mathcal U.
		\]
		A thermodynamic friction force is called \emph{nontrivial}
		on $\mathcal U$ if $F^{\mathrm{fr}}$ is nonzero at some
		state in $\mathcal U$.
	\end{defn}
	
	In the mechanical setting of the preceding sections, $M=Q$,
	$x=q$, and $u=v$. The thermodynamic friction force
	$F^{\mathrm{fr}}(q,v,S)\in\T_q^*Q$ enters $C_V$ through
	its virtual work $\langle F^{\mathrm{fr}},\delta q\rangle$
	and $C_K$ through its mechanical power
	$\langle F^{\mathrm{fr}},v\rangle$. Along an admissible
	curve, the entropy balance reads
	\[
	\dot S(t)=\sigma(q(t),\dot q(t),S(t)).
	\]
	Since $T>0$, nonnegative entropy production on $\mathcal U$
	is equivalent to weak dissipativity of the thermodynamic friction force.
	
	At any state where $F^{\mathrm{fr}}$ vanishes, its mechanical
	power and hence its entropy-production rate vanish. The
	gyroscopic force in Example~\ref{ex:NET_gyroscopic_descent}
	illustrates the failure of the converse. Its mechanical power
	vanishes identically. At a state where the force is nonzero,
	it annihilates the actual velocity $v$ and pairs nontrivially
	with some virtual displacement $\delta q$. Adding such a
	gyroscopic contribution to the thermodynamic friction force therefore changes $C_V$ at that state while preserving the
	entropy-production rate.
	
	Zero power at a nonzero velocity can also occur when the
	motion takes place in an undamped direction. Consider two
	sliders on ideal frictionless guides, with a viscous damper
	connecting only the first slider to a fixed support. The
	damper belongs to the adiabatically closed system, whose
	thermal state is described by a single entropy variable $S$.
	Let $Q=\mathbb R^2$, with $q^1$ and $q^2$ the positions of
	the two sliders, and let $\gamma:\mathbb R\to(0,\infty)$ be
	a smooth damping coefficient. The friction force and its
	mechanical power are
	\begin{equation}
		\label{eq:NET_directional_viscous_friction}
		F^{\mathrm{fr}}(q,v,S)=-\gamma(S)v^1\,\d q^1,
		\qquad
		\langle F^{\mathrm{fr}}(q,v,S),v\rangle
		=-\gamma(S)(v^1)^2.
	\end{equation}
	This force is weakly dissipative. When only the second slider
	moves, $v=(0,u)$ with $u\neq0$. The damper then exerts no
	force, and its power vanishes. Strict dissipativity therefore
	fails on any domain that admits such motion. Nevertheless,
	the force and its power vanish at exactly the same states,
	namely those for which $v^1=0$. This observation motivates
	the following definition.
	
	\begin{defn}[Zero-force property]
		\label{def:NET_thermodynamic_friction}
		A smooth weakly dissipative force $F:\mathcal U\to\T^*Q$
		satisfies the \emph{zero-force property} on $\mathcal U$ if,
		for every $(q,v,S)\in\mathcal U$,
		\[
		\langle F(q,v,S),v\rangle=0
		\quad\Longrightarrow\quad
		F(q,v,S)=0.
		\]
	\end{defn}
	Since $T>0$, a weakly dissipative thermodynamic friction force $F^{\mathrm{fr}}$ satisfies the zero-force property precisely
	when, at every state $(q,v,S)\in\mathcal U$,
	\[
	\sigma(q,v,S)=0
	\quad\Longleftrightarrow\quad
	F^{\mathrm{fr}}(q,v,S)=0.
	\]
	The second law requires $\sigma\geq0$. The implication from
	zero entropy production to zero force at the same state is an
	additional constitutive assumption.
	
	The two-slider model in~\eqref{eq:NET_directional_viscous_friction}
	shows that the zero-force property allows motion in an undamped
	direction. The property also allows a gyroscopic contribution
	to the thermodynamic force law. Such a contribution leaves the power
	unchanged, and the property holds provided that the total force
	vanishes wherever that power is zero, as in
	Example~\ref{ex:NET_gyroscopic_contact}. A gyroscopic force can itself be regarded as a thermodynamic friction force, since its mechanical power vanishes identically. Thus, it satisfies the weak dissipativity condition, although it produces no entropy.
	
	The directional viscous damping model
	in~\eqref{eq:NET_directional_viscous_friction}
	and the preceding gyroscopic example suggest that
	weakly dissipative forces satisfying the zero-force
	property form an intermediate class between dissipative
	and weakly dissipative forces.
	The following lemma establishes the remaining inclusion.

	\begin{lem}
		\label{lem:NET_dissipativity_zero_velocity}
		Let $\mathcal U\subseteq\T Q\times\mathbb R$ be open, and
		let $F:\mathcal U\to\T^*Q$ be a smooth weakly dissipative
		force. Then
		\[
		F(q,0,S)=0
		\qquad
		\text{whenever }(q,0,S)\in\mathcal U.
		\]
		Consequently, every smooth dissipative force on $\mathcal U$
		satisfies the zero-force property there.
	\end{lem}
	
	\begin{proof}
		Fix $(q,0,S)\in\mathcal U$. Since $\mathcal U$ is open,
		the power
		\[
		P(v)=\langle F(q,v,S),v\rangle
		\]
		is defined on a neighborhood of the origin in $\T_qQ$.
		Weak dissipativity gives $P(v)\leq0=P(0)$ on this
		neighborhood. Thus $P$ has a local maximum at the origin.
		For every $w\in\T_qQ$, differentiation gives
		\[
		0=DP(0)[w]=\langle F(q,0,S),w\rangle.
		\]
		Hence $F(q,0,S)=0$.
		
		If $F$ is dissipative, its power is strictly negative at
		every nonzero velocity in $\mathcal U$. At each zero velocity
		belonging to $\mathcal U$, the first assertion gives
		$F(q,0,S)=0$. Hence $F$ satisfies the zero-force property.
	\end{proof}

	\subsection{A general integrability criterion}
	\label{subsec:NET_integrability_criterion}
	
	We study the Frobenius integrability of the distribution
	$\widehat{\Delta}_{\mathrm{NET}}$ induced by $C_V$.
	In the preceding sections, the thermodynamic friction force
	$F^{\mathrm{fr}}$ enters both $C_V$ and $C_K$. Here we consider
	a general smooth force law $F:\mathcal U\to\T^*Q$,
	where $\mathcal U\subseteq\T Q\times\mathbb R$ is open and
	$F(q,v,S)\in\T_q^*Q$. We impose no sign condition on its
	power $\langle F(q,v,S),v\rangle$.
	
	At each $(q,v,S)\in\mathcal U$, the temperature
	$T(q,v,S)$ is positive, and the sole restriction on virtual
	displacements $(\delta q,\delta S)$ is
	\[
	T(q,v,S)\,\delta S+\langle F(q,v,S),\delta q\rangle=0.
	\]
	The corresponding kinematic constraint $C_K$ is obtained by
	setting $(\delta q,\delta S)=(v,\dot S)$.
	
	The same analysis applies when $q$ is a generalized coordinate,
	such as the extent of a chemical reaction, provided the constraints
	have the form above. We begin by examining how the dependence
	of the normalized covector $F/T$ on $v$ enters the Frobenius
	condition.
	
	\begin{lem}
		\label{lem:NET_velocity_obstruction}
		Under the standing temperature
		assumption~\eqref{temperature_assumption}, let
		$u_0\in\T\mathcal Q$ be a point in the domain of
		$\widehat{\Delta}_{\mathrm{NET}}$, with induced coordinates
		$(q_0,S_0,v_0,W_0)$. Suppose that
		\[
		\frac{\partial}{\partial v^j}
		\left(\frac{ F_i}{T}\right)
		(q_0,v_0,S_0)\neq0
		\]
		for some indices $i,j$. Then
		\[
		\left(
		\widehat{\boldsymbol{\vartheta}}_{\mathrm{NET}}
		\wedge
		\d\widehat{\boldsymbol{\vartheta}}_{\mathrm{NET}}
		\right)_{u_0}\neq0.
		\]
		Consequently, $\widehat{\Delta}_{\mathrm{NET}}$ fails to be
		involutive on every neighborhood of $u_0$.
	\end{lem}
	
	\begin{proof}
		In induced coordinates $(q^i,S,v^i,W)$, write
		\[
		a_i(q,v,S):=
		\frac{ F_i(q,v,S)}{T(q,v,S)}.
		\]
		By~\eqref{eq:NET_normalized_constraint_form},
		\[
		\widehat{\boldsymbol{\vartheta}}_{\mathrm{NET}}
		=\d S+a_k\,\d q^k,
		\qquad
		\d\widehat{\boldsymbol{\vartheta}}_{\mathrm{NET}}
		=\d a_k\wedge\d q^k.
		\]
		For fixed $i,j$, evaluation gives
		\[
		\left(
		\widehat{\boldsymbol{\vartheta}}_{\mathrm{NET}}
		\wedge
		\d\widehat{\boldsymbol{\vartheta}}_{\mathrm{NET}}
		\right)
		\left(
		\frac{\partial}{\partial S},
		\frac{\partial}{\partial q^i},
		\frac{\partial}{\partial v^j}
		\right)
		=-\frac{\partial a_i}{\partial v^j}.
		\]
		The right-hand side is nonzero at $u_0$ by hypothesis.
		Since $\widehat{\boldsymbol{\vartheta}}_{\mathrm{NET}}$
		is nowhere vanishing, the Frobenius criterion for its kernel
		gives the conclusion.
	\end{proof}
	
	\begin{exmp}[Velocity obstruction for a piston model]
		\label{ex:NET_piston_velocity_obstruction}
		The piston model of \cite{GBY18}
		has the viscous force law illustrated in
		Figure~\ref{fig:NET_constraint_spaces}. Its Lagrangian and
		friction force are
		\[
		L(x,v,S)=\frac12mv^2-U(x,S),
		\qquad
		F^{\mathrm{fr}}=-\lambda(x,S)v\,\d x,
		\]
		where $m>0$, $\lambda\geq0$ is smooth, and
		$T(x,S)=\partial_S U(x,S)>0$. Since
		\[
		\frac{\partial}{\partial v}
		\left(\frac{F_x^{\mathrm{fr}}}{T}\right)
		=-\frac{\lambda(x,S)}{T(x,S)},
		\]
		Lemma~\ref{lem:NET_velocity_obstruction} rules out local
		involutivity wherever $\lambda(x,S)>0$. In particular, at
		such a state with $v=0$, both the force and entropy production
		vanish, yet the velocity obstruction persists. Even in one
		mechanical dimension, the variational constraint can therefore
		fail to descend.
	\end{exmp}
	
	We apply Lemma~\ref{lem:NET_velocity_obstruction} to the
	single-reaction case of the chemical model of Gay--Balmaz
	and Yoshimura~\cite{GBY18}.
	
	\begin{exmp}[Failure of descent in a chemical reaction]
		\label{ex:NET_chemical_reaction}
		Consider a single reaction in a closed adiabatic system at
		fixed volume. The generalized coordinate $\psi$ is the extent
		of reaction, and $u$ denotes the reaction rate, with
		$u=\dot\psi$ along a solution. The Lagrangian and temperature
		are given by
		\[
		L(\psi,u,S)=-U(\psi,S),
		\qquad
		T(\psi,S)=\partial_S U(\psi,S)>0.
		\]
		For the linear chemical friction law
		\[
		F^{\mathrm{fr}}(\psi,u,S)
		=-\lambda(\psi,S)u\,\d\psi,
		\qquad \lambda(\psi,S)>0,
		\]
		the kinematic and variational constraints are
		\[
		T(\psi,S)\dot S=\lambda(\psi,S)u^2,
		\qquad
		T(\psi,S)\delta S=\lambda(\psi,S)u\,\delta\psi.
		\]
		Thus every nonzero reaction rate produces entropy. At fixed
		$(\psi,S)$, the second equation defines a line of virtual
		displacements whose slope varies with $u$. Indeed,
		\[
		\frac{\partial}{\partial u}
		\left(\frac{F^{\mathrm{fr}}_\psi}{T}\right)
		=-\frac{\lambda(\psi,S)}{T(\psi,S)}\neq0.
		\]
		By Lemma~\ref{lem:NET_velocity_obstruction}, the induced
		constraint distribution fails to be locally involutive at
		every point of its domain. Hence the associated thermodynamic
		Dirac structure is nonintegrable. Here the rate $u$ varies
		over the constitutive domain at fixed $(\psi,S)$, as required
		when testing descent of $C_V$.
	\end{exmp}
	
	The velocity obstruction also admits a
	contact-geometric interpretation.
	
	\begin{rem}
		\label{rem:NET_contact}
		The normalized constraint form is independent of the entropy
		velocity $W$ and annihilates $\partial/\partial W$.
		It therefore descends to the $(2n+1)$-dimensional manifold
		$N=\T Q\times\mathbb R$, where $n=\dim Q\geq1$.
		More precisely, under the projection
		\[
		r:\T\mathcal Q\longrightarrow N,
		\qquad
		r(q,S,v,W)=(q,v,S),
		\]
		we have
		\[
		\widehat{\boldsymbol{\vartheta}}_{\mathrm{NET}}
		=
		r^*\boldsymbol{\vartheta}_{\mathrm{NET}}^N,
		\qquad
		\boldsymbol{\vartheta}_{\mathrm{NET}}^N
		=
		\d S+\frac{ F_i}{T}\,\d q^i.
		\]
		If the constitutive law is defined on an open subset
		$\mathcal U\subseteq N$, these identities hold with $r$
		restricted to $r^{-1}(\mathcal U)$ and
		$\boldsymbol{\vartheta}_{\mathrm{NET}}^N$ defined on
		$\mathcal U$.
		The form $\boldsymbol{\vartheta}_{\mathrm{NET}}^N$ is contact
		precisely at the points where
		\[
		\det\!\left[
		\frac{\partial}{\partial v^j}
		\left(\frac{ F_i}{T}\right)
		\right]\neq0.
		\]
		Indeed, consider the map
		\[
		\Psi(q,v,S)
		=
		\left(q,-\frac{ F(q,v,S)}{T(q,v,S)},S\right)
		{}\in\T^*Q\times\mathbb R.
		\]
		If $\eta=\d S-p_i\,\d q^i$ denotes the canonical contact form
		on $\T^*Q\times\mathbb R$, then
		$\boldsymbol{\vartheta}_{\mathrm{NET}}^N=\Psi^*\eta$.
		Consequently,
		\[
		\boldsymbol{\vartheta}_{\mathrm{NET}}^N
		\wedge(\d\boldsymbol{\vartheta}_{\mathrm{NET}}^N)^n
		=
		\Psi^*\bigl(\eta\wedge(\d\eta)^n\bigr).
		\]
		Since $\eta\wedge(\d\eta)^n$ is a volume form, its pullback
		is nonzero precisely where $\d\Psi$ is invertible.
		As $\Psi$ preserves $q$ and $S$, this is equivalent to
		the determinant condition above.
	\end{rem}
	
	Thus, at every contact point $z\in N$ of
	$\boldsymbol{\vartheta}_{\mathrm{NET}}^N$, the velocity derivative
	of $ F/T$ is invertible, and the obstruction of
	Lemma~\ref{lem:NET_velocity_obstruction} applies.
	By Remark~\ref{rem:NET_Dirac_integrability}, no point lying
	over $z$ admits a neighborhood on which $\D_{\mathrm{NET}}$
	is integrable.
	For $n=1$, the contact criterion and the velocity obstruction
	coincide. For $n>1$, the velocity obstruction also occurs
	when the derivative has rank strictly between $0$ and $n$.
	
	\smallskip

	For a linear viscous law
	$F_i^{\mathrm{fr}}=-R_{ij}(q,S)v^j$ with $T=T(q,S)>0$,
	the velocity derivative of $F^{\mathrm{fr}}/T$ is $-R/T$.
	Hence the contact criterion holds exactly where $R$ has full
	rank. The two-dimensional friction law
	\eqref{eq:NET_directional_viscous_friction} is of this form
	with $R=\operatorname{diag}(\gamma(S),0)$.
	Wherever $\gamma(S)>0$, this matrix has rank one, so the
	velocity obstruction holds and the contact criterion fails.

	\smallskip
	
	The Lagrangian evolution formulation of
	\cite{ASLLD20,ASDLL21} uses the one-form
	\[
	\eta_L=\d S-\frac{\partial L}{\partial v^i}\,\d q^i.
	\]
	For a contact Lagrangian $L$, the authors of~\cite{ASDLL21}
	characterize the integral curves of the evolution vector field
	by applying the generalized Chetaev principle to the extended
	Lagrangian with constraint form $r^*\eta_L$.

	Our normalized constraint form
	$\boldsymbol{\vartheta}_{\mathrm{NET}}^N$ coincides with
	$\eta_L$ precisely for constitutive laws satisfying
	\[
	\frac{ F_i}{T}
	=-\frac{\partial L}{\partial v^i}.
	\]
	Under this relation, the map $\Psi$ in
	Remark~\ref{rem:NET_contact} is the Legendre map of $L$,
	so the contact criterion reduces to nonsingularity of the
	velocity Hessian of $L$.
	For a general constitutive law, contactness is determined
	by the velocity derivative of $ F/T$ and
	requires no regularity assumption on $L$.
	
	\medskip
	
	The following theorem characterizes involutivity of
	$\widehat{\Delta}_{\mathrm{NET}}$ on $\T\mathcal Q$
	in terms of descent to $\mathcal Q$ and the Frobenius
	condition for the descended distribution.
	
	\begin{thm}
		\label{thm:NET_integrability}
		Suppose that the constitutive law is defined on
		$\T Q\times\mathbb R$ and satisfies the standing temperature
		assumption~\eqref{temperature_assumption}. Then the following
		statements are equivalent.
		
		\begin{enumerate}
			\item
			The distribution $\widehat{\Delta}_{\mathrm{NET}}$
			is involutive on $\T\mathcal Q$.
			
			\item
			The variational constraint $C_V$ descends to a smooth
			involutive distribution $\Delta_{\mathcal Q}$
			on $\mathcal Q$, that is,
			\[
			C_V=\tau_{\mathcal Q}^*\Delta_{\mathcal Q}.
			\]
			\item
			There exists a smooth $S$-dependent family of one-forms
			$\beta(\,\cdot\,,S)$ on $Q$ such that
			\[
			\frac{ F(q,v,S)}{T(q,v,S)}
			=\beta(q,S)
			\qquad\text{for every }(q,v,S)\in\T Q\times\mathbb R,
			\]
			and
			\begin{equation}
				\d_Q\beta=\beta\wedge\partial_S\beta.
				\label{eq:NET_state_frobenius_condition}
			\end{equation}
		\end{enumerate}
		We regard $\beta$ as a one-form on $\mathcal Q$ by setting
		$\beta(\partial_S)=0$. In local coordinates on $Q$, write
		$\beta=\beta_i(q,S)\,\d q^i$. Then
		\eqref{eq:NET_state_frobenius_condition} reads
		\[
		\partial_i\beta_j-\partial_j\beta_i
		=
		\beta_i\,\partial_S\beta_j
		-
		\beta_j\,\partial_S\beta_i,
		\qquad 1\leq i<j\leq n.
		\]
		Here $\d_Q$ denotes exterior differentiation on $Q$
		with $S$ fixed, $\partial_i:=\partial/\partial q^i$,
		and $\partial_S\beta$ denotes differentiation
		of the family $\beta(\,\cdot\,,S)$ with respect to $S$.
		
		When these conditions hold, the descended distribution is
		\[
		\Delta_{\mathcal Q}
		=
		\ker\boldsymbol{\vartheta}_{\mathrm{NET}}
		=
		\ker(\d S+\beta)
		=
		C_K.
		\]
	\end{thm}
	
	\begin{proof}
		Suppose that \textup{(1)} holds.
		By the contrapositive of
		Lemma~\ref{lem:NET_velocity_obstruction},
		the velocity derivative of $F/T$ vanishes
		everywhere.
		Since the mechanical velocity fibers are connected,
		$F/T$ is independent of $v$.\footnote{In general,
			vanishing of the velocity derivative ensures only
			constancy on each connected component of a
			velocity fiber.
			See Remark~\ref{rem:NET_fiber_connectedness}.}
		Lemma~\ref{lem:NET_state_space_reduction}
		then shows that $C_V$ descends to a smooth
		distribution $\Delta_{\mathcal Q}$ on $\mathcal Q$.
		
		Under descent, the normalized constraint forms satisfy
		\[
		\widehat{\boldsymbol{\vartheta}}_{\mathrm{NET}}
		=
		\tau_{\mathcal Q}^*\boldsymbol{\vartheta}_{\mathrm{NET}}.
		\]
		Since $\tau_{\mathcal Q}$ is a surjective submersion,
		the Frobenius condition for
		$\widehat{\Delta}_{\mathrm{NET}}$ holds if and only if
		it holds for $\Delta_{\mathcal Q}$. This proves the
		equivalence of \textup{(1)} and \textup{(2)}.
		
		To prove the equivalence of \textup{(2)} and \textup{(3)},
		recall from Lemma~\ref{lem:NET_state_space_reduction}
		that $C_V$ descends precisely when $ F/T$
		is independent of $v$. In that case,
		$\boldsymbol{\vartheta}_{\mathrm{NET}}=\d S+\beta$,
		where $\beta$ is the resulting smooth $S$-dependent family
		of one-forms on $Q$. Hence
		\[
		\d\beta=\d_Q\beta+\d S\wedge\partial_S\beta,
		\]
		and the Frobenius expression expands as
		\[
		\boldsymbol{\vartheta}_{\mathrm{NET}}
		\wedge\d\boldsymbol{\vartheta}_{\mathrm{NET}}
		=
		\beta\wedge\d_Q\beta
		+
		\d S\wedge
		\bigl(\d_Q\beta-\beta\wedge\partial_S\beta\bigr).
		\]
		Contracting with $\partial/\partial S$ gives
		$\d_Q\beta-\beta\wedge\partial_S\beta$.
		Thus the Frobenius condition implies
		\[
		\d_Q\beta=\beta\wedge\partial_S\beta.
		\]
		Conversely, this identity gives
		$\beta\wedge\d_Q\beta
		=\beta\wedge\beta\wedge\partial_S\beta=0$,
		so both terms in the expansion vanish.
		This proves the equivalence of \textup{(2)} and \textup{(3)}.
		Finally, $\Delta_{\mathcal Q}=C_K$ follows from
		Lemma~\ref{lem:NET_state_space_reduction}.
	\end{proof}
	
	Theorem~\ref{thm:NET_integrability} allows smooth velocity-dependent
	constitutive laws. Integrability on full velocity fibers requires
	their normalized covector $F/T$ to be independent of $v$.
	The viscous piston and the single chemical reaction illustrate this
	restriction. Where the viscous or chemical friction coefficient is positive,
	the normalized force varies linearly with the rate, so the
	obstruction persists even at zero rate.
	
	On an open constitutive domain $\mathcal U$, the criterion
	holds locally. To determine whether the local one-forms define
	a single $\beta$ on the projection of $\mathcal U$ to $\mathcal Q$,
	fix $(q,S)$ and consider the velocity slice
	\[
	\mathcal U_{q,S}
	:=\{v\in\T_qQ:(q,v,S)\in\mathcal U\}.
	\]
	Involutivity implies that the velocity derivative of $F/T$
	vanishes on $\mathcal U$. Thus $F/T$ is constant on each
	connected component of $\mathcal U_{q,S}$. It descends globally
	if and only if these values agree across all components of
	each nonempty slice. This agreement is automatic for connected
	slices. Under descent, $C_K$ consists of the vectors in
	$\ker(\d S+\beta)$ with $v\in\mathcal U_{q,S}$.
	
	Under descent, the general
	criterion~\eqref{eq:NET_state_frobenius_condition}
	can also be expressed directly in terms of the
	thermodynamic force and temperature, even when these
	depend individually on velocity.
	Writing $F=F_i\,\d q^i$
	and substituting $\beta_i= F_i/T$ gives
	\[
	\begin{aligned}
		&T\bigl(
		\partial_i F_j
		-\partial_j F_i
		\bigr)
		+ F_i\,\partial_jT
		- F_j\,\partial_iT
		\\
		&\qquad=
		F_i\,\partial_S F_j
		- F_j\,\partial_S F_i,
		\qquad 1\leq i<j\leq n.
	\end{aligned}
	\]
	This identity is evaluated at each $(q,v,S)$,
	with the mechanical velocity coordinates held
	fixed in all derivatives.
	\medskip
	
	Under the equivalent conditions of
	Theorem~\ref{thm:NET_integrability}, the descended distribution
	$\Delta_{\mathcal Q}$ defines a foliation of $\mathcal Q$
	by hypersurfaces.
	By the Frobenius theorem, each point of $\mathcal Q$ has a
	neighbourhood $U$ on which there exist a smooth submersion
	$\Phi:U\to\mathbb R$ and a nowhere-vanishing smooth function
	$\mu:U\to\mathbb R$ such that
	\[
	\boldsymbol{\vartheta}_{\mathrm{NET}}
	=\d S+\beta
	=\mu\,\d\Phi.
	\]
	On the full velocity fibers of the theorem,
	\[
	C_K|_U=\Delta_{\mathcal Q}|_U=\ker\d\Phi,
	\]
	and the local leaves are the connected components
	of the level hypersurfaces
	\[
	\Sigma_c=\{x\in U:\Phi(x)=c\}.
	\]
	
	Let $\gamma(t)=(q(t),S(t))$ be an adiabatically admissible
	state curve in $U$, so $\dot\gamma(t)\in C_K(\gamma(t))$.
	Since $\d S+\beta=\mu\,\d\Phi$, we obtain
	\[
	\frac{\d}{\d t}\Phi(\gamma(t))
	=
	\frac{1}{\mu(\gamma(t))}
	(\d S+\beta)_{\gamma(t)}(\dot\gamma(t))
	=0.
	\]
	Thus $\gamma$ remains in the local leaf through its initial
	state for as long as it stays in $U$. This confinement follows
	from the kinematic constraint alone. The equations of motion
	determine which admissible curves are solutions.

	The corresponding local leaves on $\T\mathcal Q$ and on the
	Pontryagin bundle $\mathcal P$ are the connected components
	of the respective inverse images
	\[
	\begin{aligned}
		\widehat\Sigma_c
		&=\tau_{\mathcal Q}^{-1}(\Sigma_c),\\
		\mathcal L_c
		&=\pi_{(\mathcal P,\T\mathcal Q)}^{-1}
		(\widehat\Sigma_c)
		=\pi_{(\mathcal P,\mathcal Q)}^{-1}(\Sigma_c),
	\end{aligned}
	\]
	where
	\[
	\pi_{(\mathcal P,\mathcal Q)}
	=
	\tau_{\mathcal Q}\circ
	\pi_{(\mathcal P,\T\mathcal Q)}.
	\]
	They are tangent to $\widehat\Delta_{\mathrm{NET}}$
	and $\Delta_{\mathcal P}$, respectively.
	By Remark~\ref{rem:NET_presymplectic_leaves}, the connected
	components of $\mathcal L_c$ are local pieces of the
	presymplectic leaves of $\mathcal D_{\mathrm{NET}}$.

	\smallskip
	
	On each leaf in $\mathcal Q$, the entropy $S$ can locally
	be expressed as a smooth function of the mechanical
	configuration $q$. Indeed, since $\beta(\partial_S)=0$,
	evaluating $\d S+\beta=\mu\,\d\Phi$ on $\partial_S$ gives
	\[
	1=\mu\,\partial_S\Phi,
	\qquad\text{hence}\qquad
	\partial_S\Phi=\frac{1}{\mu}\neq0.
	\]
	By the implicit function theorem, after shrinking $U$ if
	necessary, the leaf equation $\Phi(q,S)=c$ is equivalent
	to $S=s(q,c)$, where $s$ is smooth and satisfies
	\[
	\Phi(q,s(q,c))=c.
	\]
	
	An initial state $(q_0,S_0)\in U$ fixes the leaf label
	$c_0=\Phi(q_0,S_0)$.
	Hence every adiabatically admissible curve through
	$(q_0,S_0)$ satisfies
	\[
	S(t)=s(q(t),c_0)
	\]
	for as long as it stays in $U$.

	Conversely, let $q(t)$ be a smooth mechanical curve in the
	domain of $s(\cdot,c_0)$ with $q(t_0)=q_0$, and set
	$S(t)=s(q(t),c_0)$. Then $S(t_0)=S_0$ and
	$\Phi(q(t),S(t))=c_0$. Differentiating the latter identity
	along the curve and using $\d S+\beta=\mu\,\d\Phi$ gives
	\[
	\dot S(t)+\beta_i(q(t),S(t))\,\dot q^i(t)
	=
	\mu(q(t),S(t))
	\frac{\d}{\d t}\Phi(q(t),S(t))
	=0.
	\]
	Thus $S(t)=s(q(t),c_0)$ is the unique entropy curve with
	initial value $S_0$ for which $(q(t),S(t))$ satisfies the
	kinematic constraint in $U$.
	On a restricted constitutive domain $\mathcal U$, provided
	that $C_V$ descends to an involutive distribution, the same
	local reconstruction applies to curves for which
	$(q(t),\dot q(t),s(q(t),c_0))\in\mathcal U$ throughout the
	interval.
	
	Substituting $S=s(q,c_0)$ into the mechanical equations
	therefore eliminates entropy as an independent variable.
	The resulting equations may still be implicit.
	
	\begin{rem}
		For the thermodynamic specialization $F=F^{\mathrm{fr}}$,
		consider an admissible motion starting at $(q_0,S_0)$ at time
		$t_0$ and remaining in the graph neighbourhood $U$ throughout
		$[t_0,t_1]$. Put $c_0=\Phi(q_0,S_0)$. The entropy balance
		$\dot S=\sigma$ and the leaf equation give
		\[
		\int_{t_0}^{t_1}\sigma(q(t),\dot q(t),S(t))\,\d t
		=S(t_1)-S_0=s(q(t_1),c_0)-S_0.
		\]
		Thus the initial state and final mechanical configuration
		determine the net entropy change within this neighbourhood.
		If the force is weakly dissipative along the motion and
		$q(t_1)=q_0$, then $S(t_1)=S_0$. Since $S$ is nondecreasing,
		it is constant on $[t_0,t_1]$, and entropy production vanishes
		throughout the motion.
		
	\end{rem}
	
	\begin{rem}
		\label{rem:NET_geometric_dynamical_integrability}
		Theorem~\ref{thm:NET_integrability} characterizes the
		involutivity of $\widehat{\Delta}_{\mathrm{NET}}$ and,
		equivalently in the present construction, the integrability
		of the induced Dirac structure $\mathcal D_{\mathrm{NET}}$.
		When the equivalent conditions of the theorem hold,
		$\Phi$ is a local first integral of the adiabatic dynamics.
		In a foliation chart, its value labels the leaf containing
		the motion.
		Whether the equations of motion on that leaf can be solved
		by quadratures is a separate question.
	\end{rem}

	A specialization of the piston equations in
	Example~\ref{ex:NET_piston_velocity_obstruction} illustrates
	how the dynamics can be integrated by quadratures even when
	the constraint distribution fails to be involutive. Take
	\[
	\lambda(x,S)=\lambda_0>0,
	\qquad
	U(x,S)=U_{\mathrm{th}}(S),
	\qquad
	U_{\mathrm{th}}'(S)>0.
	\]
	The pressure force $-\partial_xU$ then vanishes. In the
	absence of external mechanical forcing, the equations
	reduce to
	\[
	m\ddot x=-\lambda_0\dot x,
	\qquad
	\frac{\d}{\d t}U_{\mathrm{th}}(S(t))
	=\lambda_0\dot x^2.
	\]
	For initial data $x(0)=x_0$, $\dot x(0)=v_0$, and
	$S(0)=S_0$, integration gives
	\[
	\begin{aligned}
		x(t)
		&=x_0+\frac{mv_0}{\lambda_0}
		\bigl(1-e^{-\lambda_0t/m}\bigr),\\
		U_{\mathrm{th}}(S(t))
		&=U_{\mathrm{th}}(S_0)
		+\frac{mv_0^2}{2}
		\bigl(1-e^{-2\lambda_0t/m}\bigr).
	\end{aligned}
	\]
	Since $U_{\mathrm{th}}'>0$, the second relation determines
	$S(t)$ by inversion for as long as its right-hand side
	lies in the range of $U_{\mathrm{th}}$.
	For this piston, the velocity derivative of the normalized
	friction component is $-\lambda_0/U_{\mathrm{th}}'(S)$,
	which is nonzero everywhere. Hence, by
	Lemma~\ref{lem:NET_velocity_obstruction},
	$\widehat{\Delta}_{\mathrm{NET}}$ is nowhere involutive
	and $\mathcal D_{\mathrm{NET}}$ is nonintegrable.
	
	\medskip
	
	Once $C_V$ descends to $\mathcal Q$, the descended distribution
	$\ker(\d S+\beta)$ is involutive precisely when $\beta$
	satisfies~\eqref{eq:NET_state_frobenius_condition}.
	The following corollary gives two special cases.
	
	\begin{cor}
		\label{cor:NET_integrable_descended_cases}
		Suppose that $C_V$ descends to $\Delta_{\mathcal Q}$.
		\begin{enumerate}
			\item
			If $\dim Q=1$, the distribution
			$\Delta_{\mathcal Q}$ is involutive.
			
			\item
			Suppose that
			\[
			\beta=h(q,S)\,\eta,
			\]
			where $h\in C^\infty(\mathcal Q)$ and
			$\eta\in\Omega^1(Q)$ is closed, viewed as a one-form
			on $\mathcal Q$ by pullback along the projection
			$(q,S)\mapsto q$.
			Then $\Delta_{\mathcal Q}$ is involutive if and only if
			\[
			\d_Qh\wedge\eta=0.
			\]
		\end{enumerate}
	\end{cor}
	
	\begin{proof}
		For \textup{(1)}, the manifold $\mathcal Q$ has
		dimension two, so
		\[
		\boldsymbol{\vartheta}_{\mathrm{NET}}
		\wedge\d\boldsymbol{\vartheta}_{\mathrm{NET}}=0
		\]
		for dimensional reasons.
		
		For \textup{(2)}, closedness of $\eta$ and its
		independence of $S$ give
		\[
		\d_Q\beta=\d_Qh\wedge\eta,
		\qquad
		\beta\wedge\partial_S\beta
		=h(\partial_Sh)\,\eta\wedge\eta=0.
		\]
		The conclusion follows from
		Theorem~\ref{thm:NET_integrability}.
	\end{proof}
	
	The condition in part~\textup{(2)} holds automatically
	when $h=h(S)$.
	More generally, whenever $\d_Qh\wedge\eta=0$, we have
	$\d_Q\beta=0$. Locally there is then a smooth function
	$f(q,S)$ such that $\beta=\d_Qf$. Multiplication by the
	temperature can destroy this exactness in the mechanical
	variables, as illustrated by
	Example~\ref{ex:NET_nonpotential_integrable_pistons}.
	If $T=T(S)$, the force itself has a local potential, since
	\[
	F
	=
	T(S)\,\d_Qf
	=
	\d_Q\bigl(T(S)f(q,S)\bigr).
	\]
	
	\medskip
	
	The relation between force potentials and integrability
	can be made explicit in the following two cases.
	In both cases, we assume $T=T(S)>0$ and impose no sign
	condition on the mechanical power.
	
	\medskip
	\noindent
	\emph{(1) Forces depending only on the mechanical configuration.}
	Suppose that
	\[
	F= F(q).
	\]
	Then descent holds, with
	\[
	\beta(q,S)=\frac{F(q)}{T(S)}.
	\]
	Since
	\[
	\d_Q\beta
	=
	\frac{1}{T(S)}\,\d_Q F,
	\qquad
	\partial_S\beta
	=
	-\frac{T'(S)}{T(S)}\,\beta,
	\]
	we have $\beta\wedge\partial_S\beta=0$.
	The Frobenius criterion therefore reduces to
	$\d_Q F=0$. In this case, integrability
	is equivalent to the existence of a local force potential
	near each point of $Q$.

	When this condition holds, write locally
	$F=\d_Qf(q)$ and define
	\[
	H(S):=\int_{S_*}^{S}T(\xi)\,\d\xi.
	\]
	Then
	\[
	\boldsymbol{\vartheta}_{\mathrm{NET}}
	=
	\d S+\frac{\d_Qf}{T(S)}
	=
	\frac{1}{T(S)}
	\,\d\bigl(H(S)+f(q)\bigr).
	\]
	Consequently, one may take
	\[
	\Phi(q,S)=H(S)+f(q),
	\qquad
	\mu(q,S)=\frac{1}{T(S)}.
	\]
	The local leaves are the connected components
	of the level sets
	\[
	H(S)+f(q)=c.
	\]
	Since $H'(S)=T(S)>0$, entropy is reconstructed by
	\[
	S=H^{-1}\bigl(c-f(q)\bigr),
	\]
	where the inverse is taken on the chosen
	entropy neighbourhood.
	This closedness criterion applies to the
	Coulomb-friction models in
	Examples~\ref{ex:NET_sliding_contact}
	and~\ref{ex:NET_constant_load_sliding}
	on their respective restricted velocity domains.
	
	\medskip
	\noindent
	\emph{(2) Entropy-dependent potential forces.}
	Suppose instead that
	\[
	F=\d_Q\Psi(q,S).
	\]
	Descent again holds, and
	\[
	\beta=\frac{1}{T(S)}\,\d_Q\Psi,
	\qquad
	\d_Q\beta=0.
	\]
	However,
	\[
	\beta\wedge\partial_S\beta
	=
	\frac{1}{T(S)^2}
	\,\d_Q\Psi\wedge\d_Q(\partial_S\Psi).
	\]
	Hence the Frobenius criterion is equivalent to
	\[
	\d_Q\Psi\wedge\d_Q(\partial_S\Psi)=0.
	\]
	For example, the condition holds whenever
	\[
	\Psi(q,S)=a(S)\psi(q),
	\]
	for smooth functions $a$ and $\psi$, since
	$\d_Q\Psi$ and $\d_Q(\partial_S\Psi)$ are both
	proportional to $\d_Q\psi$.
	This is a special case of
	Corollary~\ref{cor:NET_integrable_descended_cases}
	\textup{(2)}, with $h=a(S)/T(S)$ and $\eta=\d_Q\psi$.

	The following example shows that a potential
	force need not satisfy this compatibility
	condition, even when the temperature is constant.
	
	\begin{exmp}[Exactness in the mechanical variables]
		\label{ex:NET_exact_nonintegrability}
		Let $Q=\mathbb R^2$ with coordinates $(x,y)$,
		take $T=T_0>0$, and consider the potential force
		\[
		F
		=
		T_0\,\d_Q(x+Sy).
		\]
		Its normalized covector is
		\[
		\beta
		=
		\frac{ F}{T_0}
		=
		\d_Q(x+Sy)
		=
		\d x+S\,\d y.
		\]
		Since this ratio is independent of velocity,
		$C_V$ descends globally to
		\[
		\Delta_{\mathcal Q}
		=
		\ker(\d S+\d x+S\,\d y).
		\]
		However,
		\[
		\d_Q\beta=0,
		\qquad
		\beta\wedge\partial_S\beta
		=
		\d x\wedge\d y\neq0.
		\]
		Thus, although $\beta$ is exact in the mechanical variables
		for every fixed $S$, the distribution $\Delta_{\mathcal Q}$
		is nowhere involutive by Theorem~\ref{thm:NET_integrability}.
		The force also fails weak dissipativity on the full
		mechanical velocity fibers, since its power
		\[
		\langle F,v\rangle
		=
		T_0(v^x+Sv^y)
		\]
		takes both signs at each fixed $(x,y,S)$ as $v$ varies.
	\end{exmp}

	\subsection{Integrability under dissipativity}
	\label{subsec:NET_dissipativity}
	
	Let $F(q,v,S)\in\T_q^*Q$ be the smooth thermodynamic force
	of the preceding subsection, defined on $\T Q\times\mathbb R$,
	with $T(q,v,S)>0$. We first characterize the forces for which
	$C_K$ is a distribution. We then examine how weak dissipativity
	on the full mechanical velocity fibers constrains $C_K$, the
	descent of $C_V$ to $\mathcal Q$, and the integrability of
	$\mathcal D_{\mathrm{NET}}$. Finally, we interpret these results
	in terms of entropy production when the thermodynamic force
	represents thermodynamic friction.

	\begin{cor}
		\label{cor:NET_CK_force_decomposition}
		Under the standing temperature assumption,
		$C_K$ is a smooth corank-one distribution if and
		only if the normalized force covector admits
		a decomposition
		\[
		\frac{F(q,v,S)}{T(q,v,S)}
		=
		b(q,S)+G(q,v,S),
		\]
		where $b(\,\cdot\,,S)$ is a smooth
		$S$-dependent one-form on $Q$ and
		$G:\T Q\times\mathbb R\to\T^*Q$
		is a smooth fiber-preserving map satisfying
		\[
		\langle G(q,v,S),v\rangle=0
		\qquad
		\text{for every }(q,v,S)\in\T Q\times\mathbb R.
		\]
		If $C_K$ is a distribution and $F$ is weakly dissipative on
		the full velocity fibers, then $b\equiv0$ and $C_K=\ker\d S$.
		The zero-power component $G$ may still be nonzero.
	\end{cor}
	
	\begin{proof}
		By Lemma~\ref{lem:NET_CK_distribution},
		$C_K$ is a distribution if and only if
		$\sigma_x$ is linear for every $x=(q,S)$.
		In this case, define
		\[
		b(q,S):=-\sigma_x,
		\qquad
		G:=F/T-b.
		\]
		These are smooth and satisfy
		$\langle G(q,v,S),v\rangle=0$.
		Conversely, the stated decomposition gives
		\[
		\sigma_x(v)=-\langle b(q,S),v\rangle,
		\]
		which is linear in $v$.
		
		Under full-fiber dissipativity,
		Lemma~\ref{lem:NET_CK_distribution}
		gives $\sigma\equiv0$ whenever $C_K$ is
		a distribution, and hence $b\equiv0$.
	\end{proof}

	In the decomposition above, the zero-power
	component $G$ does not affect $C_K$, but it
	still enters the variational constraint.
	By Lemma~\ref{lem:NET_state_space_reduction},
	$C_V$ descends if and only if $F/T$,
	and hence $G$, is independent of velocity.
	A velocity-independent covector that annihilates
	every $v\in\T_qQ$ must vanish.
	Thus descent is equivalent to $G\equiv0$,
	in which case $b$ coincides with the one-form
	$\beta$ of that lemma.
	
	\begin{cor}
		\label{cor:NET_dissipative_integrability}
		Suppose that
		\[
		\left\langle  F(q,v,S),v\right\rangle
		\leq 0
		\qquad
		\text{for every }(q,v,S)\in\T Q\times\mathbb R.
		\]
		Then, under the standing temperature
		assumption~\eqref{temperature_assumption},
		the following statements are equivalent:
		\begin{enumerate}
			\item
			The variational constraint $C_V$ descends
			to $\mathcal Q$.
			\item
			$F\equiv0$.
			\item
			The induced structure $\mathcal D_{\mathrm{NET}}$
			is integrable.
		\end{enumerate}
	\end{cor}
	
	\begin{proof}
		Assume \textup{(1)}.
		By Lemma~\ref{lem:NET_state_space_reduction},
		the covector $F/T$ is independent of $v$. Write it as
		$\beta(q,S)\in\T_q^*Q$. Since $T>0$, weak dissipativity gives
		\[
		\langle\beta(q,S),v\rangle\leq0
		\qquad\text{for every }v\in\T_qQ.
		\]
		Applying this inequality to $-v$ gives the reverse inequality
		at $v$. Thus $\beta(q,S)=0$ for each $(q,S)$, and $F\equiv0$.
		This proves \textup{(1)}$\Rightarrow$\textup{(2)}.
		
		If \textup{(2)} holds, then
		\[
		\widehat{\boldsymbol{\vartheta}}_{\mathrm{NET}}
		=\d S,
		\]
		whose kernel is involutive.
		Remark~\ref{rem:NET_Dirac_integrability}
		therefore gives \textup{(3)}.
		Finally, $\textup{(3)}\Rightarrow\textup{(1)}$
		follows from
		Remark~\ref{rem:NET_Dirac_integrability}
		and Theorem~\ref{thm:NET_integrability}.
	\end{proof}
	
	On full mechanical velocity fibers, descent of
	$C_V$ and weak dissipativity alone force
	$F\equiv0$.
	Neither corollary requires the zero-force property.
	In particular, every weakly dissipative constitutive
	law $F\not\equiv0$ yields an induced Dirac structure
	that is not integrable on the full Pontryagin
	bundle $\mathcal P$.
	This includes every strictly dissipative law
	when $\dim Q\geq1$.
	
	For the thermodynamic interpretation, we now specialize the force entering the constraints to the thermodynamic friction force $F^{\textrm{fr}}$.
	In the simple adiabatically closed systems
	considered here, this force accounts for all
	entropy production, with
	\[
	\sigma(q,v,S)
	=-\frac{\langle F^{\mathrm{fr}}(q,v,S),v\rangle}
	{T(q,v,S)}.
	\]
	Under the hypotheses of
	Corollary~\ref{cor:NET_dissipative_integrability},
	integrability implies $F^{\mathrm{fr}}\equiv0$
	and hence $\sigma\equiv0$.
	The variational and kinematic constraints reduce
	to $\delta S=0$ and $\dot S=0$, respectively.
	Thus, the irreversible interaction represented
	by the thermodynamic friction force is absent, and every
	admissible motion is isentropic.
	
	The full-fiber hypothesis is essential.
	On a restricted velocity domain, a strictly
	dissipative force may yield a variational
	constraint that descends to a noninvolutive
	distribution, as in
	Example~\ref{ex:NET_sliding_contact}.
	It may also yield an integrable induced Dirac
	structure despite strictly positive entropy
	production, as on the positive sliding domain
	of Example~\ref{ex:NET_constant_load_sliding}.
	
	\begin{rem}
		In equilibrium thermodynamics, under suitable assumptions,
		the inverse temperature $1/T$ is an integrating factor for
		the reversible heat one-form $\omega_Q$. The relation
		$\d S=(1/T)\omega_Q$ then defines entropy locally as a
		state function.
		In the present nonequilibrium framework, entropy $S$ is
		already a state variable. Here the factor $1/T$ relates
		frictional work to the entropy change along an adiabatically
		admissible motion through the normalized constraint one-form
		\[
		\widehat{\boldsymbol{\vartheta}}_{\mathrm{NET}}
		=\d S+\frac{1}{T}\langle F^{\mathrm{fr}},\d q\rangle.
		\]
		Since the normalized thermodynamic friction covector $F^{\mathrm{fr}}/T$
		generally depends on the mechanical velocity, the frictional
		term need not define a one-form on the thermodynamic
		configuration manifold $\mathcal Q$. Such velocity dependence
		obstructs descent of the variational constraint and hence
		integrability of the induced Dirac structure.
		When the constraint descends and the descended form admits
		a local integrating factor, the resulting first integral
		labels the constraint leaves, along which entropy may vary.
		Under weak dissipativity on full mechanical velocity fibers,
		integrability forces $F^{\mathrm{fr}}\equiv0$. In this case
		the descended form is $\d S$ itself, and every adiabatically
		admissible motion is isentropic.
	\end{rem}
	Although integrability implies vanishing entropy
	production under the hypotheses of
	Corollary~\ref{cor:NET_dissipative_integrability},
	the converse need not hold. 
	Under weak dissipativity alone, vanishing entropy
	production does not imply integrability of the
	induced Dirac structure, as the following example
	shows.

	\begin{exmp}[Contact structure with zero entropy production]
		\label{ex:NET_zero_entropy_nonintegrability}
		Let $Q=\mathbb R^2$ with coordinates $(q^1,q^2)$, take
		$T\equiv T_0>0$, and consider the gyroscopic force
		\[
		F(q,v,S)=F^{\mathrm{gyro}}(q,v,S)
		=-v^2\,\d q^1+v^1\,\d q^2.
		\]
		The force is weakly dissipative since 
		\[
		\langle  F^{\mathrm{gyro}}(q,v,S),v\rangle
		=-v^2v^1+v^1v^2=0.
		\]
		In the decomposition of
		Corollary~\ref{cor:NET_CK_force_decomposition}, this gives
		$b=0$ and $G=F^{\mathrm{gyro}}/T_0$.
		Hence $\sigma\equiv 0$ and the kinematic constraint reduces to
		$\dot S=0$. Thus $C_K=\ker\d S$ is integrable on
		$\mathcal Q=Q\times\mathbb R$, with leaves $S=\mathrm{const}$.
		
		On $N=\T Q\times\mathbb R\simeq\mathbb R^5$, the normalized
		constraint form is
		\[
		\boldsymbol{\vartheta}_{\mathrm{NET}}^{N}
		=\d S+\frac{1}{T_0}
		\bigl(-v^2\,\d q^1+v^1\,\d q^2\bigr).
		\]
		The velocity derivative
		\[
		D_v\!\left(\frac{ F^{\mathrm{gyro}}}{T_0}\right)
		=\frac{1}{T_0}
		\begin{pmatrix}
			0 & -1 \\
			1 &  0
		\end{pmatrix}
		\]
		has determinant $1/T_0^2\neq 0$. By
		Remark~\ref{rem:NET_contact},
		$\boldsymbol{\vartheta}_{\mathrm{NET}}^{N}$ is a contact form
		on $N$. Thus, although $C_K$ is integrable and entropy
		production vanishes identically, the variational
		constraint induces a maximally nonintegrable
		distribution on $N$ and a nonintegrable Dirac
		structure on $\mathcal P$.
	\end{exmp}
	
	\begin{rem}
		\label{rem:NET_irreversibility}
		Weak dissipativity ensures compatibility with
		the second law of thermodynamics.
		Indeed, every adiabatically admissible process
		on $[t_0,t_1]$ satisfies
		\[
		S(t_1)-S(t_0)
		=
		\int_{t_0}^{t_1}
		\sigma(q(t),\dot q(t),S(t))\,\d t
		\geq0.
		\]
		A strictly positive entropy increase characterizes
		thermodynamic irreversibility in the adiabatically
		closed setting ~\cite{GBY19review}.
		If weak dissipativity holds on full mechanical
		velocity fibers, such an increase rules out
		integrability of $\mathcal D_{\mathrm{NET}}$
		on $\mathcal P$ by
		Corollary~\ref{cor:NET_dissipative_integrability}.
		
		Under the full-fiber hypotheses of
		Corollary~\ref{cor:NET_dissipative_integrability},
		if the thermodynamic force $F$ additionally satisfies
		the zero-force property, then
		$\sigma(q,v,S)=0$ if and only if $F(q,v,S)=0$
		at the same state.
		Consequently,
		\[
		\sigma\equiv0
		\quad\Longleftrightarrow\quad
		F\equiv0
		\quad\Longleftrightarrow\quad
		\mathcal D_{\mathrm{NET}}
		\text{ is integrable on }\mathcal P.
		\]
		These equivalences concern the entire constitutive
		domain.
		A nontrivial thermodynamic friction law may
		nevertheless admit isentropic motions.
		For instance, for the directional viscous friction
		law~\eqref{eq:NET_directional_viscous_friction},
		every admissible motion satisfying $v^1(t)=0$
		throughout the process is isentropic, even though
		the induced Dirac structure is nonintegrable
		on $\mathcal P$.
	\end{rem}
	
	The weak dissipativity hypothesis in
	Corollary~\ref{cor:NET_dissipative_integrability}
	is essential.
	Indeed, consider
	\[
	T=T(S)>0,
	\qquad
	F=\d_Qf(q)\not\equiv0.
	\]
	By Corollary~\ref{cor:NET_integrable_descended_cases}
	\textup{(2)}, with $h=1/T(S)$ and $\eta=\d_Qf$,
	the induced Dirac structure $\mathcal D_{\mathrm{NET}}$
	is integrable on the full Pontryagin bundle $\mathcal P$.
	However, at every $q$ where $\d_Qf(q)\neq0$,
	there exists $v\in\T_qQ$ such that
	$
	\langle\d_Qf(q),v\rangle>0,
	$
	so weak dissipativity fails.

	\subsection{Dissipativity on restricted velocity domains}
	\label{subsec:NET_restricted_velocity_domains}

	The conclusion that descent and weak dissipativity
	force $F\equiv0$ relies on the full-fiber hypothesis.
	However, physically relevant friction laws need
	not admit a continuous description on full
	mechanical velocity fibers.
	A typical example is Coulomb friction, whose
	sliding law is smooth on each sliding branch
	but admits no continuous extension through zero
	sliding velocity under a positive normal load.
	It is therefore natural to examine descent and
	integrability on restricted velocity domains.
	Suppose that weak dissipativity is imposed only
	on an open domain $\mathcal U_+\subset\T\mathcal Q$.
	When the variational constraint descends, the
	normalized force $F/T=\beta(q,S)$ is independent
	of the mechanical velocity.
	On full mechanical velocity fibers, applying
	weak dissipativity to both $v$ and $-v$ forces
	$\beta=0$ and hence $F=0$.
	On a restricted velocity domain, however,
	$v$ and $-v$ need not both be admissible.
	In particular, the admissible nonzero mechanical
	velocities may lie in an open half-space defined by
	\[
	\langle\beta(q,S),v\rangle<0
	\]
	for some nonzero covector $\beta(q,S)$.
	Thus, descent of the variational constraint
	is compatible with strict dissipativity on
	suitable restricted velocity domains.
	
	The local velocity-obstruction and Frobenius
	criteria remain valid on $\mathcal U_+$.
	If $C_V|_{\mathcal U_+}$ descends to a distribution
	$\Delta_{\mathcal Q}$ on
	$\tau_{\mathcal Q}(\mathcal U_+)$, then
	\[
	C_K\cap\mathcal U_+
	=
	\Delta_{\mathcal Q}\cap\mathcal U_+.
	\]
	Although $\Delta_{\mathcal Q}$ is a distribution,
	its intersection with $\mathcal U_+$ need not
	be a vector subbundle over
	$\tau_{\mathcal Q}(\mathcal U_+)$.
	In particular, it may exclude the zero vectors.
	The full-fiber characterization of $C_K$ in
	Lemma~\ref{lem:NET_CK_distribution}
	therefore does not apply directly to the
	restricted kinematic set.
	
	\smallskip
	
	We illustrate these observations with thermodynamic
	friction laws $F^{\mathrm{fr}}$ arising in sliding
	contact and piston systems.
	On the restricted domains considered below, these
	forces are independent of the mechanical velocity
	and dissipative, yielding strictly positive entropy
	production.
	In the sliding-contact models, the friction force
	depends only on the mechanical configuration,
	whereas in the two-piston model it also depends
	on entropy.

	The first two examples describe the same sliding
	contact with variable and fixed normal compression,
	respectively.
	Both models use a linear elastic normal contact
	law and Coulomb sliding friction~\cite{KSD20}.
	Frictional work generates heat at the sliding
	interface~\cite{SWP18}.
	In our adiabatically closed model, this heating
	is represented by an increase in the thermal
	energy $U_{\mathrm{th}}(S)$.
	
	On the positive sliding branch, the variational
	constraint descends in both models, but the
	descended distribution is involutive only in
	the fixed-compression model.

	\begin{exmp}[Descent without involutivity in a sliding contact]
		\label{ex:NET_sliding_contact}
		Consider a compliant contact with configuration space
		\[
		Q=\mathbb R\times(0,\infty),
		\]
		where $x$ denotes the tangential displacement and
		$y>0$ the normal elastic compression.
		Let $m,k,\mu>0$ denote the effective mass, normal
		stiffness, and coefficient of kinetic friction,
		respectively. The normal contact force has
		magnitude $N=ky$; see
		Figure~\ref{fig:NET_sliding_models}(a).
		
		Assume an adiabatically closed model with a single
		entropy variable $S$ and thermal energy
		$U_{\mathrm{th}}\in C^\infty(\mathbb R)$ satisfying
		$U_{\mathrm{th}}'(S)>0$.
		Choose the Lagrangian
		\[
		L(x,y,v^x,v^y,S)
		=
		\frac m2\bigl((v^x)^2+(v^y)^2\bigr)
		-\frac k2y^2-U_{\mathrm{th}}(S),
		\]
		so that
		\[
		T(S)=-\partial_SL=U_{\mathrm{th}}'(S)>0.
		\]
		For $v^x\neq0$, the Coulomb sliding law is
		\[
		F^{\mathrm{fr}}
		=
		-\mu ky\,\operatorname{sgn}(v^x)\,\d x.
		\]
		We restrict attention to the open sliding regime
		\[
		\mathcal U_+
		=
		\bigl\{
		(x,y,S,v^x,v^y,W)\in\T\mathcal Q
		\mid v^x>0
		\bigr\}.
		\]
		Since $v^x>0$ on $\mathcal U_+$, the mechanical velocity
		never vanishes there. Thus the conclusion of
		Lemma~\ref{lem:NET_dissipativity_zero_velocity}
		that the force vanishes at rest imposes no restriction
		on this sliding regime.
		On $\mathcal U_+$, the friction force reduces to
		\[
		F^{\mathrm{fr}}=-\mu ky\,\d x.
		\]
		It depends only on the mechanical configuration
		and is dissipative, since
		\[
		\left\langle F^{\mathrm{fr}},v\right\rangle
		=-\mu ky\,v^x<0.
		\]
		Hence it defines a nontrivial thermodynamic
		friction law on this domain.
		Every adiabatically admissible curve whose
		velocity lies in $\mathcal U_+$ therefore satisfies
		\[
		T(S)\dot S=\mu ky\,\dot x>0.
		\]
		
		\begin{figure}[tbp]
			\centering
			\begin{minipage}[t]{0.48\textwidth}
				\centering
				\includegraphics[width=\linewidth]{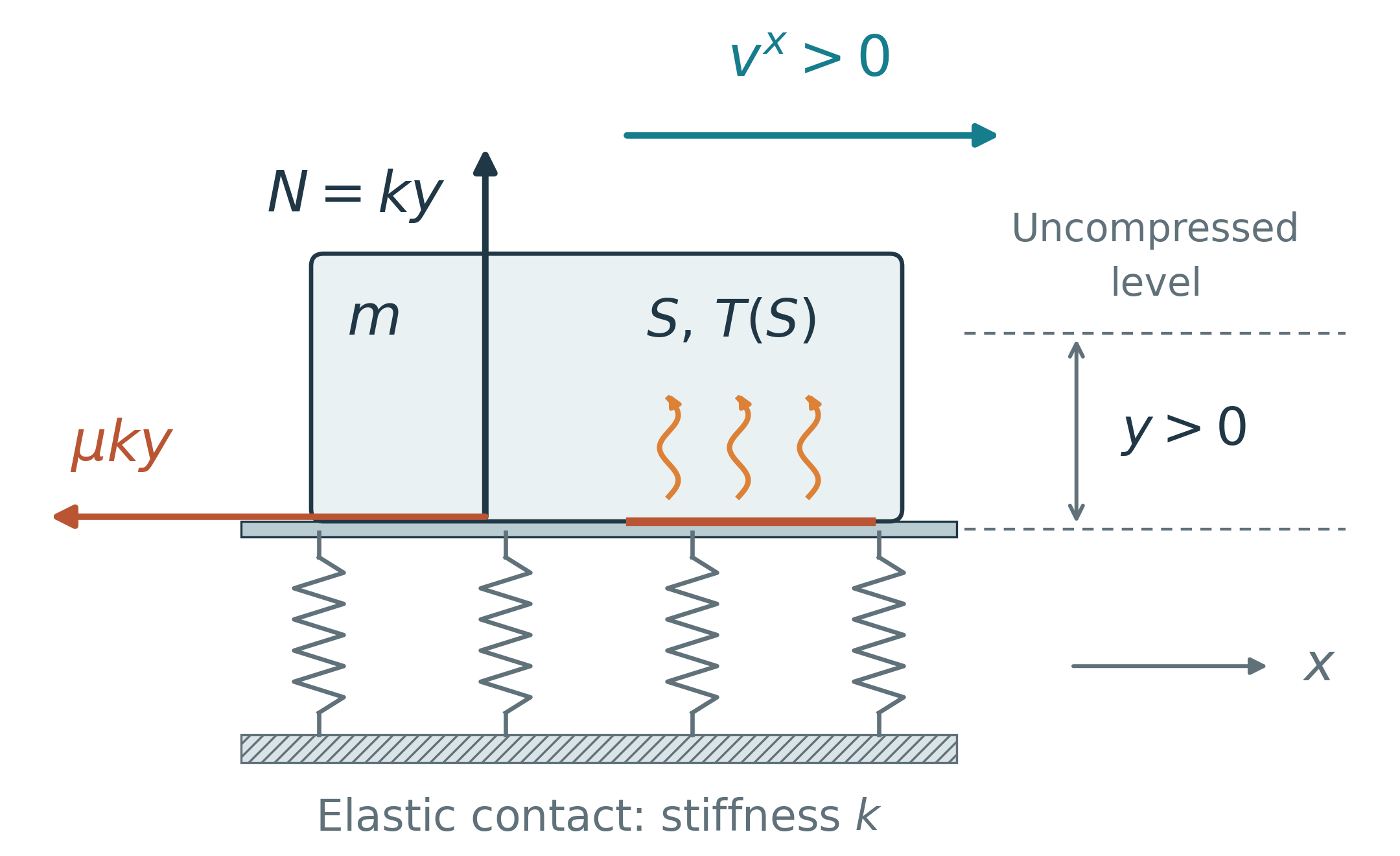}
				\par\smallskip
				{\small (a) Variable compression.}
			\end{minipage}\hfill
			\begin{minipage}[t]{0.48\textwidth}
				\centering
				\includegraphics[width=\linewidth]{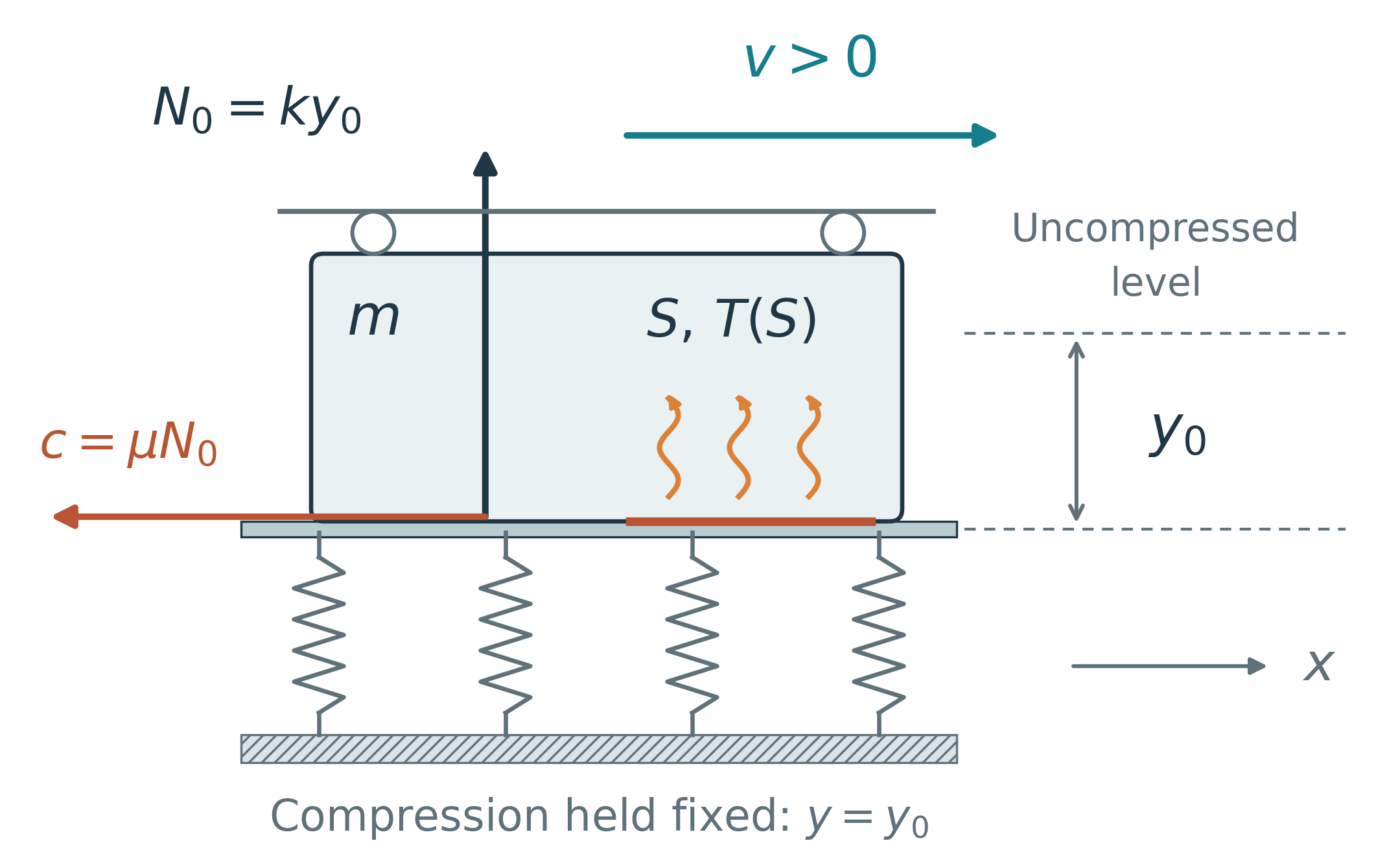}
				\par\smallskip
				{\small (b) Fixed compression.}
			\end{minipage}
			\caption{Sliding contact in the positive-velocity regime.
				(a) The normal compression $y$ determines the load
				$N=ky$ and the friction magnitude $\mu ky$.
				(b) An ideal frictionless guide holds the compression
				at $y=y_0$, giving the constant load $N_0=ky_0$
				and friction magnitude $c=\mu N_0$.
				The wavy orange arrows indicate internal frictional heating.}
			\label{fig:NET_sliding_models}
		\end{figure}
		Since both $F^{\mathrm{fr}}$ and $T$ are
		independent of velocity on $\mathcal U_+$,
		the normalized friction covector defines
		the one-form
		\[
		\beta=-\frac{\mu ky}{T(S)}\,\d x
		\]
		on $\mathcal Q$.
		Writing $\tau_+=\tau_{\mathcal Q}|_{\mathcal U_+}$,
		the restricted variational constraint descends as
		\[
		C_V|_{\mathcal U_+}
		=\tau_+^*\Delta_{\mathcal Q},
		\qquad
		\Delta_{\mathcal Q}
		=\ker\boldsymbol{\vartheta}_{\mathrm{NET}},
		\]
		where
		\[
		\boldsymbol{\vartheta}_{\mathrm{NET}}
		=\d S-\frac{\mu ky}{T(S)}\,\d x.
		\]
		Moreover,
		\[
		\widehat{\boldsymbol{\vartheta}}_{\mathrm{NET}}
		\big|_{\mathcal U_+}
		=\tau_+^*\boldsymbol{\vartheta}_{\mathrm{NET}}.
		\]
		Since $T=T(S)$ and $F^{\mathrm{fr}}$ depends
		only on the mechanical configuration, the
		Frobenius criterion reduces to the closedness
		of $F^{\mathrm{fr}}$, as discussed in
		\S\ref{subsec:NET_integrability_criterion}.
		However,
		\[
		\d_QF^{\mathrm{fr}}
		=\mu k\,\d x\wedge\d y\neq0.
		\]
		
		Thus $\boldsymbol{\vartheta}_{\mathrm{NET}}$
		is a contact form on the three-dimensional
		manifold $\mathcal Q$, and both
		$\Delta_{\mathcal Q}$ and
		$\widehat{\Delta}_{\mathrm{NET}}|_{\mathcal U_+}$
		are nowhere involutive.
		The obstruction arises from the dependence of
		the friction magnitude on the normal compression $y$.
		By Remark~\ref{rem:NET_Dirac_integrability},
		the induced Dirac structure
		$\mathcal D_{\mathrm{NET}}$
		is therefore nonintegrable on
		$\pi_{(\mathcal P,\T\mathcal Q)}^{-1}(\mathcal U_+)$.
	\end{exmp}

	\medskip
	
	The following example shows that fixing the
	normal compression removes the obstruction
	to involutivity while preserving strictly
	positive entropy production on the positive
	sliding branch.

	\begin{exmp}[Integrable sliding under a constant load]
		\label{ex:NET_constant_load_sliding}
		Consider the sliding-contact model of
		Example~\ref{ex:NET_sliding_contact}
		with the additional ideal holonomic constraint
		$y=y_0>0$, as illustrated in
		Figure~\ref{fig:NET_sliding_models}(b).\footnote{
			This constraint may be realized by a stationary,
			frictionless guide that holds the normal
			compression fixed while allowing tangential
			sliding.
			Its reaction force does no work, since
			$\dot y=0$.}
		The normal load is then constant,
		$N_0=ky_0$, and the reduced thermodynamic
		configuration manifold has coordinates $(x,S)$.
		In this example, $\mathcal Q$, $\mathcal P$,
		and $\mathcal D_{\mathrm{NET}}$ denote the
		corresponding objects constructed for the
		reduced mechanical configuration space
		$Q_{\mathrm{red}}=\mathbb R$.

		Up to an additive constant, the reduced
		Lagrangian is
		\[
		L_{\mathrm{red}}(x,v,S)
		=\frac m2v^2-U_{\mathrm{th}}(S).
		\]
		The Coulomb sliding law reduces to
		\[
		F^{\mathrm{fr}}
		=-c\,\operatorname{sgn}(v)\,\d x,
		\qquad
		c:=\mu N_0>0,
		\qquad v\neq0.
		\]
		On the positive sliding regime
		\[
		\mathcal U_+
		=
		\bigl\{(x,S,v,W)\in\T\mathcal Q\mid v>0\bigr\},
		\]
		the friction force and temperature are
		\[
		F^{\mathrm{fr}}=-c\,\d x,
		\qquad
		T(S)=U_{\mathrm{th}}'(S)>0.
		\]
		The friction force is constant and exact in
		the mechanical variable, with
		\[
		F^{\mathrm{fr}}=\d_{Q_{\mathrm{red}}}(-cx).
		\]
		It is dissipative on $\mathcal U_+$, since
		\[
		\langle F^{\mathrm{fr}},v\rangle=-cv<0.
		\]
		Hence $F^{\mathrm{fr}}$ defines a nontrivial
		thermodynamic friction law on this domain,
		with strictly positive entropy-production rate
		$\sigma(x,v,S)=cv/T(S)$.
		
		The normalized friction covector
		\[
		\beta=-\frac{c}{T(S)}\,\d x
		\]
		is independent of velocity.
		The restricted variational constraint therefore
		descends to the distribution
		\[
		\Delta_{\mathcal Q}=\ker(\d S+\beta).
		\]
		Since $\dim Q_{\mathrm{red}}=1$, the descended
		distribution is automatically involutive by
		Corollary~\ref{cor:NET_integrable_descended_cases}
		\textup{(1)}.
		Geometrically, the reduced constraint one-form
		is the pullback of the contact form in
		Example~\ref{ex:NET_sliding_contact} under
		the inclusion $\iota_{y_0}(x,S)=(x,y_0,S)$,
		\[
		\iota_{y_0}^*
		\left(\d S-\frac{\mu ky}{T(S)}\,\d x\right)
		=
		\d S-\frac{c}{T(S)}\,\d x.
		\]
		The integral leaves can be described explicitly.
		Define
		\[
		\Phi(x,S):=U_{\mathrm{th}}(S)-cx.
		\]
		Then
		\[
		\d S+\beta=\frac{1}{T(S)}\,\d\Phi.
		\]
		Since $\partial_S\Phi=T(S)>0$, the differential
		$\d\Phi$ is nowhere zero.
		Thus the integral leaves of
		$\Delta_{\mathcal Q}=\ker\d\Phi$
		are the level curves
		\[
		\Sigma_\ell
		=
		\bigl\{(x,S)\in\mathcal Q
		\mid U_{\mathrm{th}}(S)-cx=\ell\bigr\}.
		\]
		Equivalently, entropy along a leaf is given by
		\[
		S=U_{\mathrm{th}}^{-1}(cx+\ell),
		\]
		where $cx+\ell$ belongs to the range of
		$U_{\mathrm{th}}$.
		The induced Dirac structure
		$\mathcal D_{\mathrm{NET}}$
		is therefore integrable on
		\[
		\mathcal P_+
		:=
		\pi_{(\mathcal P,\T\mathcal Q)}^{-1}
		(\mathcal U_+).
		\]
		Its presymplectic leaves are the connected
		components of the level sets of
		$\Phi\circ\pi_{(\mathcal P,\mathcal Q)}$
		restricted to $\mathcal P_+$.

		Along every adiabatically admissible process
		in this regime, the entropy balance reads
		\[
		T(S)\dot S=c\dot x>0.
		\]
		Along such a process, constancy of $\Phi$ gives
		\[
		U_{\mathrm{th}}(S(t))
		-
		U_{\mathrm{th}}(S(t_0))
		=
		c\bigl(x(t)-x(t_0)\bigr).
		\]
		The increase in thermal energy therefore equals
		the mechanical energy dissipated by friction
		over the positive sliding displacement.
		Thus, thermodynamically irreversible evolution
		takes place within individual presymplectic
		leaves of an integrable Dirac structure.

		In the absence of an applied tangential force, the
		equations of motion can also be integrated
		explicitly.
		In coordinates $z=(x,S,v,W,p,p_S)$ on $\mathcal P_+$,
		where $p$ and $p_S$ are the momenta conjugate
		to $x$ and $S$, the generalized energy is
		\[
		\mathcal E(z)
		=
		pv+p_SW-\frac m2v^2+U_{\mathrm{th}}(S).
		\]
		The Dirac evolution equation
		\[
		\bigl(\dot z(t),\d\mathcal E(z(t))\bigr)
		\in
		\mathcal D_{\mathrm{NET}}(z(t))
		\]
		gives $p=mv$, $p_S=0$, $W=\dot S$, and
		\[
		\dot x=v,
		\qquad
		m\dot v=-c,
		\qquad
		T(S)\dot S=cv.
		\]
		For initial data
		$x(0)=x_0$, $v(0)=v_0>0$, and $S(0)=S_0$,
		the solution satisfies
		\[
		\begin{aligned}
			v(t)&=v_0-\frac cm t,\\
			x(t)&=x_0+v_0t-\frac{c}{2m}t^2,\\
			U_{\mathrm{th}}(S(t))
			&=U_{\mathrm{th}}(S_0)
			+c\bigl(x(t)-x_0\bigr).
		\end{aligned}
		\]
		Since $U_{\mathrm{th}}'(S)>0$, the last relation
		determines $S(t)$ uniquely by inversion.
		These expressions hold for $0\leq t<mv_0/c$,
		provided
		$U_{\mathrm{th}}(S_0)+c(x(t)-x_0)$
		remains in the range of $U_{\mathrm{th}}$.
		
		The initial thermodynamic configuration $(x_0,S_0)$
		determines the leaf $\Sigma_\ell$, with
		$\ell=U_{\mathrm{th}}(S_0)-cx_0$.
		Different positive initial velocities therefore
		yield projected motions on the same leaf.
		For each choice of $v_0$, the equations
		$\dot x=v$ and $m\dot v=-c$ determine how the
		projected state moves along this curve while $v>0$.
		Thus, the constraint determines the leaf through
		the initial configuration, while the constant
		deceleration in this model allows the dynamics
		along that leaf to be solved explicitly.
		This illustrates the distinction discussed in
		Remark~\ref{rem:NET_geometric_dynamical_integrability}.
	\end{exmp}
	
	\begin{rem}
		\label{rem:NET_fiber_connectedness}
		Examples~\ref{ex:NET_sliding_contact}
		and~\ref{ex:NET_constant_load_sliding}
		illustrate two distinct aspects of the relation
		between velocity dependence, descent and
		involutivity.
		In both examples,
		\[
		D_v\left(\frac{F^{\mathrm{fr}}}{T}\right)=0
		\]
		throughout the sliding domain, since the sign
		of the tangential velocity is locally constant.
		
		\begin{itemize}
			\item
			\emph{Velocity independence and involutivity.}
			In Example~\ref{ex:NET_sliding_contact},
			the normalized friction covector is independent
			of velocity on each sliding branch, yet the
			descended distribution is contact.
			Thus, the converse of
			Lemma~\ref{lem:NET_velocity_obstruction} fails
			even on domains with connected velocity fibers.
			This also illustrates the necessity of the
			additional Frobenius condition
			\eqref{eq:NET_state_frobenius_condition}
			in Theorem~\ref{thm:NET_integrability}.
			
			\item
			\emph{Involutivity and global descent.}
			In Example~\ref{ex:NET_constant_load_sliding},
			let
			\[
			\mathcal U_\pm
			=\{(x,S,v,W)\in\T\mathcal Q\mid \pm v>0\},
			\qquad
			\tau_\pm=\tau_{\mathcal Q}|_{\mathcal U_\pm}.
			\]
			The two disjoint sliding branches project onto
			the same thermodynamic configuration manifold
			$\mathcal Q$.
			The restriction of $C_V$ to each branch descends
			globally to an involutive distribution on
			$\mathcal Q$,
			\[
			C_V|_{\mathcal U_\pm}
			=\tau_\pm^*\Delta_{\mathcal Q}^{\pm},
			\qquad
			\Delta_{\mathcal Q}^{\pm}
			=\ker\d\bigl(U_{\mathrm{th}}(S)\mp cx\bigr).
			\]
			On the entire sliding domain
			$\mathcal U_+\sqcup\mathcal U_-$, the smooth
			function
			\[
			\widehat{\Phi}(x,S,v,W)
			=U_{\mathrm{th}}(S)-cx\,\operatorname{sgn}(v)
			\]
			satisfies
			\[
			\d\widehat{\Phi}
			=T(S)\,\d S-c\,\operatorname{sgn}(v)\,\d x
			=T(S)\widehat{\boldsymbol{\vartheta}}_{\mathrm{NET}}.
			\]
			Hence $\widehat{\Delta}_{\mathrm{NET}}
			=\ker\d\widehat{\Phi}$ is involutive on
			$\mathcal U_+\sqcup\mathcal U_-$.
			However, since $\Delta_{\mathcal Q}^+
			\neq\Delta_{\mathcal Q}^-$, the two branches
			admit no common descended distribution on
			$\mathcal Q$.
			This illustrates the role of fiber connectedness
			in the proof of the implication
			\textup{(1)}$\Rightarrow$\textup{(2)}
			in Theorem~\ref{thm:NET_integrability}.
		\end{itemize}
	\end{rem}
	
	We now consider two independently movable pistons
	with pressure-dependent seal friction.
	This example illustrates the role of temperature
	normalization when $T$ depends on both configuration
	and entropy. During simultaneous expansion with
	unequal seal coefficients, the friction force admits
	no local potential at fixed entropy, whereas
	$F^{\mathrm{fr}}/T$ is exact on $Q$.
	
	\begin{exmp}[Integrability with a nonpotential friction force]
		\label{ex:NET_nonpotential_integrable_pistons}
		Consider two sealed cylinders, each containing the same amount of
		an ideal gas and fitted with an independently movable piston
		(Figure~\ref{fig:NET_two_piston_model}).
		For $i=1,2$, let $x_i$ be the displacement of piston $i$ from its
		reference position, measured positively outward. Let $A_i>0$ be
		its cross-sectional area and $V_{i*}>0$ the chamber volume at
		$x_i=0$. Then
		\[
		V_i=V_{i*}+A_i x_i,
		\qquad
		x_i=\frac{V_i-V_{i*}}{A_i}.
		\]
		We use the chamber volumes $V=(V_1,V_2)\in Q=(0,\infty)^2$
		and the piston displacements $x=(x_1,x_2)$ as two
		coordinate systems on the same configuration manifold.
		The displacement coordinates satisfy $x_i>-V_{i*}/A_i$.
		Writing $v_i$ for the axial velocity of piston $i$,
		we have $v_i=\dot x_i$ and $\dot V_i=A_i v_i$
		along a trajectory.
		
		The assembly is thermally insulated from its surroundings.
		The exterior faces of the pistons are assumed to be
		exposed to vacuum, so that no external pressure force
		acts on them. We assume that the gases absorb all the energy dissipated
		at the seals and that thermal equilibration between the chambers
		is sufficiently rapid to describe the gases by a common
		temperature $T$. In this approximation, seal friction is
		the only source of entropy production.
		Writing $S$ for the total entropy of the gases, we
		describe the thermodynamic configuration by
		$(V,S)\in\mathcal Q=Q\times\mathbb R$.
		\begin{figure}[tbp]
			\centering
			\includegraphics[width=0.90\linewidth]{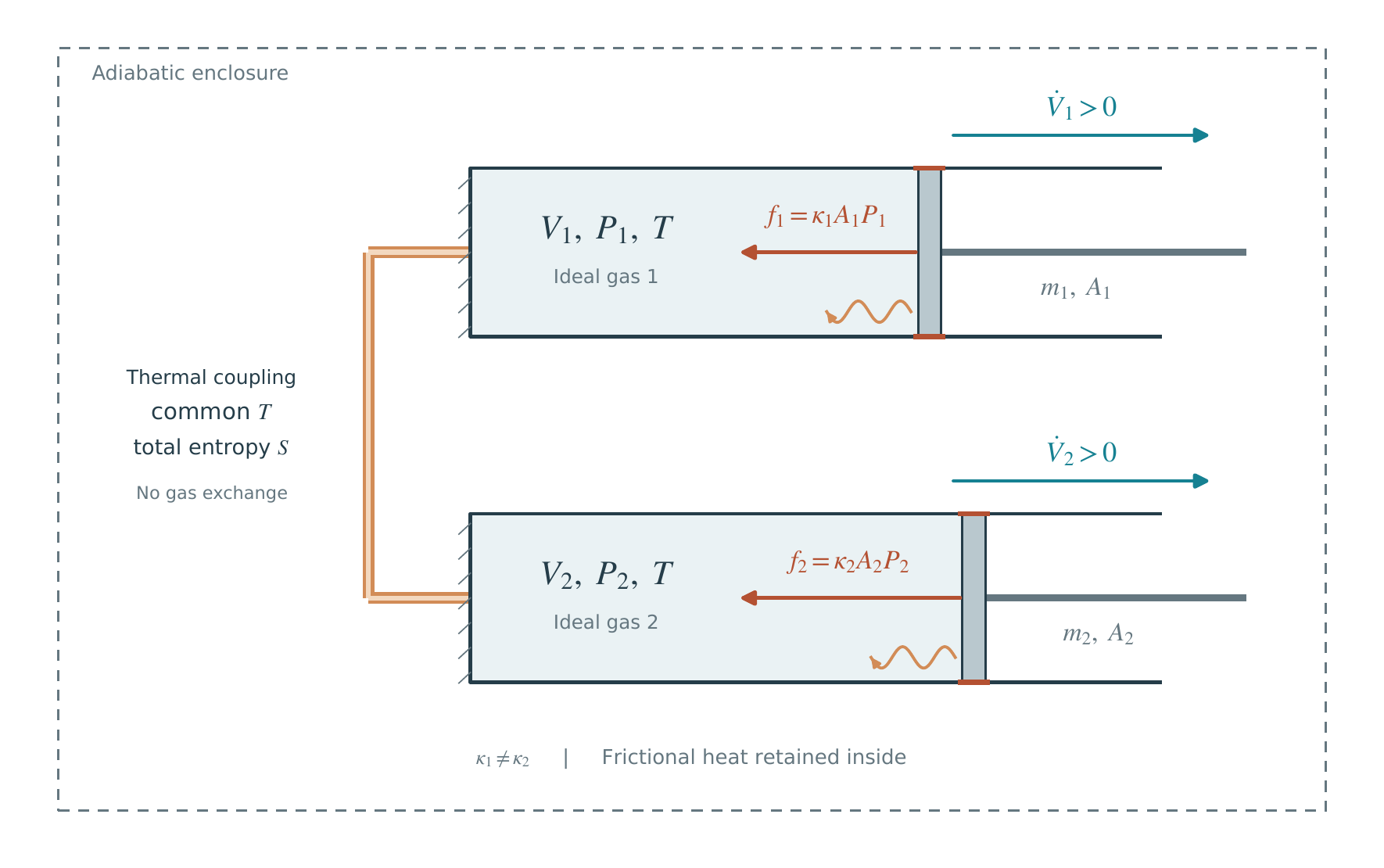}
			\caption{Two thermally coupled, separately sealed chambers during
				simultaneous expansion. Gas pressure pushes each piston outward,
				while friction at its seal opposes the motion. The dashed boundary
				indicates thermal insulation from the exterior, and the wavy arrows
				indicate frictional heating of the gases.}
			\label{fig:NET_two_piston_model}
		\end{figure}
		
		Let $r=nR$, where $n$ is the number of moles of gas in each
		cylinder and $R$ is the universal gas constant. Let $C>0$ denote
		the total heat capacity of the two gases at fixed volumes, which
		we assume to be constant. Since the gases share a common
		temperature $T$, summing their Gibbs relations gives
		\begin{equation}
			\label{eq:two_piston_gibbs}
			T\,\d S=\d U+P_1\,\d V_1+P_2\,\d V_2,
		\end{equation}
		where $U$ is the total internal energy and $P_i$ is the pressure
		in cylinder $i$. Substituting the ideal-gas relations
		$\d U=C\,\d T$ and $P_i=rT/V_i$~\cite{Callen85} yields
		\[
		\d S=C\frac{\d T}{T}
		+r\frac{\d V_1}{V_1}
		+r\frac{\d V_2}{V_2}.
		\]
		Integrating from a reference state with volumes $V_{1*},V_{2*}$,
		temperature $T_*>0$, and entropy $S_*$ gives
		\[
		S-S_*
		=C\log\!\left(\frac{T}{T_*}\right)
		+r\log\!\left(\frac{V_1}{V_{1*}}\right)
		+r\log\!\left(\frac{V_2}{V_{2*}}\right).
		\]
		Solving for the common temperature yields
		\[
		T(V_1,V_2,S)
		=T_*\exp\!\left(\frac{S-S_*}{C}\right)
		\left(\frac{V_1}{V_{1*}}\right)^{-r/C}
		\left(\frac{V_2}{V_{2*}}\right)^{-r/C}.
		\]
		Up to an additive constant, $U(V,S)=C\,T(V,S)$, so
		$\partial_S U=T>0$ and $-\partial_{V_i}U=P_i=rT/V_i$.
		
		Let $m_i>0$ be the mass of piston $i$.
		In displacement coordinates, the Lagrangian is
		\[
		L(x_1,x_2,v_1,v_2,S)
		=\frac12 m_1v_1^2+\frac12 m_2v_2^2-U(x_1,x_2,S),
		\]
		where $U(x_1,x_2,S)$ denotes the internal energy
		evaluated at the chamber volumes
		$V_{1*}+A_1x_1$ and $V_{2*}+A_2x_2$
		and entropy $S$.
		Since $\dot V_i=A_i v_i$, the kinetic energy takes the form
		\[
		K=\frac12\sum_{i=1}^2 m_i v_i^2
		=\frac12\sum_{i=1}^2\frac{m_i}{A_i^2}\dot V_i^2.
		\]
		The gas exerts an outward axial force $A_iP_i$ on piston $i$.
		Since $\d V_i=A_i\,\d x_i$ and $P_i=-\partial_{V_i}U$, the
		pressure forces have work one-form
		\[
		F^{\mathrm{gas}}
		=\sum_{i=1}^2 A_iP_i\,\d x_i
		=\sum_{i=1}^2 P_i\,\d V_i
		=-\d_Q U,
		\]
		where $\d_Q$ denotes differentiation in the mechanical variables
		at fixed entropy. Thus, for each fixed $S$, the pressure force
		is conservative with potential $U(\cdot,S)$. In the
		Euler--Lagrange equation for piston $i$, it enters through
		$\partial_{x_i}L=-\partial_{x_i}U=A_iP_i$.
		
		We model sliding friction at each seal by a Coulomb-type
		law. Neglecting mechanical
		preload and speed dependence of the friction magnitude, the friction force
		opposes the piston velocity and has magnitude
		\[
		f_i=\kappa_i A_iP_i,
		\qquad \kappa_i>0.
		\]
		Here $\kappa_i$ is a dimensionless constant associated
		with seal $i$.\footnote{Azzi et al.~\cite{AzziEtAl2019}
			studied the influence of seal geometry and operating
			pressure on friction in pneumatic seals.
			We allow the coefficients to differ between seals
			and assume, for simplicity, a linear dependence of $f_i$ on $P_i$.}
		
		In the notation of the sliding-contact examples, $f_i=\mu_i N_i$,
		where $\mu_i>0$ is the coefficient of sliding friction at seal $i$. The pressure
		law thus corresponds to an effective normal contact load
		$N_i=\kappa_i A_iP_i/\mu_i$ at seal $i$. When both pistons are in
		motion ($v_1\ne 0$ and $v_2\ne 0$), the friction work one-form is
		\[
		F^{\mathrm{fr}}
		=-\sum_{i=1}^2 \mu_i N_i\,\operatorname{sgn}(v_i)\,\d x_i
		=-\sum_{i=1}^2 \kappa_iP_i\,\operatorname{sgn}(v_i)\,\d V_i.
		\]
		Evaluating this one-form on the mechanical velocity
		$v=\sum_{i=1}^2 v_i\,\partial_{x_i}$ gives the frictional power
		\[
		\langle F^{\mathrm{fr}},v\rangle
		=-\sum_{i=1}^2 \kappa_i A_iP_i|v_i|<0.
		\]
		Thus $F^{\mathrm{fr}}$ is dissipative on the domain
		$v_1v_2\neq0$ and defines a nontrivial thermodynamic
		friction law with entropy-production rate
		\[
		\sigma(x,v,S)=\frac{1}{T}\sum_{i=1}^2 f_i|v_i|>0.
		\]
		Along an adiabatically admissible process, the entropy
		balance reads
		
		\begin{equation}
			\label{eq:two_piston_entropy_balance}
			T\dot S=-\langle F^{\mathrm{fr}},v\rangle
			=\sum_{i=1}^2 f_i|v_i|>0.
		\end{equation}
		Each seal contributes to entropy production in both
		expansion and compression.

		In the absence of external mechanical forces, the
		piston equations are
		\[
		m_i\dot v_i=A_iP_i-f_i\operatorname{sgn}(v_i),
		\qquad i=1,2.
		\]
		These equations and the Gibbs relation~\eqref{eq:two_piston_gibbs}
		give the respective energy balances
		\[
		\dot K=\sum_{i=1}^2 P_i\dot V_i+\langle F^{\mathrm{fr}},v\rangle,
		\qquad
		\dot U=-\sum_{i=1}^2 P_i\dot V_i+T\dot S.
		\]
		The gas does work on the piston during expansion, and the piston
		does work on the gas during compression. In either case, the
		pressure-work terms cancel when the two energy balances are added.
		Using the adiabatic entropy balance~\eqref{eq:two_piston_entropy_balance},
		we obtain
		\[
		\frac{\d}{\d t}(K+U)
		=\langle F^{\mathrm{fr}},v\rangle+T\dot S=0.
		\]
		We first consider the domain of simultaneous expansion,
		\[
		\mathcal U_+
		=\bigl\{(x,S,v,W)\in\T\mathcal Q
		\mid v_1>0,\ v_2>0\bigr\},
		\]
		where $W$ is the entropy component of a tangent vector
		to $\mathcal Q$. On this branch, $F^{\mathrm{fr}}$
		depends on configuration and entropy.
		Using
		$\d V_i=A_i\,\d x_i$ and $P_i/T=r/V_i$, we obtain
		\[
		F^{\mathrm{fr}}
		=-\kappa_1P_1\,\d V_1-\kappa_2P_2\,\d V_2,
		\qquad
		\beta=\frac{F^{\mathrm{fr}}}{T}
		=-r\left(\kappa_1\frac{\d V_1}{V_1}
		+\kappa_2\frac{\d V_2}{V_2}\right).
		\]
		Since $\d V_i/V_i=\d\log(V_i/V_{i*})$, the normalized covector
		$\beta$ is exact on $Q$ and independent of entropy.
		To determine whether the friction force itself admits a potential
		at fixed entropy, we use $F^{\mathrm{fr}}=T\beta$,
		$\d_Q\beta=0$, and $\partial_{V_i}T=-rT/(CV_i)$. This gives
		\[
		\d_Q F^{\mathrm{fr}}
		=\d_Q T\wedge\beta
		=\frac{r^2T}{CV_1V_2}(\kappa_2-\kappa_1)
		\,\d V_1\wedge\d V_2.
		\]
		For $\kappa_1=\kappa_2=\kappa$, we obtain
		$F^{\mathrm{fr}}=\kappa\,\d_Q U$ on $\mathcal U_+$.
		We now take $\kappa_1\neq\kappa_2$.
		Then $\d_Q F^{\mathrm{fr}}$ is nowhere zero, so
		$F^{\mathrm{fr}}$ admits no local potential at fixed entropy.
		
		Since $\beta$ is independent of velocity on $\mathcal U_+$,
		the restricted variational constraint descends to
		$\Delta_{\mathcal Q}=\ker(\d S+\beta)$.
		Moreover, $\d_Q\beta=0$ and $\partial_S\beta=0$, so
		the Frobenius condition~\eqref{eq:NET_state_frobenius_condition}
		holds. To describe the leaves explicitly, define
		\[
		\Phi(V,S)
		=S-r\kappa_1\log\!\left(\frac{V_1}{V_{1*}}\right)
		-r\kappa_2\log\!\left(\frac{V_2}{V_{2*}}\right).
		\]
		Then $\d S+\beta=\d\Phi$ and $\partial_S\Phi=1$. Thus the integral
		leaves are the level sets $\Phi=\ell$, each a two-dimensional graph
		over $Q$. The induced Dirac structure is integrable on
		\[
		\mathcal P_+
		=\pi_{(\mathcal P,\T\mathcal Q)}^{-1}(\mathcal U_+).
		\]
		
		An adiabatically admissible process starting at
		$(V_{1*},V_{2*},S_*)$ remains on the leaf $\Phi=S_*$
		throughout simultaneous expansion. Its entropy is therefore
		\[
		S(t)=S_*
		+r\kappa_1\log\!\left(\frac{V_1(t)}{V_{1*}}\right)
		+r\kappa_2\log\!\left(\frac{V_2(t)}{V_{2*}}\right).
		\]
		For a fixed initial configuration $(V_{1*},V_{2*},S_*)$,
		different ratios of the initial piston velocities give
		different initial tangent directions on this same leaf.
		
		More generally, fix the signs
		$\varepsilon_i=\operatorname{sgn}(v_i)\in\{-1,1\}$.
		On each of the four sliding branches, the normalized
		friction covector is independent of velocity and entropy,
		and the descended constraint one-form is
		\[
		\d S+\frac{F^{\mathrm{fr}}}{T}=\d\Phi_{\varepsilon},
		\qquad
		\Phi_{\varepsilon}(V,S)
		=S-r\sum_{i=1}^2\varepsilon_i\kappa_i
		\log\!\left(\frac{V_i}{V_{i*}}\right).
		\]
		Thus the induced Dirac structure is integrable on each
		branch, and $\dot S>0$ in all four regimes
		by~\eqref{eq:two_piston_entropy_balance}.
		As in Remark~\ref{rem:NET_fiber_connectedness},
		the four branches project onto the same $\mathcal Q$.
		Since the coefficients of $\d S$ in $\d\Phi_\varepsilon$ are all
		equal to one, distinct sign choices give distinct
		distributions $\ker\d\Phi_\varepsilon$ on $\mathcal Q$.
		Thus $C_V$ descends separately on each branch, but no single
		distribution on $\mathcal Q$ describes all four branches.
	\end{exmp}

	\section{Local nonintegrability and entropy production}
	\label{subsec:NET_velocity_linearization}
	
	Frobenius' theorem characterizes integrability
	of a smooth distribution by closure under
	Lie brackets.
	For a hyperplane distribution $\mathcal H=\ker\theta$,
	where $\theta$ is a nowhere-vanishing one-form
	on a manifold $M$, the pointwise obstruction
	to involutivity is encoded by the scalar Levi form
	\[
	\mathcal L_p
	:=
	\left.(\d\theta)_p\right|_{\mathcal H_p\times\mathcal H_p},
	\qquad p\in M.
	\]
	Indeed, for local sections $X,Y$ of $\mathcal H$,
	\[
	\mathcal L_p(X_p,Y_p)
	=
	-\theta_p([X,Y]_p).
	\]
	Thus the Levi form records the failure of
	Lie brackets to remain in the distribution
	\cite{PiccioneTausk05}.

	A nonzero Levi form obstructs involutivity
	on every neighborhood of the point.
	Conversely, vanishing at a single point does
	not ensure local integrability, which requires
	the Levi form to vanish throughout a neighborhood.
	The Levi rank is independent of the choice
	of defining one-form and provides a pointwise
	measure of the obstruction to involutivity.
	When $\dim M=2n+1$, maximal Levi rank $2n$
	is equivalent to $\theta$ being contact
	at that point~\cite{Geiges08}.
	
	We examine which aspects of the Levi form
	of the thermodynamic constraint distribution
	at zero mechanical velocity can be inferred
	from entropy production.
	Throughout this section, we assume that the
	smooth thermodynamic force $F$ satisfies
	\begin{equation}
		F(q,0,S)=0
		\qquad
		\text{for every }(q,S)\in\mathcal Q.
		\label{eq:NET_zero_velocity_friction}
	\end{equation}
	By Lemma~\ref{lem:NET_dissipativity_zero_velocity},
	this condition follows from weak dissipativity
	in a neighborhood of zero in each mechanical
	velocity fiber.
	We impose~\eqref{eq:NET_zero_velocity_friction}
	separately because the identities derived below
	do not require weak dissipativity.
	
	\subsection{The Levi form at zero mechanical velocity}
	\label{subsec:NET_Levi_zero_velocity}

	Consider the thermodynamic constraint distribution
	\[
	\mathcal H_{\mathrm{NET}}
	:=
	\ker\boldsymbol{\vartheta}_{\mathrm{NET}}^{N}
	\subset\T N,
	\qquad
	N=\T Q\times\mathbb R,
	\]
	where
	\[
	\boldsymbol{\vartheta}_{\mathrm{NET}}^{N}
	=
	\d S+\frac{1}{T}\langle F,\d q\rangle
	\]
	is the normalized constraint one-form introduced
	in Remark~\ref{rem:NET_contact}.
	We denote its scalar Levi form at $z\in N$ by
	\[
	\mathcal L_z
	:=
	\left.
	\left(\d\boldsymbol{\vartheta}_{\mathrm{NET}}^{N}\right)_z
	\right|_{\mathcal H_{\mathrm{NET},z}
		\times\mathcal H_{\mathrm{NET},z}}.
	\]
	The contact criterion established in
	Remark~\ref{rem:NET_contact} characterizes
	the maximal-rank case.
	We now determine the Levi rank at zero mechanical
	velocity, including the cases in which the Levi
	form is nonzero but degenerate.
	
	For the projection $r:\T\mathcal Q\to N$,
	\[
	\widehat{\boldsymbol{\vartheta}}_{\mathrm{NET}}
	=
	r^*\boldsymbol{\vartheta}_{\mathrm{NET}}^{N},
	\qquad
	\widehat{\Delta}_{\mathrm{NET}}
	=
	(\T r)^{-1}(\mathcal H_{\mathrm{NET}}).
	\]
	The Levi form of $\widehat{\Delta}_{\mathrm{NET}}$
	at $u\in\T\mathcal Q$ is therefore the pullback
	of $\mathcal L_{r(u)}$ under
	\[
	\T_u r:
	\widehat{\Delta}_{\mathrm{NET},u}
	\longrightarrow
	\mathcal H_{\mathrm{NET},r(u)}.
	\]
	This map is surjective, so the two Levi forms
	have the same rank.
	Working on $N$ removes the vertical direction
	\[
	\ker\T_u r
	=
	\operatorname{span}
	\left\{\left.\frac{\partial}{\partial W}\right|_u\right\},
	\]
	which always lies in the kernel of the lifted
	Levi form.
	When $\operatorname{rank}\mathcal L_{r(u)}
	=2\dim Q$, the form
	$\boldsymbol{\vartheta}_{\mathrm{NET}}^{N}$
	is contact at $r(u)$, and this vertical direction
	is precisely the kernel of the lifted Levi form.
	
	For each thermodynamic configuration $x=(q,S)$,
	define the negative velocity linearization
	of the normalized thermodynamic force covector
	at zero mechanical velocity by
	\begin{equation}
		A_x
		:=
		-\left.
		D_v\!\left(\frac{F}{T}\right)
		\right|_{(q,0,S)}
		:
		\T_qQ\longrightarrow\T_q^*Q.
		\label{eq:NET_velocity_linearization}
	\end{equation}

	\begin{lem}
		\label{lem:NET_Levi_velocity_linearization}
		Under the standing temperature
		assumption~\eqref{temperature_assumption}
		and~\eqref{eq:NET_zero_velocity_friction},
		let $x=(q,S)$ and $z=(q,0,S)$.
		Then $\mathcal H_{\mathrm{NET},z}=\ker(\d S)_z$
		and, in induced coordinates,
		\[
		\mathcal L_z
		=
		\left.
		(A_x)_{ij}\,
		(\d q^i\wedge\d v^j)_z
		\right|_{\mathcal H_{\mathrm{NET},z}
			\times\mathcal H_{\mathrm{NET},z}}.
		\]
		In particular,
		\begin{equation}
			\operatorname{rank}\mathcal L_z
			=
			2\operatorname{rank}A_x.
			\label{eq:NET_Levi_rank}
		\end{equation}
	\end{lem}
	
	\begin{proof}
		Write $a_i=F_i/T$.
		By~\eqref{eq:NET_zero_velocity_friction},
		$a_i(q,0,S)=0$ for every $(q,S)$.
		Differentiating this identity gives
		\[
		\partial_{q^k}a_i(q,0,S)=0,
		\qquad
		\partial_Sa_i(q,0,S)=0.
		\]
		Using
		$(A_x)_{ij}=-\partial_{v^j}a_i(q,0,S)$,
		we obtain
		\[
		\left(\boldsymbol{\vartheta}_{\mathrm{NET}}^{N}\right)_z
		=
		(\d S)_z,
		\qquad
		\left(\d\boldsymbol{\vartheta}_{\mathrm{NET}}^{N}\right)_z
		=
		(A_x)_{ij}\,(\d q^i\wedge\d v^j)_z.
		\]
		This proves the asserted expression for
		the Levi form.
		Writing $n=\dim Q$, the matrix of $\mathcal L_z$
		in the ordered basis
		\[
		\bigl(
		\partial_{q^1}|_z,\ldots,\partial_{q^n}|_z,
		\partial_{v^1}|_z,\ldots,\partial_{v^n}|_z
		\bigr)
		\]
		is
		\[
		\begin{pmatrix}
			0&A_x\\
			-A_x^{\mathsf T}&0
		\end{pmatrix}.
		\]
		Its kernel is
		$\ker A_x^{\mathsf T}\oplus\ker A_x$
		in these coordinates and hence has dimension
		$2n-2\operatorname{rank}A_x$.
		This proves~\eqref{eq:NET_Levi_rank}.
	\end{proof}
	
	The case $\operatorname{rank}A_x=n$
	recovers the contact criterion of
	Remark~\ref{rem:NET_contact}
	at zero mechanical velocity.
	If $0<\operatorname{rank}A_x<n$, the Levi form
	is nonzero but degenerate.
	Thus the Frobenius condition fails at $z$,
	although $\boldsymbol{\vartheta}_{\mathrm{NET}}^{N}$
	is not contact there.
	If $A_x=0$, the Levi form vanishes at $z$,
	which alone does not imply involutivity
	on a neighborhood of $z$.

	\subsection{The velocity Hessian of entropy production
		and contact geometry}
	\label{subsec:NET_entropy_Hessian}
	
	The preceding subsection showed that the Levi form
	at zero mechanical velocity is determined by the
	velocity linearization of the normalized constitutive
	force covector.
	We now examine how much of this geometric information
	can be recovered from the quadratic part of entropy
	production.
	
	Fix a thermodynamic configuration $x=(q,S)$
	and consider the function
	\[
	\sigma_x(v)
	:=
	-\left\langle
	\frac{F(q,v,S)}{T(q,v,S)},v
	\right\rangle.
	\]
	For $F=F^{\mathrm{fr}}$, this is the
	entropy-production rate at fixed $x$.
	
	Let
	\[
	A_x^{\mathrm{s}}
	:=
	\frac12\bigl(A_x+A_x^{\mathsf T}\bigr),
	\qquad
	A_x^{\mathrm{a}}
	:=
	\frac12\bigl(A_x-A_x^{\mathsf T}\bigr)
	\]
	denote the symmetric and skew-symmetric parts
	of $A_x$, respectively. The transpose is defined
	by the natural dual pairing
	\[
	\langle A_x^{\mathsf T}u,w\rangle
	=
	\langle A_xw,u\rangle,
	\qquad
	u,w\in\T_qQ.
	\]
	
	Under assumption~\eqref{eq:NET_zero_velocity_friction},
	Taylor expansion at zero mechanical velocity gives
	\[
	\frac{ F(q,v,S)}{T(q,v,S)}
	=
	-A_xv+O(\lVert v\rVert^2),
	\qquad v\to0.
	\]
	Pairing with the velocity and using
	$\langle A_x^{\mathrm{a}}v,v\rangle=0$ yields
	\[
	\begin{aligned}
		\sigma_x(v)
		&=
		\langle A_xv,v\rangle
		+O(\lVert v\rVert^3)
		\\
		&=
		\langle A_x^{\mathrm{s}}v,v\rangle
		+O(\lVert v\rVert^3).
	\end{aligned}
	\]
	In particular,
	\[
	\sigma_x(0)=0,
	\qquad
	D_v\sigma_x(0)=0.
	\]
	Denote the velocity Hessian of $\sigma_x$ at zero by
	$\operatorname{Hess}_v\sigma_x(0):=D_v^2\sigma_x(0)$.
	Comparing the quadratic terms in the Taylor expansion
	and polarizing gives, for all $u,w\in\T_qQ$,
	
	\begin{equation}
		\operatorname{Hess}_v\sigma_x(0)[u,w]
		=
		\langle A_xu,w\rangle
		+
		\langle A_xw,u\rangle
		=
		2\langle A_x^{\mathrm{s}}u,w\rangle.
		\label{eq:NET_entropy_Hessian}
	\end{equation}

	Thus the quadratic part of $\sigma_x$ determines
	precisely the symmetric part of $A_x$.
	By Lemma~\ref{lem:NET_Levi_velocity_linearization},
	the Levi form at zero mechanical velocity pairs
	independent position and velocity variations and
	hence retains the full linearization $A_x$.
	The skew-symmetric part  $A_x^{\mathrm{a}}$
	can therefore affect the Levi rank without contributing
	to the quadratic part of $\sigma_x$.
	Moreover, vanishing of this quadratic part does not
	imply $\sigma_x\equiv0$, since higher-order terms
	may remain.
	\medskip

	The following proposition relates the velocity Hessian
	of $\sigma_x$ to the Levi rank at zero mechanical velocity
	and gives a contact criterion when the Hessian is
	positive semidefinite.
	
	\begin{prop}
		\label{prop:NET_entropy_Hessian}
		Under the standing temperature
		assumption~\eqref{temperature_assumption}
		and~\eqref{eq:NET_zero_velocity_friction},
		fix $x=(q,S)$ and let $z=(q,0,S)$.
		\begin{enumerate}
			\item
			If $F$ is weakly dissipative in a neighborhood
			of zero in $\T_qQ$ at fixed $x$, then
			$\operatorname{Hess}_v\sigma_x(0)$ is positive
			semidefinite.
			
			\item
			If $\operatorname{Hess}_v\sigma_x(0)$ is positive
			semidefinite, then
			\begin{equation}
				\operatorname{rank}\mathcal L_z
				\geq
				2\operatorname{rank}\bigl(\operatorname{Hess}_v\sigma_x(0)\bigr).
				\label{eq:NET_Levi_rank_lower_bound}
			\end{equation}
			Moreover, $\boldsymbol{\vartheta}_{\mathrm{NET}}^{N}$
			is contact at $z$ if and only if
			\[
			\ker A_x^{\mathrm{s}}\cap\ker A_x^{\mathrm{a}}=\{0\}.
			\]
			
			\item
			If $ \operatorname{Hess}_v\sigma_x(0)$ is positive
			definite, then $A_x$ is invertible and
			$\boldsymbol{\vartheta}_{\mathrm{NET}}^{N}$
			is contact at $z$.
		\end{enumerate}
	\end{prop}
	\begin{proof}
		For \textup{(1)}, weak dissipativity and positivity of
		temperature imply $\sigma_x(v)\geq0$ near zero.
		Since $\sigma_x(0)=0$, zero is a local minimum of
		$\sigma_x$, so its Hessian is positive semidefinite.

		For \textup{(2)}, since $A_x^{\mathrm{s}}$ is positive
		semidefinite by~\eqref{eq:NET_entropy_Hessian}, we have
		\[
		\ker A_x=\ker A_x^{\mathrm{s}}\cap\ker A_x^{\mathrm{a}}.
		\]
		In particular, $\ker A_x\subseteq\ker A_x^{\mathrm{s}}$,
		so $\operatorname{rank}A_x\geq\operatorname{rank}A_x^{\mathrm{s}}$
		by rank--nullity. Lemma~\ref{lem:NET_Levi_velocity_linearization}
		and~\eqref{eq:NET_entropy_Hessian} therefore give
		\[
		\operatorname{rank}\mathcal L_z
		=2\operatorname{rank}A_x
		\geq 2\operatorname{rank}A_x^{\mathrm{s}}
		=2\operatorname{rank}\bigl(\operatorname{Hess}_v\sigma_x(0)\bigr).
		\]
		Finally, $\boldsymbol{\vartheta}_{\mathrm{NET}}^{N}$ is contact
		at $z$ precisely when $\operatorname{rank}\mathcal L_z=2\dim Q$,
		equivalently when $\ker A_x=\{0\}$, which gives the stated
		contact criterion.

		For \textup{(3)}, positive definiteness gives
		$\ker A_x^{\mathrm{s}}=\{0\}$, so the kernel identity
		and contact criterion in \textup{(2)} yield both conclusions.
	\end{proof}
	
	Parts~\textup{(2)} and~\textup{(3)} require only the
	respective hypotheses on the velocity Hessian.
	For a thermodynamic friction force $F=F^{\mathrm{fr}}$,
	weak dissipativity gives positive semidefiniteness by
	\textup{(1)}. Thus, if
	$\operatorname{Hess}_v\sigma_x(0)\neq0$,
	the lower bound~\eqref{eq:NET_Levi_rank_lower_bound}
	gives $\mathcal L_z\neq0$. A nonzero quadratic part of
	entropy production therefore obstructs involutivity on
	every neighborhood of $z$.
	
	For the piston model in
	Example~\ref{ex:NET_piston_velocity_obstruction},
	\[
	\frac{\partial^2\sigma}{\partial v^2}(x,0,S)
	=\frac{2\lambda(x,S)}{T(x,S)}.
	\]
	Wherever $\lambda(x,S)>0$, the one-dimensional velocity
	Hessian is positive definite. Hence
	Proposition~\ref{prop:NET_entropy_Hessian}\textup{(3)}
	recovers the contact property at zero mechanical velocity.

	\subsection{Identical entropy production
		and different constraint geometries}
	\label{subsec:NET_identical_entropy_examples}
	
	We compare two dissipative thermodynamic friction laws
	with identical entropy-production functions on the full
	mechanical velocity fibers.
	In both examples, the velocity Hessian of entropy
	production at zero has a one-dimensional kernel.
	The examples illustrate how the action of
	$A_x^{\mathrm{a}}$ on that kernel determines whether
	the constraint form is contact.

	\begin{exmp}[Degenerate Levi form at zero mechanical velocity]
		\label{ex:NET_degenerate_viscous_Levi}
		Let $Q=\mathbb R^2$ and consider
		\[
		L(q,v,S)
		=\frac12\bigl((v^1)^2+(v^2)^2\bigr)-T_0S,
		\qquad T_0>0,
		\]
		so that $T=T_0$.
		Suppose that linear viscous friction acts in the first
		mechanical direction and cubic damping in the second,
		\[
		F^{\mathrm{fr}}
		=-\gamma v^1\,\d q^1-\varepsilon(v^2)^3\,\d q^2,
		\qquad
		\gamma,\varepsilon>0,
		\qquad
		F^{\mathrm{ext}}=0.
		\]
		The force is smooth and dissipative on the full
		mechanical velocity fibers, since
		\[
		\langle F^{\mathrm{fr}},v\rangle
		=-\gamma(v^1)^2-\varepsilon(v^2)^4<0
		\qquad\text{for every }v\neq0.
		\]
		It defines a nontrivial thermodynamic friction force $F^{\mathrm{fr}}$
		with entropy-production rate
		\[
		\sigma(q,v,S)
		=\frac{\gamma}{T_0}(v^1)^2
		+\frac{\varepsilon}{T_0}(v^2)^4.
		\]
		
		The normalized constraint one-form is
		\[
		\boldsymbol{\vartheta}_{\mathrm{NET}}^{N}
		=\d S
		-\frac{\gamma}{T_0}v^1\,\d q^1
		-\frac{\varepsilon}{T_0}(v^2)^3\,\d q^2.
		\]
		For each $x=(q,S)$, the linearization defined
		in~\eqref{eq:NET_velocity_linearization} is
		\[
		A_x=A_x^{\mathrm{s}}
		=\frac{\gamma}{T_0}
		\begin{pmatrix}
			1&0\\
			0&0
		\end{pmatrix}.
		\]
		The cubic damping has zero first velocity derivative at $v=0$
		and therefore does not contribute to $A_x$.
		By~\eqref{eq:NET_entropy_Hessian},
		\[
		\operatorname{Hess}_v\sigma_x(0)[u,w]
		=\frac{2\gamma}{T_0}u^1w^1.
		\]
		Thus the velocity Hessian at zero is positive semidefinite
		of rank one, with kernel spanned by $e_2=\partial/\partial q^2$.
		Along the second velocity direction, $v^1=0$, so the quadratic
		term $(\gamma/T_0)(v^1)^2$ in $\sigma_x$ vanishes, while the
		quartic term $(\varepsilon/T_0)(v^2)^4$ gives positive entropy
		production for every $v^2\neq0$.
		Since $A_x$ is diagonal, $A_x=A_x^{\mathrm{s}}$ and
		$\ker A_x=\operatorname{span}\{e_2\}$.
		Lemma~\ref{lem:NET_Levi_velocity_linearization} therefore
		gives, at every $z=(q,0,S)$,
		\[
		\operatorname{rank}\mathcal L_z
		=2\operatorname{rank}A_x
		=2<4=\dim\mathcal H_{\mathrm{NET},z}.
		\]
		Since the Levi form is nonzero, the Frobenius condition
		fails at $z$. Its rank is below the contact rank of four,
		so $\boldsymbol{\vartheta}_{\mathrm{NET}}^{N}$ is noncontact
		there.
	\end{exmp}
	
	Adding a gyroscopic component can remove the degeneracy
	of the Levi form without changing entropy production.
	
	\begin{exmp}[Contact induced by gyroscopic coupling]
		\label{ex:NET_gyroscopic_contact}
		Retain the Lagrangian and positive constants
		$T_0,\gamma,\varepsilon$ of
		Example~\ref{ex:NET_degenerate_viscous_Levi},
		and consider
		\[
		F^{\mathrm{fr}}=F_{\mathrm{damp}}+F_{\mathrm{gyr}},
		\qquad F^{\mathrm{ext}}=0,
		\]
		where
		\[
		\begin{aligned}
			F_{\mathrm{damp}}
			&=-\gamma v^1\,\d q^1-\varepsilon(v^2)^3\,\d q^2,
			\\
			F_{\mathrm{gyr}}
			&=\kappa\bigl(-v^2\,\d q^1+v^1\,\d q^2\bigr),
			\qquad \kappa\in\mathbb R\setminus\{0\}.
		\end{aligned}
		\]
		The two components satisfy
		\[
		\langle F_{\mathrm{damp}},v\rangle
		=-\gamma(v^1)^2-\varepsilon(v^2)^4,
		\qquad
		\langle F_{\mathrm{gyr}},v\rangle=0.
		\]
		Consequently, the combined force is dissipative on the
		full mechanical velocity fibers and defines a thermodynamic
		friction law with the same entropy-production function
		as in Example~\ref{ex:NET_degenerate_viscous_Levi}.
		
		Both components of $F^{\mathrm{fr}}$ enter the thermodynamic
		variational constraint. In particular, the gyroscopic
		component contributes to the virtual work through
		\[
		\langle F_{\mathrm{gyr}},\delta q\rangle
		=\kappa(-v^2\delta q^1+v^1\delta q^2).
		\]
		If $F_{\mathrm{gyr}}$ were included in $F^{\mathrm{ext}}$,
		the variational constraint would remain that of
		Example~\ref{ex:NET_degenerate_viscous_Levi}.
		With the combined force entering the constraint,
		the normalized one-form is
		\[
		\boldsymbol{\vartheta}_{\mathrm{NET}}^{N}
		=\d S
		-\frac{\gamma v^1+\kappa v^2}{T_0}\,\d q^1
		+\frac{\kappa v^1-\varepsilon(v^2)^3}{T_0}\,\d q^2.
		\]
		
		At zero mechanical velocity,
		\[
		A_x
		=\frac{1}{T_0}
		\begin{pmatrix}
			\gamma & \kappa\\
			-\kappa & 0
		\end{pmatrix},
		\qquad
		A_x^{\mathrm{s}}
		=\frac{\gamma}{T_0}
		\begin{pmatrix}
			1 & 0\\
			0 & 0
		\end{pmatrix}.
		\]
		The gyroscopic term modifies only the skew-symmetric part
		of $A_x$. By~\eqref{eq:NET_entropy_Hessian},
		$\operatorname{Hess}_v\sigma_x(0)$ is again positive
		semidefinite of rank one, with
		\[
		\ker\bigl(\operatorname{Hess}_v\sigma_x(0)\bigr)
		=\ker A_x^{\mathrm{s}}
		=\operatorname{span}\{e_2\},
		\qquad e_2=\partial/\partial q^2.
		\]
		Since $A_x^{\mathrm{a}}e_2=(\kappa/T_0)\,\d q^1\neq0$,
		we have $\ker A_x^{\mathrm{s}}\cap\ker A_x^{\mathrm{a}}=\{0\}$.
		Proposition~\ref{prop:NET_entropy_Hessian}\textup{(2)}
		therefore implies that $\boldsymbol{\vartheta}_{\mathrm{NET}}^{N}$
		is contact at every $z=(q,0,S)$. Thus positive definiteness
		of $\operatorname{Hess}_v\sigma_x(0)$, as assumed in
		Proposition~\ref{prop:NET_entropy_Hessian}\textup{(3)}, is
		sufficient but not necessary for contact, even under dissipativity.
	\end{exmp}
	
	In both examples, every point $z=(q,0,S)$ is a rest
	equilibrium of the thermodynamic equations, since
	\[
	\frac{\partial L}{\partial q}=0,
	\qquad
	F^{\mathrm{ext}}=0,
	\qquad
	F^{\mathrm{fr}}(q,0,S)=0,
	\qquad
	\sigma(q,0,S)=0.
	\]
	The two constitutive laws yield identical entropy-production
	functions and hence the same kinematic constraint $C_K$.
	Their constraint hyperplanes also coincide at every such
	equilibrium,
	\[
	\mathcal H_{\mathrm{NET},z}=\ker(\d S)_z.
	\]
	In both examples, $\operatorname{Hess}_v\sigma_x(0)$ has rank
	one, so~\eqref{eq:NET_Levi_rank_lower_bound} gives
	$\operatorname{rank}\mathcal L_z\geq 2$.
	This bound is attained in
	Example~\ref{ex:NET_degenerate_viscous_Levi}, while the
	gyroscopic coupling in Example~\ref{ex:NET_gyroscopic_contact}
	raises the Levi rank to four.
	Thus two models with the same entropy-production function
	and the same constraint hyperplane at a rest equilibrium
	can have different Levi ranks there.
	
	\section{Concluding remarks}
	
	In this work, we studied the geometry of constraints
	in simple adiabatically closed thermodynamic systems,
	where friction converts mechanical energy into
	internal energy.
	
	We clarified how the thermodynamic force law determines
	the constraint geometry and established a criterion
	for Courant integrability of the associated thermodynamic
	Dirac structure.
	Our analysis shows that the relationship between
	integrability and entropy production depends on
	both the thermodynamic force law and its velocity
	domain: while dissipativity on full mechanical velocity
	fibers precludes integrability in the presence of nonzero
	thermodynamic friction, integrability and thermodynamic irreversibility
	may coexist on restricted velocity domains.
	Moreover, modifications that preserve
	entropy production may alter the local constraint
	geometry and the resulting dynamics, even among
	dissipative thermodynamic friction forces.

	From a modelling perspective, assessing whether
	a simplification preserves the constraint geometry
	requires examining the full normalized force covector
	and the admissible velocity domain, rather than
	entropy production alone.

	Natural extensions of the present integrability analysis
	include systems with additional nonholonomic mechanical
	constraints and interconnected systems with several entropy
	variables~\cite{GBY23}.
	
	For example, consider an upright disk subject to the ideal
	constraint of rolling without slipping. If friction is the
	only source of entropy production and $F^{\mathrm{fr}}\equiv0$,
	then entropy production vanishes and the thermodynamic
	variational constraint reduces to $\delta S=0$.
	On each constant-entropy slice, the admissible mechanical
	variations form the noninvolutive rolling distribution.
	Thus the distribution of admissible variations is
	nonintegrable.

	In systems with several entropy variables, internal heat
	conduction may produce entropy even in the absence of
	mechanical friction, so an integrability criterion must
	also account for the thermal constraints.
	
	Either extension may introduce additional independent
	variational constraints.
	If the resulting distribution $\Delta\subset\T M$ has
	corank $r>1$ on the relevant manifold $M$, its intrinsic
	Levi form takes values in the rank-$r$ quotient bundle
	$\T M/\Delta$. The corank-one contact criterion used
	here therefore does not apply directly, and a finer analysis of the
	Levi form is required.

	A further direction we plan to investigate concerns thermodynamic systems
	with nonsmooth or set-valued thermodynamic force laws.
	For instance, the sliding-contact model in
	Example~\ref{ex:NET_sliding_contact} can be extended
	to the Coulomb friction relation
	$F^{\mathrm{fr}}=f\,\d x$, with
	\[
	f\in
	\begin{cases}
		\{-\mu_kky\}, & v^x>0,\\
		[-\mu_sky,\mu_sky], & v^x=0,\\
		\{+\mu_kky\}, & v^x<0,
	\end{cases}
	\]
	where $\mu_k,\mu_s>0$ denote the kinetic and static
	friction coefficients, respectively.

	The entropy-production rate is single-valued throughout
	this model. Indeed, every admissible value of $f$ satisfies
	\[
	\sigma=-\frac{f v^x}{T(S)}
	=\frac{\mu_kky}{T(S)}\,|v^x|,
	\]
	which is continuous at $v^x=0$.
	At zero tangential velocity, the variational constraint
	assigns to each admissible $f$ the virtual displacement
	space
	\[
	\Delta_f(p)
	=
	\ker\left(\d S_p+\frac{f}{T(S)}\,\d x_p\right)
	\subset\T_p\mathcal Q,
	\qquad p=(x,y,S).
	\]
	Thus, although the entropy-production rate is
	single-valued, the constitutive relation gives rise to a family of admissible virtual displacement spaces at zero tangential velocity.

	During an interval of sustained sticking, $\dot x=0$,
	so the tangential position remains fixed at $x=x_0$.
	If the virtual displacements are required to preserve
	this holonomic constraint, then $\delta x=0$, and
	the thermodynamic variational constraint
	$T(S)\delta S+f\,\delta x=0$ gives $\delta S=0$.
	The resulting distribution coincides with the tangent
	spaces to the common level sets of $x$ and $S$ and is
	therefore involutive.
	At each $p=(x_0,y,S)$, its fiber is
	\[
	\Delta_{\mathrm{stick}}(p)
	=\ker\d x_p\cap\ker\d S_p
	=\bigcap_{|f|\leq\mu_sky}\Delta_f(p)
	=\Delta_+(p)\cap\Delta_-(p),
	\]
	where $\Delta_+$ and $\Delta_-$ are the distributions
	on $\mathcal Q$ obtained by descent from the two
	sliding branches in Example~\ref{ex:NET_sliding_contact}.
	Indeed, imposing $T(S)\delta S+f\,\delta x=0$ simultaneously
	for two distinct values of $f$ forces
	$\delta x=\delta S=0$, with $\delta y$ arbitrary.
	This applies both to the interval of static friction
	forces and to the two sliding values $f=\pm\mu_kky$.
	In the fixed-compression model of
	Example~\ref{ex:NET_constant_load_sliding},
	the additional condition $\delta y=0$ reduces
	this common space to $\{0\}$.
	
	This pointwise identity leaves open the question of how to construct a set-valued thermodynamic
	variational formulation that determines the admissible variations
	during sustained sticking and consistently describes transitions
	between sticking and sliding.
	
	\medskip

	\noindent\textbf{Acknowledgments.} F. G.-B. is
	partially supported by a startup grant from Nanyang
	Technological University and by the Ministry of Education, Singapore, under Academic Research Fund (AcRF)
	Tier 1 Grant RG99/24; Z. R. is
	partially supported by the Ministry of Education, Singapore, under Academic Research Fund (AcRF)
	Tier 1 Grant RG99/24; H. Y. is partially supported by JST CREST (JPMJCR24Q5), JSPS Grant-in-Aid for Scientific Research (22K03443), and Waseda University Grants for Special Research Projects (2026C-093).
	
	\begingroup
	\hypersetup{
		hidelinks,
		urlbordercolor={0 1 1},
		pdfborder={0 0 0.5}
	}

	\endgroup


\begin{thebibliography}{99}
		
		\bibitem{ASLLD20}
		A.~Anahory Simoes, M.~de~Le\'on, M.~Lainz Valc\'azar,
		and D.~Mart\'in de~Diego,
		\href{https://doi.org/10.1098/rspa.2020.0244}
		{Contact geometry for simple thermodynamical systems with friction},
		\emph{Proc. R. Soc. A} \textbf{476} (2020),
		no.~2241, Art.~20200244.
		
		\bibitem{ASDLL21}
		A.~Anahory Simoes, D.~Mart\'in de~Diego,
		M.~Lainz Valc\'azar, and M.~de~Le\'on,
		\href{https://doi.org/10.1007/978-3-030-77957-3_13}
		{The geometry of some thermodynamic systems},
		in \emph{Geometric Structures of Statistical Physics,
			Information Geometry, and Learning},
		F.~Barbaresco and F.~Nielsen (eds.),
		Springer Proceedings in Mathematics \& Statistics, vol.~361,
		Springer, Cham, 2021, pp.~247--275.
		
		\bibitem{AzziEtAl2019}
		A.~Azzi, A.~Maoui, A.~Fatu, S.~Fily, and D.~Souchet,
		\href{https://doi.org/10.1016/j.triboint.2019.03.018}
		{Experimental study of friction in pneumatic seals},
		\emph{Tribol. Int.} \textbf{135} (2019), 432--443.
		
		\bibitem{Bloch03}
		A.~M.~Bloch,
		\href{https://doi.org/10.1007/b97376}
		{\emph{Nonholonomic Mechanics and Control}},
		Interdisciplinary Applied Mathematics, vol.~24,
		Springer, New York, 2003.
		
		\bibitem{Bravetti2017}
		A.~Bravetti,
		\href{https://doi.org/10.3390/e19100535}
		{Contact Hamiltonian dynamics: The concept and its use},
		\emph{Entropy} \textbf{19} (2017),
		no.~10, Art.~535.
		
		\bibitem{Bravetti17}
		A.~Bravetti, H.~Cruz, and D.~Tapias,
		\href{https://doi.org/10.1016/j.aop.2016.11.003}
		{Contact Hamiltonian mechanics},
		\emph{Ann. Phys.} \textbf{376} (2017), 17--39.
		
		\bibitem{Callen85}
		H.~B.~Callen,
		\href{https://www.wiley-vch.de/en/areas-interest/engineering/mechanical-engineering-10me/thermodynamics-10me2/thermodynamics-and-an-introduction-to-thermostatistics-978-0-471-86256-7}
		{\emph{Thermodynamics and an Introduction to Thermostatistics}},
		2nd ed., Wiley, New York, 1985.
		
		\bibitem{CIMD04}
		H.~Cendra, A.~Ibort, M.~de~Le\'on,
		and D.~Mart\'in de~Diego,
		\href{https://doi.org/10.1063/1.1763245}
		{A generalization of Chetaev's principle for a class
			of higher order nonholonomic constraints},
		\emph{J. Math. Phys.} \textbf{45} (2004),
		no.~7, 2785--2801.
		
		\bibitem{Co90}
		T.~J.~Courant,
		\href{https://doi.org/10.1090/S0002-9947-1990-0998124-1}
		{Dirac manifolds},
		\emph{Trans. Amer. Math. Soc.} \textbf{319} (1990),
		no.~2, 631--661.
		
		\bibitem{CoWe88}
		T.~J.~Courant and A.~Weinstein,
		\href{https://math.berkeley.edu/~alanw/Beyond.pdf}
		{Beyond Poisson structures},
		in \emph{S\'eminaire Sud-Rhodanien de G\'eom\'etrie VIII},
		Travaux en Cours, vol.~27,
		Hermann, Paris, 1988, pp.~39--49.
		
		\bibitem{deGrootMazur}
		S.~R.~de~Groot and P.~Mazur,
		\href{https://ci.nii.ac.jp/ncid/BA05988841}
		{\emph{Non-Equilibrium Thermodynamics}},
		North-Holland, Amsterdam, 1962.
		
		\bibitem{DalsmoSchaft99}
		M.~Dalsmo and A.~J.~van der Schaft,
		\href{https://doi.org/10.1137/S0363012996312039}
		{On representations and integrability of mathematical
			structures in energy-conserving physical systems},
		\emph{SIAM J. Control Optim.} \textbf{37} (1998),
		no.~1, 54--91.
		
		\bibitem{Dorfman93}
		I.~Dorfman,
		\href{https://catalogue.library.cern/literature/k9z7m-9nt41}
		{\emph{Dirac Structures and Integrability of Nonlinear
				Evolution Equations}},
		Nonlinear Science: Theory and Applications,
		Wiley, Chichester, 1993.
		
		\bibitem{GBY17}
		F.~Gay-Balmaz and H.~Yoshimura,
		\href{https://doi.org/10.1016/j.geomphys.2016.08.018}
		{A Lagrangian variational formulation for nonequilibrium
			thermodynamics. Part I: Discrete systems},
		\emph{J. Geom. Phys.} \textbf{111} (2017), 169--193.
		
		\bibitem{GBY18}
		F.~Gay-Balmaz and H.~Yoshimura,
		\href{https://doi.org/10.1063/1.5017223}
		{Dirac structures in nonequilibrium thermodynamics},
		\emph{J. Math. Phys.} \textbf{59} (2018),
		no.~1, Art.~012701, 29 pp.
		
		\bibitem{GBY19review}
		F.~Gay-Balmaz and H.~Yoshimura,
		\href{https://doi.org/10.3390/e21010008}
		{From Lagrangian mechanics to nonequilibrium thermodynamics:
			A variational perspective},
		\emph{Entropy} \textbf{21} (2019),
		no.~1, Art.~8.
		
		\bibitem{GBY20}
		F.~Gay-Balmaz and H.~Yoshimura,
		\href{https://doi.org/10.1093/imamci/dnaa015}
		{Dirac structures and variational formulation of port-Dirac
			systems in nonequilibrium thermodynamics},
		\emph{IMA J. Math. Control Inform.} \textbf{37} (2020),
		no.~4, 1298--1347.
		
		\bibitem{GBY23}
		F.~Gay-Balmaz and H.~Yoshimura,
		\href{https://doi.org/10.1098/rsta.2022.0280}
		{Systems, variational principles and interconnections in
			non-equilibrium thermodynamics},
		\emph{Philos. Trans. R. Soc. A} \textbf{381} (2023),
		no.~2256, Art.~20220280.
		
		\bibitem{GBY20open}
		F.~Gay-Balmaz and H.~Yoshimura,
		\href{https://doi.org/10.1063/1.5120390}
		{Dirac structures in nonequilibrium thermodynamics
			for simple open systems},
		\emph{J. Math. Phys.} \textbf{61} (2020), 092701.
		
		
		\bibitem{Geiges08}
		H.~Geiges,
		\href{https://doi.org/10.1017/CBO9780511611438}
		{\emph{An Introduction to Contact Topology}},
		Cambridge Studies in Advanced Mathematics, vol.~109,
		Cambridge University Press, Cambridge, 2008.
		
		
		
		\bibitem{Krupkova2010}
		O.~Krupkov{\'a},
		\href{https://dml.cz/handle/10338.dmlcz/141672}
		{Geometric mechanics on nonholonomic submanifolds},
		\emph{Commun. Math.} \textbf{18} (2010),
		no.~1, 51--77.
		
		\bibitem{KSD20}
		M.~R.~Kuhn, K.~Suzuki, and A.~Daouadji,
		\href{https://doi.org/10.1002/nme.6216}
		{Linear-frictional contact model for 3D discrete element
			simulations of granular systems},
		\emph{Int. J. Numer. Methods Eng.} \textbf{121} (2020),
		no.~3, 560--569.
		
		\bibitem{MarsdenRatiu99}
		J.~E.~Marsden and T.~S.~Ratiu,
		\href{https://doi.org/10.1007/978-0-387-21792-5}
		{\emph{Introduction to Mechanics and Symmetry:
				A Basic Exposition of Classical Mechanical Systems}},
		2nd ed., Texts in Applied Mathematics, vol.~17,
		Springer-Verlag, New York, 1999.
		
		\bibitem{PiccioneTausk05}
		P.~Piccione and D.~V.~Tausk,
		\href{https://doi.org/10.11606/resimeusp.v6i4.75424}
		{The single-leaf Frobenius theorem with applications},
		\emph{Resenhas do Instituto de Matemática e Estatística
			da Universidade de São Paulo} \textbf{6} (2005),
		no.~4, 337--381.
		
		\bibitem{SWP18}
		A.~Seitz, W.~A.~Wall, and A.~Popp,
		\href{https://doi.org/10.1186/s40323-018-0098-3}
		{A computational approach for thermo-elasto-plastic
			frictional contact based on a monolithic formulation
			using non-smooth nonlinear complementarity functions},
		\emph{Adv. Model. Simul. Eng. Sci.} \textbf{5} (2018),
		Art.~5.
		
		
		
		\bibitem{SM94}
		A.~J.~van~der~Schaft and B.~M.~Maschke,
		\href{https://doi.org/10.1016/0034-4877(94)90038-8}
		{On the Hamiltonian formulation of nonholonomic
			mechanical systems},
		\emph{Rep. Math. Phys.} \textbf{34} (1994),
		no.~2, 225--233.
		
		\bibitem{YoshimuraMarsden06a}
		H.~Yoshimura and J.~E.~Marsden,
		\href{https://doi.org/10.1016/j.geomphys.2006.02.009}
		{Dirac structures in Lagrangian mechanics.
			Part I: Implicit Lagrangian systems},
		\emph{J. Geom. Phys.} \textbf{57} (2006),
		no.~1, 133--156.
		
		\bibitem{YoshimuraMarsden06b}
		H.~Yoshimura and J.~E.~Marsden,
		\href{https://doi.org/10.1016/j.geomphys.2006.02.012}
		{Dirac structures in Lagrangian mechanics.
			Part II: Variational structures},
		\emph{J. Geom. Phys.} \textbf{57} (2006),
		no.~1, 209--250.
		
		
	\end{thebibliography}
\end{document}